\documentclass[11pt]{article}
\usepackage[margin=1.1in]{geometry}
\usepackage{amsmath,amssymb,amsthm}
\usepackage{booktabs}
\newcommand{\tabnotes}[1]{\par\smallskip\begin{minipage}{\textwidth}\footnotesize\raggedright\emph{Notes.} #1\end{minipage}}
\newcommand{\figurenotes}[1]{\par\smallskip\begin{minipage}{\textwidth}\footnotesize\raggedright\emph{Notes.} #1\end{minipage}}

\usepackage{graphicx}
\usepackage[authoryear,round]{natbib}
\usepackage{xcolor}
\definecolor{chkred}{RGB}{170,40,30}
\definecolor{todoblue}{RGB}{20,90,170}
\usepackage[colorlinks=true,linkcolor=blue,citecolor=blue,urlcolor=blue]{hyperref}
\usepackage{microtype}
\usepackage{titletoc}
\usepackage{setspace}
\newtheorem{theorem}{Theorem}
\newtheorem{lemma}{Lemma}
\newtheorem{proposition}{Proposition}
\newtheorem{corollary}{Corollary}
\newtheorem{assumption}{Assumption}
\theoremstyle{definition}

\theoremstyle{remark}

\newcommand{\E}{\mathbb{E}}
\newcommand{\Var}{\operatorname{Var}}
\newcommand{\Cov}{\operatorname{Cov}}
\newcommand{\tr}{\operatorname{tr}}

\newcommand{\F}{\mathcal{F}}

\newcommand{\muS}{\mu^{\mathrm S}_{\mathrm{sys}}}

\newcommand{\dCC}{d^{\mathrm{NC}}}

\newcommand{\dv}{\operatorname{div}}
\newcommand{\dS}{d^{\mathrm{S}}}
\newcommand{\dSS}{d^{\mathrm{S2}}}

\usepackage{float}
\usepackage{enumitem}
\floatstyle{ruled}
\newfloat{algorithm}{tbp}{loa}
\floatname{algorithm}{Algorithm}

\title{\textbf{Testing High-Dimensional Forecasts against Autoregressive Benchmarks}}
\author{Hasan Fallahgoul\thanks{Monash University, School of Mathematics and Centre for Quantitative Finance and Investment Strategies, 9 Rainforest Walk, 3800 Victoria, Australia. E-mail: \href{mailto:hasan.fallahgoul@monash.edu}{\texttt{hasan.fallahgoul@monash.edu}}. This version: \today. Comments welcome.}}
\date{}

\begin{document}
\maketitle

\begin{abstract}
\noindent Out-of-sample tests of whether many predictors improve on an autoregressive benchmark credit the larger model with the variance of its estimation noise. When the benchmark regresses on lags of the target, as the HAR does in volatility forecasting, the forecast weights depend on the innovations they multiply and the credit is miscentred. I integrate by parts in the standardised shocks of a GARCH recursion with Student-$t$ shocks and obtain a corrected forecast-encompassing statistic that has conditional mean zero at every origin under the null of no incremental signal. With nuisance parameters estimated on an expanding pre-window sample, the studentised statistic is asymptotically normal uniformly over a GARCH-$t$ class. The corrected squared-error comparison carries in addition a mean-zero noise penalty whose long-run variance grows with how far the forecast weights overlap across windows; where that overlap is large, its local power falls to the size of the test. In daily realised variance of the S\&P~500 ETF, implied variance forecasts worse than the HAR yet carries information it does not use, with $t$-statistics of 6 to 7, while the Clark--West rejection for other estimators of the day's variance is accounted for by the correction terms.
\end{abstract}

\medskip
\medskip



\newpage
\section{Introduction}\label{csec:intro}

A recurring question in volatility forecasting is whether predictors beyond the heterogeneous autoregression (HAR) of \citet{corsi2009simple} improve forecasts of daily realised variance. The candidates are many: implied volatilities, realised measures at other frequencies and from other assets, jump and semivariance components, news and macroeconomic indicators \citep{andersen2003modeling,patton2015good,bollerslev2016exploiting}. The natural way to answer the question is an out-of-sample comparison. On each rolling window, fit the HAR and an enlarged model that adds the predictors, forecast the next day's variance with both, and test whether the enlarged model's squared errors are smaller on average. With many predictors, the outcome of that comparison is largely decided before the predictors' signal is looked at. The enlarged model pays in out-of-sample loss for every coefficient it estimates, so it can lose to the benchmark when its predictors are informative, and a test that ignores the cost rarely finds in its favour \citep{clark2007approximately}.

The companion paper \citep{fallahgoul2026noise} removes this cost by crediting the enlarged model with the variance of its own estimation noise, $\sigma^2\|a\|^2$, where $a$ is the vector of weights that the enlarged model's incremental forecast places on the training targets. The credit is exact when the weights are fixed given the design, which covers exogenous predictors and benchmarks without lagged targets, and that paper tests the accuracy null in that setting. It is not exact for the HAR. An autoregressive benchmark regresses the target on its own past, so the benchmark's residual-maker, and with it every weight in $a$, is a function of the very innovations the weights multiply. The failure does not need predictors that are related to the target. With an AR(1) benchmark and $100$ persistent predictors that are independent of it, the fixed-weight statistic loses about three quarters of its credit at a window of $250$ days (Section~\ref{csec:setting}), and the comparison is tilted towards the benchmark by almost the whole of the correction meant to make it fair.

This paper gives a test that is exact in that case. Its statistic is a corrected forecast-encompassing statistic $d^E$: twice the product of the benchmark's error and the enlargement's incremental forecast, each corrected for the noise that the window's innovations put into it, plus cross terms for the covariance between the two noises. With fixed weights and Gaussian shocks it is twice the encompassing statistic of \citet{harvey1998tests} and the adjusted squared-error difference of \citet{clark2006using}. In general it has conditional mean zero at every forecast origin, for every window length and every number of predictors, at the sharp null of no incremental signal (Theorem~\ref{cthm:centring}). The centring allows heavy tails, conditional variance that responds to past shocks, and predictors that themselves respond to the target, such as implied volatility, and it is computable in closed form. The test built on it is asymptotically normal as the number of forecast origins grows, at any fixed window length and number of predictors, and has correct size uniformly over a GARCH-$t$ class (Theorem~\ref{cthm:feasible}). Its drift is an encompassing covariance and not an accuracy gain, so a rejection says that the predictors carry information the HAR does not use, and not, without further conditions, that the enlarged model forecasts better; I state every empirical result in that form.

The correction changes empirical conclusions in both directions. In daily realised variance of the S\&P~500 ETF, against a HAR benchmark over 26 years, every enlargement forecasts worse than the HAR, but implied variance carries information the HAR does not use: the encompassing test rejects the sharp null with $t$-statistics of 6 to 7, while the corrected squared-error statistic is negative, so a comparison of squared errors would discard it. For other estimators of the same day's variance the error runs the other way. The Clark--West statistic rejects, with $t$-statistics of 2.6 to 3.2, and the encompassing test does not. The two statistics differ only by the correction terms, which in the data exceed their null mean by more than five null standard deviations, because the estimators respond to the target's shocks. Further lags of the target add nothing. In simulations calibrated to the same data, the one-sided test on $d^E$ rejects in 2.5 to 7.0 percent of samples at the nominal 5 percent, including designs in which the features' responses or the volatility recursion are misspecified as in the data, while the fixed-weight statistic of the companion paper rejects in 19 percent where the predictors are persistent outside the benchmark. When those predictors carry a signal that the benchmark does not use, the encompassing test detects it in 67 percent of samples at the smaller signal size and in all of them at the larger, and the squared-error test in none.

The correction is an integration by parts. For Gaussian noise with a known variance, Stein's identity $\E[E'f(E)]=\sigma^2\E\tr\{\partial f/\partial E\}$ \citep{stein1981estimation} and its second-order version \citep{bellec2021second} would centre the comparison exactly. Volatility data break both conditions: daily variance shocks are heavy-tailed, and under a GARCH recursion the innovations are dependent. I integrate by parts in the standardised shocks instead. The map from shocks to innovations is triangular, so the integration produces two Jacobians, one for how the weights move with the innovations and one for how later volatility moves with earlier shocks. Weighted by the Stein kernel of the shock density, a quadratic for Student-$t$ shocks, the first- and second-order identities are exact (Lemma~\ref{clem:stein}).

The same identities give a second corrected statistic, the squared-error comparison $d^\tau$, which differs from $d^E$ by a noise penalty $N$ that has mean zero at the sharp null and adds variance but no information. $N$ is a quadratic form in the window's innovations, and nearby origins share most of their windows, so its long-run variance grows with how far the weights given to a date overlap across the windows that contain it. With Gaussian shocks and fixed weights the squared-error form is less efficient than the encompassing form by a factor of order $\|a\|^2m_n$, with $m_n$ the effective number of overlapping origins (Proposition~\ref{cprop:eff}); with persistent weights this is of the order of the enlargement's effective dimension, and in the calibrated design with persistent predictors outside the benchmark the long-run variance of $d^\tau$ is ten times that of $d^E$. Where the factor is large the local power of the squared-error form falls to the size of the test while that of the encompassing form does not (Corollary~\ref{ccor:power}). This gives an analytical account, in a regime where estimation error does not vanish, of the power ranking that \citet{clark2001tests} found by simulation between encompassing tests and tests of equal squared error.

Exact centring leaves no remainder to control across origins; what is left is the estimation of the benchmark, the volatility recursion, the degrees of freedom and the feature responses. I estimate them on every date before each window, so that the estimates are fixed given the window's past and their error enters the score only through a smooth term. The pilot sample expands with the origin, a recursive scheme in the sense of \citet{west1996asymptotic}, whose first-order effect enters the variance with West's weights, and the expansion keeps the volatility step away from the weak identification of a short pilot. Against local alternatives the drift is the encompassing covariance between the benchmark's systematic error and the enlargement's systematic increment, less an interaction between signal and noise, plus the shift that the signal induces in the pilot (Theorem~\ref{cthm:power}).

The paper relates to three literatures. The first is inference on predictive ability with estimated models, and on forecast encompassing in particular. \citet{west1996asymptotic}, \citet{west2001tests} and \citet{mccracken2007asymptotics} derive the effect of parameter estimation on out-of-sample statistics, including encompassing tests. For nested comparisons \citet{clark2001tests} and \citet{clark2015nested} obtain nonstandard limits with a fixed number of additional predictors and vanishing estimation error, and \citet{clark2006using,clark2007approximately} give the adjustment that is standard in practice. \citet{giacomini2006tests} recast the null as one about the forecasting method, \citet{hansen2015equivalence} show that in nested linear settings the out-of-sample statistic is equivalent to an in-sample one, and \citet{calhoun2014out} lets the number of regressors grow with the window and tests a null on the estimated models rather than the sharp null. \citet{escanciano2026extending} extend this inference to machine-learning methods under a zero-mean score and rates that make the estimation risk negligible; their high-dimensional test of the martingale difference hypothesis is valid because, with a zero benchmark, the score is a martingale difference. Here the estimation error does not vanish and the benchmark is fitted on the target's own lags, so the score is not a martingale difference, and the statistic is corrected exactly at a fixed window.

The second literature is Stein's unbiased risk estimation and its second-order and out-of-sample versions \citep{stein1981estimation,bellec2021second,bellec2023out}, which assume independent noise, Gaussian for the second-order identity. \citet{fathi2022relaxing} carry the first-order identity to non-Gaussian noise through a Stein kernel, and univariate identities of higher order are in \citet{goldstein2005distributional}, \citet{afendras2011extended} and \citet{ernst2020first}; in one dimension the second identity of Lemma~\ref{clem:stein} is the integrated $\Gamma_2$ formula of the diffusion whose invariant law is the shock density \citep{bakry2014analysis}. The lemma's content is its form for a window of innovations whose volatility responds to past shocks, where the feedback enters through the cross-derivatives. The third literature is uniform inference with weakly identified parameters \citep{andrews2012estimation,andrews2020generic}, where the work usually lies in controlling a remainder along drifting sequences; the closest precedent in spirit is \citet{da2021when}, whose uniform inference on integrated volatility also rests on a correctly specified model of the nuisance.

Section~\ref{csec:setting} sets out the comparison and shows why the fixed-weight credit fails. Section~\ref{csec:centring} derives the exact corrections, and Section~\ref{csec:inference} gives the feasible test, its efficiency relative to the squared-error form and its power. Sections~\ref{sec:simulations} and~\ref{sec:application} report the simulations and the application. The online supplement contains the proofs and the auxiliary results they use, the Jacobians of the weights in closed form, the result that statistics with a fixed variance path are not uniformly valid, the content of the test away from the sharp null, a block bootstrap and a numerical check of Corollary~\ref{ccor:eff}.

\section{The comparison and why the fixed-weight credit fails}\label{csec:setting}

Fix one forecast origin. The training window has $T$ rows and row $T+1$ is the forecast row. The benchmark regresses $Y=(y_1,\dots,y_T)'$ on $H\in\mathbb R^{T\times k}$, whose rows contain an intercept and lags of the target, possibly with outside variables; $h$ is its forecast-row regressor. The enlargement fits a ridge regression with penalty $z>0$ to the benchmark's residuals on features $X\in\mathbb R^{T\times P}$, with forecast-row features $s$. With $K=H(H'H)^{-1}$, $M=I_T-KH'$ and $\Psi=X'MX/T+zI_P$, the two forecasts are
\begin{equation}\label{ceq:forecasts}
\hat y_1=h'\hat\beta,\qquad \hat y_2=\hat y_1+a'Y,\qquad a=MX\Psi^{-1}s/T,\qquad q=Kh,
\end{equation}
with $\hat\beta=(H'H)^{-1}H'Y$. The vector $a$ holds the weights that the enlargement's increment places on the training targets, and $q$ those of the benchmark. In practice the features are standardised by the window's mean and standard deviation, which turns $\Psi$ into a generalised ridge; nothing below changes.

\begin{assumption}[Design]\label{cass:design}
(i) (Sharp null.) $y_t=h_t'\beta+\varepsilon_t$ for $t=1,\dots,T+1$. (ii) Let $\F_0$ collect the pre-window history and the feature noise $\xi$ of part (iii). Every column of $H$, and the matching entry of $h$, is $\F_0$-measurable or a linear filter $\sum_{l\ge1}f_ly_{\cdot-l}$ of the target's past; $H$ contains an intercept and its lagged part is a finite-order autoregression with impulse response $(\psi_j)$. (iii) Each feature has the representation $x_{p,t}=\sum_{j\ge0}r_{p,j}\varepsilon_{t-j}+\xi_{p,t}$ with $(r_{p,j})$ absolutely summable and $\xi$ independent of the target's innovations and included in $\F_0$, and every feature enters the window and the forecast row with a lag of at least one. (iv) $H$ has full column rank almost surely, and the moment conditions of Assumption~\ref{cass:vol}(iv) hold.
\end{assumption}

Part (iii) covers exogenous features ($r_p=0$), further lags of the target ($r_p=f*\psi$), predictors correlated with the target's innovation, feedback predictors, and other measures of the same day's variance; implied volatility is one of them. The lag restriction is what a forecasting comparison imposes anyway: a feature dated at the forecast date would carry the innovation being forecast.

Under (i), $Y=H\beta+E$ with $E=(\varepsilon_1,\dots,\varepsilon_T)'$, and because $H'a=0$ the incremental forecast is $a'E$; the benchmark's error is $\varepsilon_{T+1}-q'E$. The fixed-weight differential is
\begin{equation}\label{ceq:dNC}
d^{\mathrm{NC}}=(y_{T+1}-\hat y_1)^2-(y_{T+1}-\hat y_2)^2+\sigma^2\|a\|^2=2\varepsilon_{T+1}\,a'E-2(q'E)(a'E)-(a'E)^2+\sigma^2\|a\|^2 .
\end{equation}
If $a$ and $q$ are fixed given $\F_0$, the last two terms cancel in expectation and the cross term has mean $-2\sigma^2q'a=0$, so $d^{\mathrm{NC}}$ is centred: the credit $\sigma^2\|a\|^2$ is exactly the variance of the noise in the enlargement's increment.

The simplest autoregressive benchmark already breaks the credit. Take an AR(1) benchmark with an intercept, so that the rows of $H$ are $(1,y_{t-1})$, and let the features be exogenous: $P$ independent Gaussian AR(1) processes with persistence $\phi$, unrelated to the target. Nothing about the features depends on the innovations. The weights still do, because $M$ projects on the lagged target, and the lagged target at row $t+1$ is $y_t$, which contains $\varepsilon_t$. Each weight $a_t$ is therefore a function of all of $\varepsilon_1,\dots,\varepsilon_{T-1}$, its own innovation and the later ones included. The weights move with the noise they multiply, and $\E[(a'E)^2\mid\F_0]$ is no longer $\sigma^2\E[\|a\|^2\mid\F_0]$. With an intercept as the only regressor, $M$ is fixed, the weights are fixed given $\F_0$, and $d^{\mathrm{NC}}$ is centred.

The bias is large. At $T=250$, with $\rho=0.9$ for the target, a ridge penalty $z=1$ and Gaussian innovations, I measure the mean of $d^{\mathrm{NC}}$ as a fraction of its own credit $\sigma^2\E\|a\|^2$ (20{,}000 replications per design, standard errors at most $0.023$). With the intercept-only benchmark, the control, it lies within $0.013$ of zero for $P\in\{25,100\}$ and $\phi\in\{0,0.9,0.99\}$. With the AR(1) benchmark and white-noise features it is still indistinguishable from zero. With persistent features it is not: $-0.18$ at $P=25$ and $\phi=0.9$, $-0.35$ at $P=25$ and $\phi=0.99$, and $-0.76$ and $-0.78$ at $P=100$ and $\phi=0.9$ and $0.99$. In the last design the statistic loses most of the credit that is supposed to make it fair to the larger model. Persistent features are the rule in volatility forecasting, where the predictors are themselves measures of variance, and the benchmark is the HAR, an autoregression in averages of the target.

In general, under Assumption~\ref{cass:design}, $M$ and $\Psi$ are functions of the whole window, so each weight can depend on its own and later innovations. Write $J_a=\partial a/\partial E$ and $J_q=\partial q/\partial E$ for the Jacobians of the weights, $D_a=\tr J_a$ for the divergence, and $\nabla D_a$ for its gradient; all are available in closed form from the data, $\psi$ and the responses $r_p$ (Lemma~\ref{lem:jac} and Corollary~\ref{cor:resp}).

\begin{proposition}[The bias of the fixed-weight credit]\label{cprop:bias}
Let Assumption~\ref{cass:design} hold with $E\mid\F_0\sim N(0,\sigma^2I_T)$ and $\varepsilon_{T+1}$ independent of $(E,\F_0)$. Then
\[
\E[d^{\mathrm{NC}}\mid\F_0]=-\sigma^4\,\E\big[D_a^2+2a'\nabla D_a+\tr(J_a^2)\mid\F_0\big]-2\,\E[(q'E)(a'E)\mid\F_0].
\]
\end{proposition}

The first term says that $\sigma^2\|a\|^2$ understates the variance of the incremental forecast's noise, by the squared divergence, the covariance of the weights with their own divergence and a second-order trace. The second says that the two forecasts' noises are correlated, although the weight vectors are orthogonal. Both vanish when each weight depends only on earlier innovations, which is the martingale form of the fixed-weight result, so the bias comes entirely from the dependence of a weight on its own and later innovations. In the example the first term carries the bias, between $-0.41$ and $-0.99$ times the credit in the persistent designs, and the second offsets about $0.2$ of it. The proposition also says what a correction has to supply: the divergences, to centre the two forecasts, and the traces, to complete the credit. Section~\ref{csec:centring} supplies them.

\section{Exact centring}\label{csec:centring}

The correction has to centre the differential given $\F_0$ when the weights depend on the innovations, the innovations are heavy-tailed, and their variance responds to earlier shocks. With Gaussian noise of fixed variance, Stein's identity gives it directly. Heavy tails leave a remainder in the Gaussian identities, and a variance that responds to past shocks rules out integration by parts in the innovations; both are dealt with by integrating by parts in the standardised shocks instead.

Start with Gaussian innovations of constant variance, $E\mid\F_0\sim N(0,\sigma^2I_T)$. For a weight vector $f(E)$ with Jacobian $J_f=\partial f/\partial E$ and divergence $D_f=\tr J_f$, Stein's identity gives $\E[E'f]=\sigma^2\E D_f$ \citep{stein1981estimation}, and its second-order version gives
\[
\E\big[(E'f-\sigma^2D_f)(E'g-\sigma^2D_g)\big]=\sigma^2\E[f'g]+\sigma^4\E\tr(J_fJ_g)
\]
\citep{bellec2021second}. The first identity says that the incremental forecast $a'E$ has mean $\sigma^2\E D_a$, not zero; the second gives the exact variance of what is left once that mean is removed. Applied to $a$ and $q$, they centre the two forecasts by their divergences and replace the credit $\sigma^2\|a\|^2$ by its exact counterpart:
\begin{equation}\label{ceq:dS2}
d^{\mathrm{S2}}=(y_{T+1}-\hat y_1+\sigma^2D_q)^2-(y_{T+1}-\hat y_2+\sigma^2D_q+\sigma^2D_a)^2+\sigma^2\|a\|^2+\sigma^4\big[\tr(J_a^2)+2\tr(J_qJ_a)\big].
\end{equation}
In the example of Section~\ref{csec:setting} the two traces and the divergences are what the fixed-weight credit misses. With a variance path fixed given $\F_0$ the same expression holds with $\sigma^2$ replaced by $\sigma_t^2$ date by date.

Heavy tails are the first obstacle. Daily volatility shocks have kurtosis well above three, and for such noise the Gaussian identities hold only up to remainders in the higher cumulants, of the same order as the correction they are meant to supply. The repair is to weight by the Stein kernel of the shock density. For a density $p$ with mean zero and unit variance, the one-dimensional identity becomes $\E[u\phi(u)]=\E[\tau(u)\phi'(u)]$, with $\tau(x)=p(x)^{-1}\int_x^\infty yp(y)\,dy$. Both identities then hold exactly with $\tau$ as a weight: the derivatives of $\tau$ that the second integration by parts produces cancel against those of the first (Lemma~\ref{clem:stein}). What the kernel has to be is known up to a few parameters, and small enough that its products with the weights have moments. For the standardised Student $t_\nu$,
\begin{equation}\label{ceq:taut}
\tau(x)=1+\frac{x^2-1}{\nu-1},
\end{equation}
a quadratic indexed by the one parameter $\nu$, which the pilot estimates, and with eight moments of the shocks every term of the correction has finite variance. The Student family is also the one that GARCH applications use.

Volatility feedback is the second, and the more fundamental. Under a GARCH recursion the innovation is $\varepsilon_t=\sigma_tu_t$, and $\sigma_t$ is a function of $u_1,\dots,u_{t-1}$. The variance of $\varepsilon_r$ then depends on $\varepsilon_s$ for $s<r$, the innovations are not independent, and no identity in $E$ is available. The standardised shocks are independent. The window innovations are a triangular function $E=E(u)$ of $u=(u_1,\dots,u_T)'$, with Jacobian $\Lambda=\partial E/\partial u$, lower triangular with $\Lambda_{tt}=\sigma_t$ and $\Lambda_{ts}=u_t\Gamma_{ts}$ for $t>s$, where $\Gamma_{ts}=\partial\sigma_t/\partial u_s$ is the feedback of the shock at date $s$ into the volatility at date $t$. Integrating by parts in $u$ therefore picks up two Jacobians, one for how the weights move with the innovations and one for how later volatility moves with earlier shocks. For a weight vector $f$ write
\[
J^u_f=D_\sigma J_f\Lambda+\mathrm{diag}(f)\,\Gamma,\qquad D_\tau=\mathrm{diag}\{\tau(u_1),\dots,\tau(u_T)\},
\]
for the Jacobian of $D_\sigma f$ in $u$ and the diagonal matrix of kernels, where $D_\sigma=\mathrm{diag}(\sigma_1,\dots,\sigma_T)$.

\begin{assumption}[Predictable volatility]\label{cass:vol}
On the window and the forecast date, $\varepsilon_t=\sigma_tu_t$ for $t=1,\dots,T+1$, where (i) the $u_t$ are independent of each other and of $\F_0$, with mean zero, unit variance and a density whose Stein kernel $\tau$ is continuously differentiable; (ii) $\sigma_t^2=h_t(u_1,\dots,u_{t-1};\F_0)>0$ with $h_t$ twice continuously differentiable in the shocks; (iii) the features' own shocks are independent of $(u_1,\dots,u_{T+1})$; (iv) $\E u_t^8<\infty$, and the weights, their first and second derivatives in $u$ and the volatility Jacobians have finite fourth moments given $\F_0$.
\end{assumption}

Part (ii) covers GARCH, EGARCH and GJR recursions with parameters fixed given $\F_0$. The eighth moment in (iv) cannot be dispensed with: when a forecast-row feature loads on the last observation outside the benchmark's span, even $d^{\mathrm{NC}}$ has infinite variance if $\E u_t^8=\infty$ (Proposition~\ref{prop:eight}).

\begin{lemma}[Stein's identities in the standardised shocks]\label{clem:stein}
Under Assumption~\ref{cass:vol}, with $\tau$ given by~\eqref{ceq:taut} or $\tau\equiv1$, for weakly differentiable $f$, $g$ with the stated moments, and conditionally on $\F_0$,
\begin{align*}
\E[E'f]&=\E\,\tr(D_\tau J^u_f),\\
\E\big[(E'f-\tr D_\tau J^u_f)(E'g-\tr D_\tau J^u_g)\big]&=\E\big[f'D_\tau D_\sigma^2g\big]+\E\,\tr(D_\tau J^u_fD_\tau J^u_g),
\end{align*}
\end{lemma}

The first identity is the one-dimensional kernel identity applied coordinate by coordinate, using that $\sigma_t$ does not depend on $u_t$. The second gives the exact second moment of the centred noise. The derivatives of the kernel cancel in it for any differentiable kernel; the restriction to~\eqref{ceq:taut} is needed only for the moment bounds in the proof. With Gaussian shocks and constant volatility, $\tau\equiv1$, $\Gamma=0$ and $\Lambda=\sigma I$, so $J^u_f=\sigma^2J_f$ and the lemma returns the two identities above.

Applying the lemma to $f=a$ and $g=q$ centres the two forecasts: $\hat y_1^\tau=\hat y_1-\tr(D_\tau J^u_q)$ and $\hat y_2^\tau=\hat y_1^\tau+a'Y-\tr(D_\tau J^u_a)$. Two statistics can be built from them. The first extends the companion paper's comparison of squared errors,
\begin{equation}\label{ceq:dtau}
d^{\tau}=(y_{T+1}-\hat y_1^{\tau})^2-(y_{T+1}-\hat y_2^{\tau})^2+\sum_t\tau_t\sigma_t^2\,a_t(a_t+2q_t)+\tr(D_\tau J^u_aD_\tau J^u_a)+2\tr(D_\tau J^u_qD_\tau J^u_a),
\end{equation}
which credits the larger model with the exact second moment of its noise. The second is the encompassing form, the product of the benchmark's corrected error and the corrected increment,
\begin{equation}\label{ceq:dE}
d^{E}=2(y_{T+1}-\hat y_1^{\tau})(\hat y_2^{\tau}-\hat y_1^{\tau})+2\sum_t\tau_t\sigma_t^2\,q_ta_t+2\tr(D_\tau J^u_qD_\tau J^u_a),
\end{equation}
whose last two terms correct for the covariance between the noises of the two forecasts.

\begin{theorem}[Exact centring]\label{cthm:centring}
Under Assumptions~\ref{cass:design} and~\ref{cass:vol}, with $\tau$ given by~\eqref{ceq:taut} or $\tau\equiv1$, $\E[d^\tau\mid\F_0]=0$ and $\E[d^E\mid\F_0]=0$.
\end{theorem}

The theorem has no remainder: both corrections are exact at every forecast origin and for every window length, not to first order in $P/T$ or $1/T$. The two statistics differ by one term. Writing $V_f=E'f-\tr(D_\tau J^u_f)$ for the centred noise of a weight vector $f$, so that $\hat y_2^\tau-\hat y_1^\tau=V_a$ at the sharp null,
\begin{equation}\label{ceq:decomp}
d^\tau=d^E-N,\qquad N=(\hat y_2^\tau-\hat y_1^\tau)^2-\sum_t\tau_t\sigma_t^2a_t^2-\tr(D_\tau J^u_aD_\tau J^u_a),
\end{equation}
an identity that holds with or without a signal; at the sharp null the first term of $N$ is $V_a^2$, and $\E[N\mid\F_0]=0$ by the second identity of Lemma~\ref{clem:stein} with $f=g=a$. $N$ is the penalty the larger model pays in squared error for its own noise, net of the credit for it. At the sharp null it has mean zero and carries no information about the null, but it is a quadratic form in the window's innovations, and Section~\ref{csec:inference} shows that it dominates the variance of $d^\tau$ when the features are persistent. The test is therefore built on $d^E$.

With weights fixed given $\F_0$, Gaussian shocks and constant variance, the corrections in~\eqref{ceq:dE} vanish, since $\sigma^2q'a=0$ and the Jacobians are zero, and $d^E$ is twice the encompassing statistic $e_1(e_1-e_2)$ of \citet{harvey1998tests}, which is the adjusted squared-error differential of \citet{clark2006using}. With an autoregressive benchmark the weights move with the innovations, and the corrections are what keep the statistic centred. In~\eqref{ceq:dtau}, the noise credit puts weight $\tau_t\sigma_t^2=\{\varepsilon_t^2+(\nu-2)\sigma_t^2\}/(\nu-1)$ on each date, a mixture of the squared innovation and the conditional variance; under constant volatility and Gaussian shocks $d^\tau$ is $d^{\mathrm{S2}}$ of~\eqref{ceq:dS2}, and with $J_a=J_q=0$ it is $d^{\mathrm{NC}}$.

What a fixed-variance statistic leaves out is the feedback $\Gamma$: a shock that raises later volatility moves later innovations, and through them the weights. A statistic that ignores it is miscentred under GARCH by an amount that, multiplied by $\sqrt n$, drives the rejection probability to one (Proposition~\ref{prop:nonunif}). Every ingredient of~\eqref{ceq:dE} is available in closed form: the weight Jacobians from the data, the benchmark's impulse response and the feature responses, the feedback from a recursion in the GARCH parameters at a cost of $O(T^2)$ per origin, and $\tau$ from $\nu$. The theorem takes these nuisance parameters as known. Section~\ref{csec:inference} estimates them on a sample that ends before each window. Given $\F_0$ the estimates are then constants, so the dependence of the weights on the window's innovations is still corrected exactly, and the estimation error enters the score only through a smooth function of $\hat\theta-\theta$, whose effect Theorem~\ref{cthm:feasible} accounts for.

\section{The test}\label{csec:inference}

Theorem~\ref{cthm:centring} holds at one origin and at the true nuisance parameters. A test needs a limit theory for the average of the differential over many origins, estimates of the nuisance parameters that leave the centring intact, and a studentisation that is accurate for a skewed and heavy-tailed score. Because the centring is exact at every origin, what is left is a problem of estimated nuisance parameters, of the kind \citet{west1996asymptotic} solved.

\subsection{The feasible test}\label{csec:pilot}

The test averages the differential over $n$ rolling origins $t=1,\dots,n$, each with a window of the $T$ preceding dates. The nuisance parameter $\theta$ collects the benchmark coefficients, the feature responses, the GARCH parameters $(\omega,\alpha,\beta^{\mathrm g})$ and $\nu$. At origin $t$ I estimate all of them on every date before the window: the benchmark and the response regressions by least squares, the GARCH parameters by Gaussian quasi-maximum likelihood on the benchmark's residuals, and $\nu$ by Student-$t$ maximum likelihood on the standardised residuals. The pilot of origin $t$ has $R_t=R+t-1$ dates and ends before the window, so $\hat\theta_t$ is $\F_0$-measurable for that origin: the corrections for the window's innovations are computed at a value of the nuisance parameter that is fixed given $\F_0$, and the only effect of estimating it is the difference $d^E_t(\hat\theta_t)-d^E_t(\theta)$, which the expansion below controls. The feasible score is $\hat d_t=d^E_t(\hat\theta_t)$, the encompassing statistic~\eqref{ceq:dE} at the pilot estimates.

The pilot expands for two reasons. A pilot of fixed length would leave a bias of order $\sqrt n$ times its second-order error, which no studentisation removes; an expanding one makes that error $O(n^{-1/2})$. And at the persistence of daily variance the GARCH step is close to weak identification on a short sample, with the identification strength $\alpha\sqrt{R_t}$ small \citep{andrews2012estimation}; an expanding pilot strengthens it with every origin. The kernel adds little to the pilot's sampling variation: $\tau$ is affine in $1/(\nu-1)$ with $\E\tau(u)=1$ for every $\nu$, so the derivative of $\E d^E$ in $\nu$ involves only the dependence between $u_t^2$ and the coefficients that multiply $\tau(u_t)$.

The first-order effect of the pilot has the structure of the recursive scheme of \citet{west1996asymptotic}. Let $\zeta_s$ be the influence of date $s$ on $\hat\theta$, so that $\hat\theta_t-\theta=R_t^{-1}\sum_{s\le R_t}\zeta_s+e_t$; for the GARCH step it is $(\E D_sD_s')^{-1}D_s(u_s^2-1)$ with $D_s=\partial\log\sigma_s^2/\partial\theta_{\mathrm g}$, and for the least-squares steps it is the usual score. Let $G=\E\nabla_\theta d^E_t$; let $V_d=\gamma_0+2\sum_{h=1}^T\gamma_h$ be the long-run variance of $d^E_t$, whose autocovariances vanish beyond lag $T$ because $\E[d^E_t\mid\F_{t-T-1}]=0$; let $\Xi=\sum_{s\in W_t}\E[\zeta_sd^E_t]$ over the $T+1$ dates $W_t$ of origin $t$; and put $\pi=\lim n/R$ and $\lambda(\pi)=2\{1-\pi^{-1}\ln(1+\pi)\}$.

\begin{assumption}[Class of laws]\label{cass:class}
$\mathcal Q$ is a class of laws of $(y_t,\sigma_t^2,x_t)$ under each of which Assumptions~\ref{cass:design} and~\ref{cass:vol} hold at every origin, the recursion is GARCH(1,1) and the shocks are standardised Student $t_\nu$, and: (i) the benchmark's companion matrix has spectral radius at most $1-\delta$, and $\omega\ge\delta$, $\alpha\ge\delta$, $\delta\le\beta^{\mathrm g}\le1-\delta$, $\E(\beta^{\mathrm g}+\alpha u_t^2)^4\le1-\delta$; (ii) $\nu\in[8+\delta,\bar\nu]$ with $\bar\nu<\infty$; (iii) $\theta_Q$ lies in a compact set whose interior contains its $\delta$-neighbourhood; (iv) the second-moment matrix of each response regression's regressors has smallest eigenvalue at least $\delta$, and the response projection is the feature's dynamic equation.
\end{assumption}

\begin{assumption}[Regularity]\label{cass:reg}
(i) The feature noise $\xi$ is strictly stationary and geometrically $\beta$-mixing with constants common to $\mathcal Q$, and $\sup_Q\E_Q|\xi_{p,t}|^{8+2\delta}<\infty$; (ii) $\sup_Q\E_Q|d^E_t|^{2+\delta/5}+\sup_Q\E_Q\|\nabla_\theta d^E_t(\theta_Q)\|^{2+\delta/5}<\infty$ and $\sup_Q\E_Q\sup_{\|\theta-\theta_Q\|\le\delta}\|\nabla^2_\theta d^E_t(\theta)\|<\infty$; (iii) $\inf_{Q\in\mathcal Q}V_Q>0$, with $V_Q$ the variance in Theorem~\ref{cthm:feasible}; (iv) $n/R\to\pi\in[0,\infty)$.
\end{assumption}

Assumption~\ref{cass:class} is primitive and describes the models the test covers. Its bounds keep the class away from the two boundaries of the GARCH-$t$ family at which the pilot is not regular: $\alpha=0$, where $\beta^{\mathrm g}$ is not identified, and $\nu=\infty$, where the information about $\nu$ vanishes. Laws arbitrarily close to Gaussian are in the class; only the limit is not. Under part (i) the process is geometrically $\beta$-mixing with constants that are the same for every law in the class. Assumption~\ref{cass:reg} collects what the proofs use beyond it. Part (ii) is a moment condition on the score itself, stated as an assumption because its reduction to primitives is not complete (Section~\ref{app:sharp} of the supplement). Its price in shock moments is exact. When the benchmark regresses on $y_T$ and a forecast-row feature loads on it outside the benchmark's span, the benchmark's estimation error $q'E$ and the increment's noise $a'E$ each contain a term in $\varepsilon_T^2$, so $d^E$ contains $\varepsilon_T^4$ with a coefficient that no correction removes, and $\E|d^E_t|^p<\infty$ requires $\nu>4p$ (Lemma~\ref{lem:momE}). Part (ii) therefore needs $\nu>8+4\delta/5$, which the class's bound $\nu\ge8+\delta$ allows; with the exponent $2+\delta$ it would not. The squared-error form has the same price (Proposition~\ref{prop:eight}): the encompassing form gains variance, not moments.

\begin{theorem}[The feasible statistic]\label{cthm:feasible}
Under Assumptions~\ref{cass:class} and~\ref{cass:reg}, at the sharp null,
\[
\sup_{Q\in\mathcal Q}\sup_{x}\Big|Q\Big(n^{-1/2}\sum_{t=1}^n\hat d_t\le x\,V_Q^{1/2}\Big)-\Phi(x)\Big|\to0,\qquad V_Q=V_d+\lambda(\pi)\big(G'\Omega_\zeta G+G'\Xi\big),
\]
with $\Omega_\zeta=\E\zeta_s\zeta_s'$. If $\hat V$ is the estimator~\eqref{ceq:VB} below, $\hat V/V_Q\to1$ in probability uniformly over $\mathcal Q$, and the test that rejects when $\sqrt n\,\bar d_n/\hat V^{1/2}$ exceeds the $1-\varsigma$ normal quantile has asymptotic size $\varsigma$ uniformly over $\mathcal Q$.
\end{theorem}

The variance has the form of \citet[Theorem~4.1]{west1996asymptotic} for a recursive scheme, with his $\Pi(\pi)=\lambda(\pi)/2$; the proof derives the weights directly, because $d^E_t$ is a delayed martingale difference with fewer moments than his conditions require. Uniform size follows from the pointwise argument applied along an arbitrary sequence of laws: a bias that vanishes pointwise can be of order one along such a sequence \citep{andrews2020generic}, but here there is none, and the uniform ingredients are a central limit theorem for mixing arrays, the expansion of the pilot and the bounds on $V_Q$. The limit holds the window length and the number of features fixed as the number of origins grows. Because the centring is exact at every $(T,P)$, this is the limit the test needs, and Section~\ref{sec:simulations} checks it at the window lengths and dimensions of the application; letting $T$ or $P$ grow with $n$ would require moment and mixing bounds uniform in the dimension, which Assumption~\ref{cass:reg} does not provide.

The variance is estimated in calendar time, so that a single kernel estimate captures $V_d$, the pilot term and the cross term together. Put $\varpi_s=n^{-1/2}\sum_{t:\,R_t\ge s}R_t^{-1}$, the weight with which date $s$ enters the average of the pilot errors, and $\hat\xi_s=\hat G'\hat\zeta_s$. Let $\tilde d_t=\hat d_t-R_t^{-1}\sum_{s\le R_t}\hat\xi_s$, and form the series $w_i$ that equals $\tilde d_t-n^{-1}\sum_{t'}\tilde d_{t'}$ at the forecast date $i$ of origin $t$, plus $\sqrt n\,\varpi_i\hat\xi_i$ at every pilot date $i$. Then
\begin{equation}\label{ceq:VB}
\hat V=\frac1n\sum_{|h|\le b_n}\Big(1-\frac{|h|}{b_n+1}\Big)\sum_iw_iw_{i+h},\qquad b_n\ge T,\ b_n\to\infty,\ b_n/n\to0,
\end{equation}
which is nonnegative in every sample.

The theorem holds for the squared-error form $d^\tau$ as well, with its own variance, and the choice between the two is a choice of variance. The choice also decides how well the asymptotics describe a sample of realistic length: Section~\ref{sec:simulations} finds the test on $d^E$ close to its nominal size in every design, and the test on $d^\tau$ over-rejecting where its variance is dominated by the noise penalty. By~\eqref{ceq:decomp} the two scores differ by $N$, the noise penalty net of its credit, which has mean zero at the sharp null: adding it to $d^E$ adds variance and no information. Its variance is not small. $N$ is a quadratic form in the window's innovations, and nearby origins share most of their windows, so when the features are persistent the weight a date receives is similar in every window that contains it and the contributions of $N$ accumulate across origins. Its long-run variance then grows with the number of origins whose weights overlap, while that of the leading term of $d^E$, a martingale difference, does not. The next proposition makes this precise in the setting where both forms are exactly centred without Jacobian corrections, so that the comparison isolates the noise penalty. Write $\mathcal V_n(x)=n^{-1}\Var(\sum_{t\le n}x_t\mid\F_0)$ for the variance of a scaled sum over origins, and $a^{(t)}$, $q^{(t)}$ for the weights of origin $t$, indexed by calendar date.

\begin{proposition}[The cost of the noise penalty]\label{cprop:eff}
Let the innovations be Gaussian with constant variance $\sigma^2$, and let the weights of every origin be fixed given $\F_0$, with $H$ of fixed dimension $k$. Suppose that, uniformly in $t$, $\|a^{(t)}\|=\|a\|(1+o(1))$, $\max_s|a^{(t)}_s|\le C\|a\|T^{-1/2}$, $\|q^{(t)}\|^2\le Ck/T$ and $\max_s|q^{(t)}_s|\le Ck/T$, and let
\[
m_n=\frac1{n\|a\|^4}\sum_{t,t'\le n}\big(a^{(t)\prime}a^{(t')}\big)^2,
\]
the inner products being over the dates the two windows share. Then $\mathcal V_n(N)=2\sigma^4\|a\|^4m_n$, $\mathcal V_n(d^E)=O(\sigma^4k\|a\|^2)$ and
\[
\mathcal V_n(d^\tau)=\mathcal V_n(d^E)+2\sigma^4\|a\|^4m_n+O\big(\sigma^4\sqrt k\,\|a\|^3m_n^{1/2}\big).
\]
In particular: (a) if $\|a\|^2m_n/k\to\infty$, then $\mathcal V_n(d^\tau)=2\sigma^4\|a\|^4m_n(1+o(1))$ and $\mathcal V_n(d^\tau)/\mathcal V_n(d^E)\to\infty$; (b) if $\|a\|^2m_n\to0$, then $\mathcal V_n(d^\tau)-\mathcal V_n(d^E)=o(\sigma^4\|a\|^2)$, so that the two long-run variances are equivalent whenever $\mathcal V_n(d^E)\ge c\,\sigma^4\|a\|^2$.
\end{proposition}

The quantity $m_n$ is at least $1+o(1)$, from the terms with $t'=t$, and at most $2T(1+o(1))$. It is the effective number of origins whose weights overlap with those of a given one, and it equals the ratio of the long-run variance of $N$ to its variance at a single origin, so it can be estimated from the data. Two cases fix ideas. If the weights persist across windows, $a^{(t)\prime}a^{(t+h)}=\|a\|^2(1-|h|/T)(1+o(1))$ for $|h|<T$, then $m_n=\tfrac23T(1+o(1))$ when $T/n\to0$, and part (a) gives $\mathcal V_n(d^\tau)=\tfrac43T\sigma^4\|a\|^4(1+o(1))$ as soon as $T\|a\|^2/k\to\infty$: the squared-error form is less efficient by a factor of the order of the enlargement's effective dimension $T\|a\|^2$. If instead the overlaps are of the size that independent feature rows give, $|a^{(t)\prime}a^{(t+h)}|\le C\|a\|^2T^{-1/2}$ for $h\neq0$, then $m_n\le1+2C^2$ and the two forms differ by $O(\sigma^4\sqrt k\|a\|^3)$. What decides the comparison is therefore the product $\|a\|^2m_n$ of the noise load and the overlap: a large enlargement whose weights do not persist costs nothing, and neither does a small one whose weights do. With fixed weights $d^\tau$ is the fixed-weight statistic $d^{\mathrm{NC}}$ and $d^E$ is twice the encompassing statistic of \citet{harvey1998tests}, so the proposition is also an analytical account, in a regime where estimation error does not vanish, of the power advantage of encompassing tests over tests of equal squared error that \citet{clark2001tests} found by simulation, and of when that advantage is large. The same term is what makes the studentised $d^\tau$ skewed and its variance estimate unreliable in samples of realistic size. Weights that move with the innovations, as they do with an autoregressive benchmark, leave the conclusion intact as long as their random part is small in the following sense. Let $a^{0(t)}$ and $q^{0(t)}$ be weights that are measurable with respect to a $\sigma$-field independent of the innovations, with $q^{0(t)\prime}a^{0(t)}=0$, and let $d^{E,0}_t$ and $N^0_t$ be the encompassing statistic and the noise penalty computed with them.

\begin{corollary}[Innovation-dependent weights]\label{ccor:eff}
Let the innovations be Gaussian with constant variance $\sigma^2$. Suppose the weights $a^{0(t)}$, $q^{0(t)}$ satisfy the conditions of Proposition~\ref{cprop:eff}, with overlap $m^0_n$ and $\|a\|^2m^0_n/k\to\infty$, and that, uniformly in $t$, $\Var(d^E_t-d^{E,0}_t)\le C\sigma^4k\|a\|^2/T$ and $\Var(N_t-N^0_t)=o(\sigma^4\|a\|^4m^0_n/T)$. Then $\mathcal V_n(d^\tau)=2\sigma^4\|a\|^4m^0_n(1+o(1))$ and $\mathcal V_n(d^E)=O(\sigma^4k\|a\|^2)$.
\end{corollary}

The two conditions say that the random part of the weights changes the encompassing statistic by less than its own scale and the noise penalty by less than its own. If the weights differ from fixed ones by $\Delta a$ with $\E\|\Delta a\|^2$ of order $\|a\|^2/T$, the size of the sampling variation of an autoregression's coefficients relative to their values, both hold. In the autoregressive example of Section~\ref{csec:setting}, with $a^0$ and $q^0$ the weights of the intercept-only benchmark, $P=T/10$ and $T$ between 125 and 500, the ratio $T\,\E\|\Delta a\|^2/\E\|a^0\|^2$ is about 1 with white-noise features and about 7 with features of persistence 0.9; in both cases $\Var(d^E_t-d^{E,0}_t)\,T/(k\,\E\|a^0\|^2)$ stays between 3 and 15 and $\Var(N_t-N^0_t)/\E\|a^0\|^4$, which the corollary needs to be small relative to $m^0_n/T$, falls with $T$, to 0.006 and 0.06 at $T=500$. With persistence 0.99 the second ratio is still between 0.14 and 0.61 at these window lengths, so for features that close to a unit root the corollary describes the limit but not the windows used here. Table~\ref{tab:coreff} of the supplement reports the check. The designs of Section~\ref{sec:simulations}, which add GARCH and Student shocks, report the ratio of the two long-run variances beside the estimated overlap, the ratio of the long-run to the single-origin variance of $N$.

The normal test needs no resampling. A block bootstrap-$t$ on the calendar-time series $w_i$ is valid under a moment condition that Lemma~\ref{lem:momE} places at $\nu>24+4\delta$, outside the class (Section~\ref{sec:boot} of the supplement). In the designs of Section~\ref{sec:simulations} the one-sided normal test is already close to its nominal size, and I do not use the bootstrap.

The test is one-sided. A positive mean of $d^E$ means that the enlarged forecast adds to the benchmark, and a negative one, which the sharp null also excludes, would mean only that the corrected enlargement adds noise; it is not the alternative a forecaster wants to detect, and the one-sided test spends its level where that alternative lies. Algorithm~\ref{calg:test} collects the steps. Everything in it is computed from the data and the pilot estimates; the only choices left to the user are the penalty, fixed before the data are seen, and the bandwidth $b_n$.

\begin{algorithm}[t]
\caption{The test of the sharp null}\label{calg:test}
\small
\begin{description}[leftmargin=4.6em,labelwidth=4em,labelsep=0.6em,itemsep=1pt,font=\normalfont\itshape]
\item[Input] The target and features; the benchmark's lags; the penalty $\tilde z$, fixed in advance; the window length $T$; the level $\varsigma$; the bandwidth $b_n=2T$.
\item[Output] The statistic $\sqrt n\,\bar d_n/\hat V^{1/2}$ and the decision.
\end{description}
\vspace{2pt}\hrule\vspace{4pt}
\begin{enumerate}[label=\arabic*:,leftmargin=2.2em,itemsep=2pt]
\item \textbf{for} each origin $t=1,\dots,n$ \textbf{do}
\begin{enumerate}[label=\arabic{enumi}.\arabic*:,leftmargin=2.6em,itemsep=1pt]
\item On the $R_t$ dates before the window, fit the benchmark and the response regressions by least squares, the GARCH(1,1) by Gaussian quasi-maximum likelihood on the benchmark's residuals, and $\nu$ by Student-$t$ maximum likelihood on the standardised residuals; call the estimates $\hat\theta_t$.
\item On the window, at $\hat\theta_t$, form $a$ and $q$ by~\eqref{ceq:forecasts}, the Jacobians $J_a$ and $J_q$, the conditional variances $\sigma_s^2$ and the feedback $\Gamma$, the standardised shocks $u_s$ and the kernels $\tau(u_s)$ by~\eqref{ceq:taut}.
\item Compute $\hat d_t=d^E_t(\hat\theta_t)$ by~\eqref{ceq:dE}.
\end{enumerate}
\textbf{end for}
\item Compute the influences $\hat\zeta_s$ at the last pilot, the gradient $\hat G$ as the average of $\nabla_\theta\hat d_t$ over an evenly spaced subset of origins whose size grows with $n$ ($300$ origins in Sections~\ref{sec:simulations} and~\ref{sec:application}), and $\hat\xi_s=\hat G'\hat\zeta_s$; form the calendar-time series $w_i$ of Section~\ref{csec:pilot}.
\item Compute $\hat V$ by~\eqref{ceq:VB} with $b_n=2T$.
\item Reject the sharp null when $\sqrt n\,\bar d_n/\hat V^{1/2}>z_{1-\varsigma}$.
\end{enumerate}
\end{algorithm}

\subsection{Power}\label{csec:power}

Three things have to be settled away from the sharp null: what the test detects, how the pilot, which is now fitted to data that carry the signal, changes it, and how much power the encompassing form gains over the squared-error form. Let the target carry a signal that is independent of the innovations,
\begin{equation}\label{ceq:signal}
y_t=h_t'\beta+\mu_t+\varepsilon_t,
\end{equation}
with $(\mu_t)$ a measurable function of the feature noise $\xi$; the lags in $H$ and $h$ then carry the signal as well. At an origin, write $F=\mu_{T+1}-q'\mu$ for the benchmark's systematic error and $A_\mu=a'\mu$ for the enlargement's systematic increment, with $\mu$ the window's signal. Under~\eqref{ceq:signal} the pilot estimates converge to pseudo-true values $\theta_n$ that need not equal $\theta_Q$, and the score is evaluated there.

\begin{assumption}[Local alternatives]\label{cass:local}
$Q_n$ is a sequence of laws, each equal to a law $Q\in\mathcal Q$ except for a signal~\eqref{ceq:signal} with $\sup_t\E_{Q_n}|\mu_t|^{8+2\delta}\to0$. Along $Q_n$: (i) Assumption~\ref{cass:reg}(i), (ii) and (iv) hold with constants that do not depend on $n$; (ii) the pilot estimates satisfy the expansion of Lemma~\ref{lem:unifpilot} around $\theta_n$, with influences of the same form, and $\theta_n\to\theta_Q$; (iii) $\sqrt n\,\kappa_n\to\kappa\in\mathbb R$, where $\kappa_n=n^{-1}\sum_{t\le n}\E_{Q_n}d^E_t(\theta_n)$.
\end{assumption}

\begin{theorem}[Power]\label{cthm:power}
(a) Under Assumptions~\ref{cass:class}, \ref{cass:reg} and~\ref{cass:local}, $\sqrt n\,\bar d_n/\hat V^{1/2}\Rightarrow N(\kappa/V_Q^{1/2},1)$, so the test of Algorithm~\ref{calg:test} has asymptotic power $1-\Phi(z_{1-\varsigma}-\kappa/V_Q^{1/2})$. (b) Let $Q^\ast$ be a law with a fixed signal~\eqref{ceq:signal} under which the pilot expands around $\theta^\ast$, Assumption~\ref{cass:reg}(i), (ii) and (iv) hold, $\hat V\to V^\ast<\infty$ in probability and $n^{-1}\sum_t\E_{Q^\ast}d^E_t(\theta^\ast)\to\kappa^\ast$. If $V^\ast>0$, the test rejects with probability tending to one when $\kappa^\ast>0$ and with probability tending to zero when $\kappa^\ast<0$.
\end{theorem}

The drift $\kappa$ is the limit of the mean of the score at the pilot's pseudo-true values, and it has two parts. The first is the mean at the true parameters. In the Gaussian case with constant variance, Stein's identity applied to the two cross terms gives
\begin{equation}\label{ceq:drift}
\E[d^E\mid\F_0]=2\,\E\big[FA_\mu\mid\F_0\big]-2\sigma^2\,\E\big[(J_qa+J_aq)'\mu\mid\F_0\big]:
\end{equation}
the covariance between the benchmark's systematic error and the enlargement's systematic increment, which is the population content of forecast encompassing, less an interaction between the signal and the noise. The interaction arises because the benchmark's lagged targets absorb part of the signal, and how much they absorb moves with the enlargement's noise; it vanishes when the weights do not depend on the innovations. The second part is $G'(\theta_n-\theta_Q)$, the effect of the signal on the pilot, which is of the order of the signal's projection on the benchmark's regressors in the pre-window sample. Both parts are computable for a given design, and Section~\ref{sec:simulations} reports them beside the power. Because the mean is not the accuracy gain, a rejection is evidence against the sharp null of no incremental signal and not a statement that the larger model forecasts better; there are stationary designs in which the accuracy gain is negative and both forms reject with probability tending to one, the encompassing form at every penalty (Proposition~\ref{prop:counter} of the supplement), and every result in Section~\ref{sec:application} is stated as a rejection of the sharp null.

The power advantage of the encompassing form can be stated exactly in the setting of Proposition~\ref{cprop:eff}. There the score has no nuisance parameter, $d^\tau=d^E-N$, and, with the signal $\F_0$-measurable, the means of $d^E_t$ and $N_t$ are $2F_tA_{\mu,t}$ and $A_{\mu,t}^2$. Let $m^E_n=n^{-1}\sum_t2F_tA_{\mu,t}$ and $m^N_n=n^{-1}\sum_tA_{\mu,t}^2$, and define the efficacies $e^E_n=\sqrt n\,m^E_n/\mathcal V_n(d^E)^{1/2}$ and $e^\tau_n=\sqrt n\,(m^E_n-m^N_n)/\mathcal V_n(d^\tau)^{1/2}$, the drifts of the two studentised statistics in standard deviations.

\begin{corollary}[The power cost of the noise penalty]\label{ccor:power}
In the setting of Proposition~\ref{cprop:eff}, with an $\F_0$-measurable signal and $m^E_n>0$,
\[
\frac{e^\tau_n}{e^E_n}=\Big(1-\frac{m^N_n}{m^E_n}\Big)\Big(1+\frac{2\sigma^4\|a\|^4m_n+O(\sigma^4\sqrt k\|a\|^3m_n^{1/2})}{\mathcal V_n(d^E)}\Big)^{-1/2},
\]
where the variances are those at the sharp null; the signal adds to them terms that are linear in $\max_t(F_t^2+A_{\mu,t}^2)$ and vanish along local alternatives with $T$ fixed. The first factor is below one whenever $A_\mu\ne0$. The second tends to zero under Proposition~\ref{cprop:eff}(a), so that along any sequence on which $e^E_n$ converges and $m^N_n/m^E_n$ stays bounded, $e^\tau_n\to0$, and when the two studentised statistics are asymptotically normal, as they are under the spectral condition of the linear-quadratic central limit theorem in \citet{fallahgoul2026noise}, the squared-error test's power tends to its size while the encompassing test's does not; under Proposition~\ref{cprop:eff}(b) it is $1+o(1)$.
\end{corollary}

The squared-error form loses power in two ways. Its centre is the accuracy gain $m^E_n-m^N_n$, smaller than the encompassing covariance by the systematic part of the noise penalty, and, when $\|a\|^2m_n$ is large, its variance carries the noise penalty's long-run variance; when $\|a\|^2m_n$ is small the second factor is close to one and can exceed it slightly, as in the lags designs of Section~\ref{sec:simulations}. The first loss is what the accuracy null of \citet{fallahgoul2026noise} is built to measure; for the sharp null it is waste. The second is the one Proposition~\ref{cprop:eff} quantifies.

\section{Simulations}\label{sec:simulations}

The simulations check, at the sample size of the application, that the one-sided test on $d^E$ has the size Theorem~\ref{cthm:feasible} promises with every nuisance parameter estimated, also when the features' response equations or the volatility recursion are misspecified as in the data; that the encompassing form saves variance where Proposition~\ref{cprop:eff} says it should, and only there; and that power compares as Theorem~\ref{cthm:power} and Corollary~\ref{ccor:power} predict. The designs and tables were set before any replication was drawn, and each table answers one of these questions.

\subsection{Designs}

The calibrated designs simulate series that resemble the data of Section~\ref{sec:application} and satisfy the sharp null exactly. The target follows the HAR fitted by least squares to the full sample of log realised variance, with persistence $\hat\beta_d+\hat\beta_w+\hat\beta_m=0.95$. Its innovations follow a GARCH(1,1) fitted by Gaussian quasi-maximum likelihood to the HAR residuals ($\hat\alpha=0.031$, $\hat\beta^{\mathrm g}=0.960$), driven by standardised Student-$t$ shocks with $\nu=9.4$, the value that matches the kurtosis of the standardised residuals. The enlargements are those of the application. In the own-lag designs the features are lags $2$ to $P+1$ of the target, with $P=25$ and $P=99$. In the estimator design each of five features is the target plus a measurement error that follows an AR(1) loading on the target's innovation, fitted to the difference between one of the other Risk Lab estimators and the target, with the error shocks resampled jointly from their residuals; each enters at lags $1$ to $5$, so $P=25$. In the implied-variance design the feature follows an ARX in its own lag and the target's current and previous values, fitted to the log squared VIX, and enters at lags $1$ to $5$. The HAR is then the conditional mean of the target given everything observed, so no enlargement carries incremental signal. Every replication simulates $7{,}711$ days, the length of the sample, and runs the procedure of Section~\ref{sec:application} unchanged.

These four designs lie inside the class of Assumption~\ref{cass:class}: the recursion is GARCH(1,1), the shocks are Student with $\nu$ inside $[8+\delta,\bar\nu]$, the persistence bounds hold, and the feature noise is an independent resampling from a bounded set, so it is stationary and mixing with every moment. Innovations driven by resampled standardised residuals, which have no density and so no Stein kernel, lie outside the class; I use them only in Section~\ref{sec:simmis}, to see what leaving the class costs.

\subsection{Size}\label{sec:calibsim}

Table~\ref{tab:size} reports the null distribution of the three statistics. The one-sided test on $d^E$ rejects in 4.0, 3.5, 7.0 and 5.5 percent of samples at the nominal 5 percent, within two Monte Carlo standard errors of the nominal level in every design, and its mean $t$-statistic is within $0.11$ of zero. The same test on $d^\tau$ rejects in 12.5 percent of samples in the estimator design and 10.0 percent in the implied-variance design, and close to or below the nominal level in the own-lag designs. Theorem~\ref{cthm:feasible} covers $d^\tau$ as well, so its over-rejection is a failure of the studentisation at this sample size, not of the centring. Where it is largest the noise penalty $N$ is heavy-tailed and persistent, with an estimated overlap of 34 origins, so the 6,600 origins carry about as much information on its mean as 200 independent ones, and it makes the mean of $d^\tau$ skewed and negatively correlated with $\hat V$. $d^E$ does not contain $N$. The test on $d^{\mathrm{NC}}$ fails in both directions: with a fixed-weight credit its centre is off by the Stein terms of Proposition~\ref{cprop:bias}, so it rejects in 19 percent of the samples in the estimator design, with a standard deviation of its $t$-statistic of $2.05$, and almost never in the other three, where its mean $t$-statistic lies between $-0.6$ and $-2.4$. The standard deviation of the $t$-statistic of $d^E$ exceeds one by at most $0.14$, and the excess sits in the lower tail: the mean of $d^E$ is right-skewed and positively correlated with $\hat V$, which inflates the lower tail and leaves the upper tail, which the one-sided test uses, near the nominal level. A two-sided test at 5 percent would reject in 5.0, 5.5, 9.5 and 4.0 percent of samples.

\begin{table}[t]
\centering
\caption{Size of the one-sided tests}\label{tab:size}
\begin{tabular}{llcccccc}
\toprule
& & \multicolumn{2}{c}{$t$-statistic} & \multicolumn{3}{c}{Rejection rate (\%)} & \\
\cmidrule(lr){3-4}\cmidrule(lr){5-7}
Design & Statistic & Mean & s.d. & 1\% & 5\% & 10\% & 95\% quantile\\
\midrule
Estimators & $d^E$ & $-0.11$ & 1.03 & 1.5 & 4.0 & 8.5 & 1.46\\
 & $d^\tau$ & 0.28 & 1.14 & 4.5 & 12.5 & 20.5 & 2.26\\
 & $d^{\mathrm{NC}}$, Newey--West & $-0.15$ & 2.05 & 11.5 & 19.0 & 25.5 & --\\
\addlinespace
Implied variance & $d^E$ & $-0.03$ & 1.08 & 1.0 & 3.5 & 12.0 & 1.59\\
 & $d^\tau$ & 0.19 & 1.05 & 1.0 & 10.0 & 14.5 & 1.88\\
 & $d^{\mathrm{NC}}$, Newey--West & $-0.85$ & 1.03 & 0.0 & 1.0 & 3.5 & --\\
\addlinespace
Own lags, $P=25$ & $d^E$ & $-0.03$ & 1.14 & 1.5 & 7.0 & 11.5 & 1.81\\
 & $d^\tau$ & $-0.04$ & 1.03 & 1.5 & 2.5 & 10.5 & 1.49\\
 & $d^{\mathrm{NC}}$, Newey--West & $-0.62$ & 0.74 & 0.0 & 0.0 & 0.0 & --\\
\addlinespace
Own lags, $P=99$ & $d^E$ & 0.02 & 1.02 & 1.0 & 5.5 & 11.5 & 1.67\\
 & $d^\tau$ & 0.02 & 1.10 & 2.5 & 5.0 & 13.0 & 1.63\\
 & $d^{\mathrm{NC}}$, Newey--West & $-2.37$ & 0.80 & 0.0 & 0.0 & 0.0 & --\\
\bottomrule
\end{tabular}
\tabnotes{Calibrated GARCH-$t$ designs at the sharp null; $T=250$, about $6{,}600$ origins, 200 replications per design. $d^E$ and $d^\tau$: one-sided normal test of Algorithm~\ref{calg:test} with $\hat V$ of~\eqref{ceq:VB} at $b_n=2T$; $d^{\mathrm{NC}}$: fixed-weight credit with a Newey--West standard error. Last column: 95 percent quantile of the $t$-statistic across replications, used for the size-adjusted power in Table~\ref{tab:power}. Monte Carlo standard error of a rejection rate at the nominal level: 0.7, 1.5 and 2.1 percentage points at 1, 5 and 10 percent.}
\end{table}

\subsection{Efficiency}\label{sec:simeff}

\begin{figure}[t]
\centering
\includegraphics[width=\textwidth]{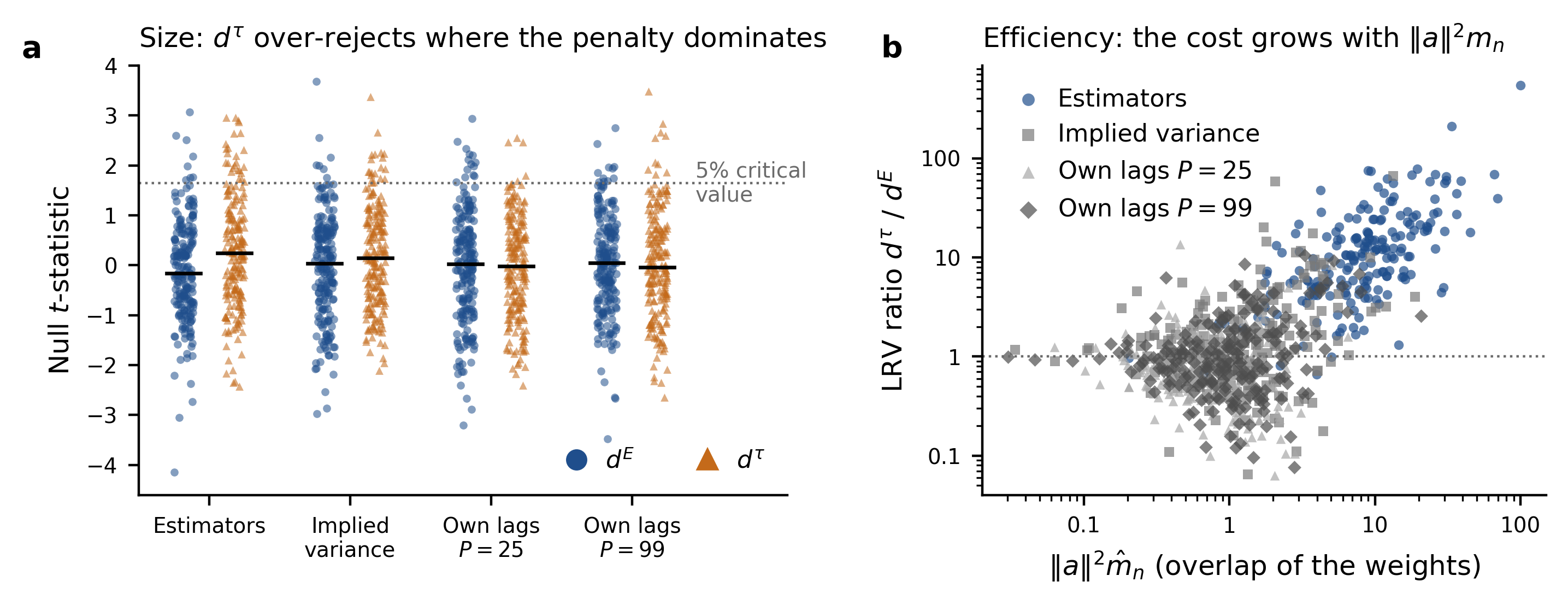}
\caption{Size and efficiency in the calibrated designs}\label{fig:sim}
\figurenotes{Calibrated GARCH-$t$ designs at the sharp null, 200 replications per design. (a) One-sided $t$-statistics of $d^E$ (circles) and $d^\tau$ (triangles), normal test with $\hat V$ at $b_n=2T$, one point per replication; bars mark medians; dotted line: the 5 percent critical value. (b) Per replication, the ratio of the batch-means long-run variances of $d^\tau$ and $d^E$ (blocks of $4T$) against $\|a\|^2\hat m_n$, both on logarithmic scales; dotted line: equal variance.}
\end{figure}

Proposition~\ref{cprop:eff} predicts that the squared-error form loses to the encompassing form by a factor of order $\|a\|^2m_n$, and that persistence of the weights matters only through that product. Table~\ref{tab:eff} bears this out. The ratio of long-run variances is 10.4 in the estimator design, where $\|a\|^2\hat m_n$ is 8.6, and between 0.6 and 1.3 in the other three, where $\|a\|^2\hat m_n$ is between 0.7 and 1.3. Persistence alone does not decide: in the implied-variance design the noise penalty is as persistent as in the estimator design, with a first-order autocorrelation of $0.64$ and an overlap of 35 origins, but the weights are small and the variance ratio is 1.3. Where $\|a\|^2\hat m_n$ is of order one the remainder of the proposition, of order $\sigma^4\sqrt k\|a\|^3m_n^{1/2}$, is as large as the penalty, and its sign decides the comparison; in the design with 25 own lags it is negative and the squared-error form is the less variable one, by a factor of 0.64. The autocorrelation of $N$ at half the window is close to zero in every design, so the overlap comes from nearby origins, as the proof of the proposition counts it. Figure~\ref{fig:sim} shows both results replication by replication.

\begin{table}[t]
\centering
\caption{The cost of the noise penalty}\label{tab:eff}
\begin{tabular}{lccccc}
\toprule
Design & $\mathcal V(d^\tau)/\mathcal V(d^E)$ & $\hat m_n$ & $\|a\|^2\hat m_n$ & $\rho_N(1)$ & $\rho_N(T/2)$\\
\midrule
Estimators & 10.38 [5.06, 19.18] & 33.8 & 8.57 [4.99, 13.40] & 0.64 & 0.02\\
Implied variance & 1.32 [0.66, 2.84] & 34.7 & 1.30 [0.68, 2.14] & 0.64 & 0.03\\
Own lags, $P=25$ & 0.64 [0.42, 1.05] & 7.0 & 0.69 [0.43, 1.15] & 0.11 & 0.01\\
Own lags, $P=99$ & 0.94 [0.56, 1.63] & 5.1 & 0.99 [0.57, 1.55] & 0.24 & 0.00\\
\bottomrule
\end{tabular}
\tabnotes{Same replications as Table~\ref{tab:size}; medians across replications, interquartile range in brackets. $\mathcal V$: batch-means long-run variance with blocks of $4T$. $N=d^E-d^\tau$ per origin; $\hat m_n=\mathcal V(N)/\mathrm{Var}(N)$, the estimated overlap of Proposition~\ref{cprop:eff}; $\|a\|^2$ from $\mathrm{Var}(N)=2\sigma^4\|a\|^4$ with $\sigma^2$ the unconditional innovation variance of the design, $\omega/(1-\alpha-\beta^{\mathrm g})$; $\rho_N(h)$: autocorrelation of $N$ at lag $h$.}
\end{table}

\subsection{Power}\label{sec:simpower}

Theorem~\ref{cthm:power} needs a signal that is independent of the innovations, and two of the designs have one to offer: the measurement errors of the estimator design and the noise of the implied-variance equation are resampled independently of the target's shocks. The target becomes $y_t=h_t'\beta+\mu_t+\varepsilon_t$ with $\mu_t=\lambda\,\mathrm{sd}(\varepsilon)\,\xi_{t-1}/\mathrm{sd}(\xi)$. In the implied-variance design $\xi$ is the noise of the feature's equation, which enters the feature's level one for one. In the estimator design the noise drives a nearly integrated measurement error, so $\xi$ is the noise-driven part of the first estimator's error; a signal of that persistence is largely predicted by the HAR's own lags, the interaction term in the drift of Theorem~\ref{cthm:power}, and takes a larger $\lambda$ to detect. Table~\ref{tab:power} reports two signal sizes per design, chosen on four calibration replications so that the encompassing test's power lies in the middle and at the top of the unit interval, with 30 replications per cell in the estimator design and 40 in the implied-variance design.

\begin{table}[t]
\centering
\caption{Power of the one-sided tests at the 5 percent level}\label{tab:power}
\begin{tabular}{llcccccc}
\toprule
& & \multicolumn{2}{c}{Rejection rate} & \multicolumn{2}{c}{Mean $t$} & & \\
\cmidrule(lr){3-4}\cmidrule(lr){5-6}
Design & $\lambda$ & $d^E$ & $d^\tau$ & $d^E$ & $d^\tau$ & $\dfrac{\mathcal V(d^\tau)}{\mathcal V(d^E)}$ & $\dfrac{\bar t^\tau}{\bar t^E}$: Cor.~\ref{ccor:power} / observed\\
\midrule
Estimators & 0.25 & 0.67 & 0.00 (0.00) & 2.04 & $-3.23$ & 11.5 & $-1.64$ / $-1.58$\\
           & 0.40 & 1.00 & 0.00 (0.00) & 3.29 & $-4.66$ & 12.9 & $-1.32$ / $-1.42$\\
Implied variance & 0.07 & 0.23 & 0.23 (0.17) & 1.10 & 1.06 & 0.99 & 0.78 / 0.97\\
                 & 0.12 & 0.88 & 0.58 (0.50) & 3.04 & 1.62 & 0.99 & 0.43 / 0.53\\
\bottomrule
\end{tabular}
\tabnotes{Calibrated GARCH-$t$ designs of Section~\ref{sec:calibsim} with the signal described in the text; $T=250$, about $6{,}600$ origins, procedure of Algorithm~\ref{calg:test}. Rejection rates of the one-sided normal test; in parentheses, the rate for $d^\tau$ with its own null 95 percent quantile from Table~\ref{tab:size} in place of $1.645$. $\mathcal V(d^\tau)/\mathcal V(d^E)$: median over replications of the ratio of batch-means long-run variances, blocks of $4T$, as in Table~\ref{tab:eff}. Last column: the efficacy ratio $(1-m^N/m^E)(\mathcal V(d^E)/\mathcal V(d^\tau))^{1/2}$ of Corollary~\ref{ccor:power}, with $m^E$ and $m^N$ the mean of $d^E$ and of $N=d^E-d^\tau$ across origins, against the ratio of the mean $t$-statistics. Standard error of a rejection rate near $0.5$: $0.09$ with 30 replications, $0.08$ with 40.}
\end{table}

The encompassing test detects both signals, and the squared-error test behaves as Corollary~\ref{ccor:power} predicts in both designs. In the estimator design it never rejects, at either signal size and with or without size adjustment, and its mean $t$-statistic is negative: the systematic part of the noise penalty is six times the encompassing covariance, so the enlarged model forecasts worse than the HAR although its predictors carry a signal the HAR does not use. This is the gap between the sharp null and the accuracy null of \citet{fallahgoul2026noise}, measured on the same paths. Its long-run variance is eleven to thirteen times that of $d^E$, the factor of Proposition~\ref{cprop:eff}. In the implied-variance design the overlap is small and the variance ratio is one, as the corollary allows when $\|a\|^2m_n$ is small; the encompassing form's advantage then comes from its centre alone and shows at the larger signal, $0.88$ against $0.58$. At the smaller signal the two rates are equal, $0.23$, and with its own null quantile the squared-error test rejects in $0.17$ of the samples. The efficacy ratio of the corollary, derived with Gaussian shocks and fixed weights, is within $0.2$ of the observed ratio of mean $t$-statistics in all four cells, and has the observed sign in each.

\subsection{Misspecification}\label{sec:simmis}

The statistics for the estimators and for implied variance correct for the response of each feature to the target's innovations through the linear projection of Section~\ref{sec:response}, and Assumption~\ref{cass:class}(iv) takes that projection to be the feature's dynamic equation. In the data it is not. Fitted to the same sample, the estimators' errors load on their own second lag ($t$ between 8 and 26) and on the target's squared innovation ($t$ up to 5.2), and log squared VIX loads on its second lag, the target's second lag, the squared innovation and its negative part ($|t|$ between 3.2 and 14.7). I rerun the estimator and implied-variance designs with these fitted equations, so that the features respond to the target's shocks nonlinearly and the projection that the procedure estimates is misspecified, and leave the procedure unchanged. The designs remain at the sharp null: the HAR is still the conditional mean of the target.

Panel~A of Table~\ref{tab:misspec} reports the result. The test on $d^E$ rejects in 4.5 and 3.0 percent of samples at the nominal 5 percent, against 4.0 and 3.5 percent with the linear equations, and its mean $t$-statistic is within $0.25$ of zero. The test on $d^\tau$ rejects in 18.5 percent of samples in the estimator design, against 12.5 percent with the linear equations, and its mean $t$-statistic rises to $0.44$. The Clark--West statistic stays near its nominal level in both designs. The correction terms, the mean over origins of the Clark--West differential minus $d^E$ at $\tilde z=1$, have mean $0.0000$, standard deviation $0.0032$ and maximum $0.0086$ across the 200 samples of the misspecified estimator design; in the data they are $0.017$ (Section~\ref{sec:application}). A misspecification of the size found in the data leaves the test on $d^E$ at its level and does not produce correction terms of the size observed.

The theory also takes the volatility recursion to be GARCH(1,1) with Student shocks. Fitted to the HAR residuals, an asymmetric GARCH adds nothing (likelihood-ratio statistic $0.13$), but the two-component model of \citet{engle1999long}, with a slowly moving long-run variance, raises the log-likelihood by 18, and the standardised residuals are skewed ($0.40$, against a standard error of $0.03$) with kurtosis $4.1$. Panel~B of Table~\ref{tab:misspec} draws the innovations from that fitted model, with shocks resampled from its own standardised residuals, so that the variance recursion, the symmetry of the shocks and the existence of a Stein kernel all fail, and leaves the procedure, which fits GARCH(1,1) with Student shocks, unchanged. The test on $d^E$ rejects in 2.5 and 6.0 percent of samples at the nominal 5 percent, with mean $t$-statistics within $0.05$ of zero. The test on $d^\tau$ rejects in 11.5 percent of samples in both designs, and the correction terms in the estimator design have mean $-0.0001$ and standard deviation $0.0036$. The exact centring holds for the recursion that the procedure estimates; when the truth differs, the statistic is evaluated at pseudo-true parameters and loses its exact centre, and at this sample size the loss does not move the test.

\begin{table}[t]
\centering
\caption{Size of the one-sided tests under misspecification}\label{tab:misspec}
\begin{tabular}{llcccccc}
\toprule
& & \multicolumn{2}{c}{$t$-statistic} & \multicolumn{3}{c}{Rejection rate (\%)} & \\
\cmidrule(lr){3-4}\cmidrule(lr){5-7}
Design & Statistic & Mean & s.d. & 1\% & 5\% & 10\% & 95\% quantile\\
\midrule
\multicolumn{8}{l}{\textit{A. Misspecified responses}}\\
Estimators & $d^E$ & 0.06 & 1.01 & 1.5 & 4.5 & 13.5 & 1.57\\
 & $d^\tau$ & 0.44 & 1.28 & 7.5 & 18.5 & 26.0 & 2.98\\
 & Clark--West, Newey--West & 0.06 & 0.92 & 0.5 & 3.5 & 8.0 & 1.58\\
\addlinespace
Implied variance & $d^E$ & $-0.25$ & 1.06 & 0.5 & 3.0 & 6.5 & 1.35\\
 & $d^\tau$ & 0.06 & 0.94 & 1.5 & 6.5 & 11.5 & 1.78\\
 & Clark--West, Newey--West & 0.15 & 0.98 & 1.5 & 5.5 & 13.0 & 1.78\\
\midrule
\multicolumn{8}{l}{\textit{B. Misspecified volatility}}\\
Estimators & $d^E$ & $-0.01$ & 0.97 & 0.0 & 2.5 & 8.0 & 1.44\\
 & $d^\tau$ & 0.34 & 1.22 & 6.0 & 11.5 & 18.0 & 2.53\\
 & Clark--West, Newey--West & 0.01 & 0.88 & 0.5 & 2.0 & 7.0 & 1.44\\
\addlinespace
Implied variance & $d^E$ & 0.05 & 1.08 & 0.5 & 6.0 & 12.0 & 1.70\\
 & $d^\tau$ & 0.35 & 1.12 & 6.0 & 11.5 & 17.0 & 2.41\\
 & Clark--West, Newey--West & 0.19 & 0.95 & 1.0 & 7.0 & 13.5 & 1.76\\
\bottomrule
\end{tabular}

\tabnotes{Estimator and implied-variance designs of Table~\ref{tab:size}. Panel~A: feature equations fitted to the data with second lags and squared and negative-part innovation terms. Panel~B: innovations from the two-component GARCH fitted to the HAR residuals, with shocks resampled from its standardised residuals. In both panels the procedure, including the GARCH(1,1)-$t$ pilot and the linear response projection, is unchanged. 200 replications per design. $d^E$ and $d^\tau$: one-sided normal test of Algorithm~\ref{calg:test} with $\hat V$ at $b_n=2T$; Clark--West: Newey--West standard error. Monte Carlo standard error of a rejection rate at the nominal level: 0.7, 1.5 and 2.1 percentage points at 1, 5 and 10 percent.}
\end{table}

\section{Application: realised variance of the S\&P~500 ETF}\label{sec:application}

The question of the introduction is whether predictors beyond the HAR improve the forecast of daily realised variance. I ask it for three sets of predictors that differ in how they relate to the target: further lags of the target, which the HAR's averages already summarise; other estimators of the same day's variance, which measure it with errors of their own; and implied variance, which responds to the day's shocks and has dynamics of its own. All three are covered by Assumption~\ref{cass:design}(iii), and the second and third are the persistent outside predictors for which Section~\ref{csec:setting} shows that the fixed-weight statistic fails.

\subsection{Data and procedure}

The data are daily realised variance for the SPDR S\&P~500 ETF from the Risk Lab maintained by Dacheng Xiu, $7{,}711$ trading days from 2 January 1996 to 9 October 2026, using the five-minute subsampled measure from trades. The Risk Lab's quasi-maximum-likelihood estimates fail on a few days early in the sample, returning a value near zero with a reported standard error many times larger; I treat such a value as missing, and carry the previous day's value forward, when its standard error exceeds ten times the estimate and its logarithm lies more than $2$ from the median of the four subsampled measures on that day. The rule changes $4$ days of the trade-based and $7$ days of the quote-based series, all but one of them in 1996 and 1997. The target is the next day's log realised variance, and the benchmark is the HAR of \citet{corsi2009simple}, fitted by least squares on each window,
\[
\hat y_{1,t}=\hat\beta_0+\hat\beta_d\,y_{t-1}+\hat\beta_w\,\bar y_{t-5:t-1}+\hat\beta_m\,\bar y_{t-22:t-1},
\]
where $\bar y_{t-k:t-1}$ is the average of the last $k$ values. The window has $T=250$ days and rolls forward one day at a time.

The enlarged model adds $P$ features, standardised with the window's moments and fitted by ridge to the HAR residuals, with penalty $z=\tilde zP/T$ and $\tilde z\in\{0.1,1,10\}$ fixed in advance. Tuning the penalty inside the window would make the weights depend on the innovations through the penalty as well, which the theory does not cover. The own-lag enlargement uses lags $2$ to $P+1$ of the target, with $P=25$ and, to show how the correction grows with the dimension, $P\in\{9,49,99\}$. The estimator enlargement uses lags $1$ to $5$ of each of the five other Risk Lab estimators of the day's variance (quasi-maximum likelihood, and subsampled realised variance at five and fifteen minutes from trades and from mid-quotes), so $P=25$.\footnote{I take the Risk Lab's quasi-maximum-likelihood series to be the estimator of \citet{da2021when}, which extends the quasi-maximum-likelihood estimator of \citet{xiu2010quasi} to moving-average noise of an order chosen from the data; each of these series comes with an integer series, which I read as that order. Nothing below rests on this reading. The series enters only as one of the five features, as one more measurement of the day's variance, and the theory treats the features as given functions of the observed data.} The implied-variance enlargement uses lags $1$ to $5$ of the log squared VIX (CBOE daily close, FRED series VIXCLS, carried forward to the Risk Lab trading days), so $P=5$.

At each origin I compute $d^{\mathrm{NC}}$, $d^\tau$ and $d^E$; the test is Algorithm~\ref{calg:test}, on $d^E$, one-sided, with $\hat V$ of~\eqref{ceq:VB} at $b_n=2T$, the procedure whose size Section~\ref{sec:simulations} reports. The recursive pilot starts from the $800$ dates before the first window, which gives about $6{,}600$ forecasts from April 2000 to October 2026 and $\pi\approx8$; the Student degrees of freedom are estimated by maximum likelihood on the pilot and are about $10$ throughout. For comparison I report $d^\tau$, $d^{\mathrm{NC}}$ with a Newey--West standard error, and the statistic of \citet{clark2007approximately}, also with a Newey--West standard error.

The statistics test different nulls. The Clark--West statistic tests equal population accuracy, which fails as soon as the features have any incremental predictive content in population. The test based on $d^E$ tests the sharp null that they have none, at the window length and penalty actually used. Off the sharp null its mean is the noise-netted gain less the signal--noise interaction of Section~\ref{csec:inference}, so I read a large positive $t$ as evidence against the sharp null and make no claim about the sign of the accuracy gain.

The null is also joint. Theorem~\ref{cthm:centring} takes the benchmark to be the conditional mean of the target given its past, so in the data the sharp null says both that the HAR is correctly specified in mean and that the enlargement adds nothing to it. A rejection is evidence that the features carry information the HAR does not use, and that includes information about the HAR's own misspecification; the test does not separate the two. The own-lag enlargements bear on the first part. If the HAR missed dynamics in the target's own past, further lags of the target would carry them, and up to $99$ lags they do not (Table~\ref{tab:app}).

\subsection{Results}

Table~\ref{tab:app} reports the twelve comparisons. Every enlargement forecasts worse than the HAR out of sample, so a test of equal accuracy has nothing to find in favour of the larger models; the question the sharp null asks is whether their predictors carry information that the HAR does not use, whatever the estimation noise does to the forecast.

The own lags carry none. No test based on a corrected statistic rejects at any dimension or penalty: the $t$-statistic of $d^E$ lies between $-1.25$ and $1.13$. The fixed-weight statistic rejects at $P=99$, with $t=-3.11$, but its calibrated null in the same design has a mean $t$-statistic of $-2.37$ (Table~\ref{tab:size}), so the rejection is the bias of the fixed-weight credit that Proposition~\ref{cprop:bias} describes, not evidence against the HAR.

\begin{figure}[t]
\centering
\includegraphics[width=\textwidth]{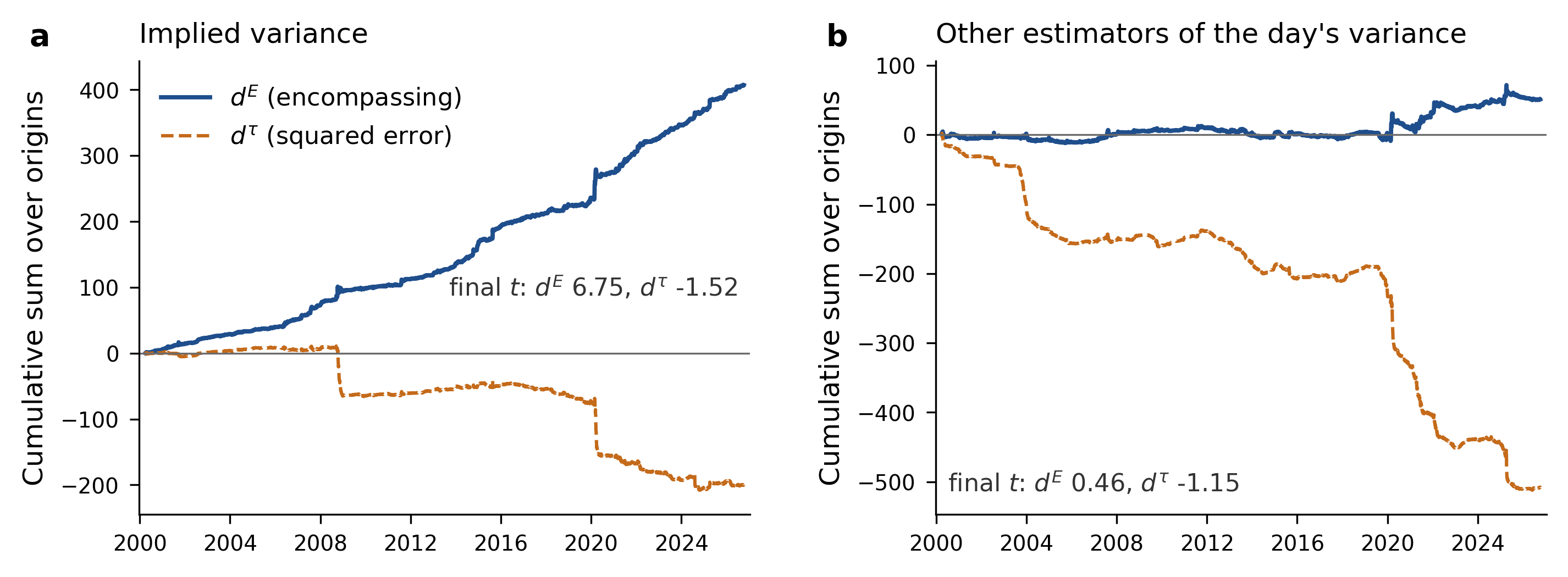}
\caption{Cumulative sums of the two corrected statistics in the application}\label{fig:app}
\figurenotes{Per-origin $d^E$ (solid) and $d^\tau$ (dashed), cumulated over the about $6{,}600$ forecast origins from April 2000 to October 2026, $\tilde z=1$. The slope of each line is the local mean of the statistic. (a) Implied variance, $P=5$. (b) The other five Risk Lab estimators, $P=25$. The final $t$-statistics are those of Table~\ref{tab:app}.}
\end{figure}

Implied variance carries information. The encompassing test rejects the sharp null at every penalty, with $t$-statistics of $6.0$ to $7.0$, against a calibrated null whose 95 percent quantile is $1.60$. The enlarged model nonetheless forecasts $6$ to $26$ percent worse than the HAR, and the squared-error statistic $d^\tau$ has a negative $t$-statistic at every penalty. Figure~\ref{fig:app}(a) shows how this comes about. The encompassing statistic accumulates steadily over the whole sample, while the squared-error statistic loses ground in a few steps, in the autumn of 2008 and in March 2020, when large shocks make the noise penalty of the ridge large. This is the configuration of Corollary~\ref{ccor:power}: the encompassing covariance is positive, the noise penalty of a ridge fitted on 250 days exceeds it, and a statistic centred at the accuracy gain cannot see the signal. The Clark--West statistic also rejects, as it should, since a positive encompassing covariance implies that the population accuracy null fails as well.

The other estimators of the day's variance are where the statistics disagree. The encompassing test does not reject, with $t$-statistics between $0.06$ and $0.92$, while the Clark--West statistic does, with $t$-statistics between $2.58$ and $3.17$, although in the calibrated estimator design it rejects in only 2 percent of samples at the nominal 5 percent. The two statistics differ only by the Stein terms that account for the dependence of the weights on the window's innovations, and the size of that difference locates the disagreement. At $\tilde z=1$ its mean over origins is $0.017$ in the data, against $0.0001$ on average, with a standard deviation of $0.003$ and a maximum of $0.011$, across the 200 null samples of the calibrated design. The Clark--West rejection therefore comes from the term the encompassing statistic removes: in the data the estimators respond to the target's shocks far more strongly than in the calibrated design, so the weights depend more on the innovations they multiply and the uncorrected statistic is biased upward, by more than five times its null variability. The difference is largest in the last quarter of the sample, from 2020. The correction uses the estimated linear response projection, which Assumption~\ref{cass:class}(iv) takes to be the estimators' dynamic equation. In the data it is not, but in a design that adds the second lags and squared innovations fitted to the same data the correction terms stay below $0.009$ in every sample and the test on $d^E$ stays close to its level (Section~\ref{sec:simmis}); the misspecification found in the data does not account for the gap. The fixed-weight statistic is large and negative at the two smaller penalties, $-5.87$ and $-5.48$, where the noise penalty of Section~\ref{csec:setting} is largest. In Figure~\ref{fig:app}(b) the encompassing statistic stays close to zero for twenty years, and the squared-error statistic falls in steps, the largest in 2004 and 2020. Measured as the theory asks, five further measurements of the same day's variance do not add to the HAR built on one of them.

\begin{table}[t]
\centering
\caption{Forecasting the realised variance of the S\&P~500 ETF}\label{tab:app}
\begin{tabular}{lrrrrrrrr}
\toprule
& & & & & \multicolumn{4}{c}{$t$-statistic}\\
\cmidrule(lr){6-9}
Enlargement & $P$ & $\tilde z$ & $\Delta$MSE (\%) & $100\,\bar d^E$ & $d^E$ & $d^\tau$ & $d^{\mathrm{NC}}$ & CW\\
\midrule
Own lags & 9 & 1 & 3.78 & 0.18 & 1.13 & 1.26 & 1.23 & 1.21\\
 & 25 & 0.1 & 9.91 & 0.01 & 0.07 & 0.52 & 0.82 & $-0.14$\\
 & 25 & 1 & 6.22 & 0.01 & 0.07 & 0.75 & 0.63 & $-0.19$\\
 & 25 & 10 & 1.32 & $-0.02$ & $-0.38$ & 0.51 & $-0.26$ & $-0.68$\\
 & 49 & 1 & 9.14 & 0.04 & 0.17 & 0.28 & 0.74 & $-0.12$\\
 & 99 & 1 & 15.77 & $-0.37$ & $-1.25$ & $-1.51$ & $-3.11$ & $-1.24$\\
\addlinespace
Estimators & 25 & 0.1 & 156.63 & 0.54 & 0.06 & $-0.75$ & $-5.87$ & 2.58\\
 & 25 & 1 & 44.20 & 0.77 & 0.46 & $-1.15$ & $-5.48$ & 2.89\\
 & 25 & 10 & 0.78 & 0.30 & 0.92 & $-0.27$ & 1.24 & 3.17\\
\addlinespace
Implied variance & 5 & 0.1 & 25.65 & 7.02 & 6.98 & $-1.66$ & $-3.58$ & 9.63\\
 & 5 & 1 & 21.53 & 6.13 & 6.75 & $-1.52$ & $-3.30$ & 9.15\\
 & 5 & 10 & 6.41 & 3.33 & 6.00 & $-1.01$ & $-1.75$ & 7.89\\
\bottomrule
\end{tabular}
\tabnotes{Daily log realised variance of the SPDR S\&P~500 ETF, about $6{,}600$ forecasts from April 2000 to October 2026, $T=250$, recursive pilot. $\Delta$MSE: percentage change in the out-of-sample mean squared error of the enlarged model relative to the HAR; positive means the enlarged model forecasts worse. $d^E$, $d^\tau$: one-sided normal test of Algorithm~\ref{calg:test} with $\hat V$ at $b_n=2T$, 5 percent critical value $1.645$; $d^{\mathrm{NC}}$ and CW \citep{clark2007approximately}: Newey--West standard errors.}
\end{table}

\section{Conclusion}\label{sec:conclusion}

When the benchmark regresses on lags of the target, the weights of a larger competing forecast are functions of the innovations they multiply, and crediting the larger model with the variance of its noise as if the weights were fixed miscentres the comparison, typically against the larger model and by most of the credit when its predictors are persistent. Integrating by parts in the standardised shocks of the volatility recursion repairs this exactly, with heavy tails, GARCH feedback and predictors that respond to the target. The repair yields two statistics with the same centre at the sharp null: the squared-error form $d^\tau$ and the encompassing form $d^E$. They differ by the noise penalty, which has mean zero and carries no information about the null, and whose long-run variance grows with the overlap of the weights across origins. Testing with $d^E$ removes it. Because the correction has no remainder, the test needs only an expanding pilot for the nuisance parameters, its variance has the form of a recursive scheme, and uniform validity over a GARCH-$t$ class follows from the pointwise argument.

The difference between the two forms is not a refinement. In the calibrated designs the test on $d^\tau$ over-rejects where the noise penalty dominates its variance and has no power there against signals the encompassing test detects in most samples. In daily realised variance of the S\&P~500 ETF the two forms disagree about implied variance. A forecaster who asks whether implied variance carries information the HAR does not use gets the answer yes; one who asks whether a ridge on five of its lags, fitted on a year of data, forecasts better gets the answer no; and the second answer does not settle the first. For the other estimators of the day's variance the error runs the other way: the Clark--West rejection is the correction for weights that move with the innovations.

The results have three limits. The test is a test of the sharp null of no incremental signal; off that null the corrected differential mixes the encompassing covariance with a signal--noise interaction that can be removed only when the predictors span the signal. The penalty must be fixed in advance, because a penalty tuned inside the window adds a further dependence of the weights on the innovations. The moment condition on the score is an assumption: Lemma~\ref{lem:momE} shows that it needs more than eight moments of the shocks, and its reduction to primitives is not complete. Three extensions are natural: completing that reduction; a correction for a penalty chosen by cross-validation on the pilot; and the same construction for other volatility recursions and shock densities, for which Lemma~\ref{clem:stein} already gives the identities once the Stein kernel is known.

\section*{Supplementary materials}
The online supplement contains the proofs of the main results, the auxiliary results that the proofs use, the Jacobians of the weights in closed form, the result that statistics with a fixed variance path are not uniformly valid, the population content of the test away from the sharp null, a block bootstrap and a numerical check of Corollary~\ref{ccor:eff}. Code that reproduces every table and figure, with instructions for obtaining the data, is at \url{https://github.com/hfallahgoul/ar-benchmark-forecast-tests}.

\section*{Acknowledgments}
I thank Dacheng Xiu for making the Risk Lab data publicly available. During the preparation of this work I used Claude (Anthropic) to draft and revise text, assist with proofs, check notation and reported numbers, and write and debug parts of the code. I reviewed and edited the output and take full responsibility for the content.

\section*{Funding}
The author reports that there is no funding associated with the work featured in this article.

\section*{Disclosure statement}
The author reports there are no competing interests to declare.

\clearpage
\counterwithout{theorem}{section}
\counterwithout{lemma}{section}
\counterwithout{proposition}{section}
\counterwithout{corollary}{section}
\counterwithout{assumption}{section}
\counterwithout{definition}{section}
\counterwithout{remark}{section}
\counterwithout{equation}{section}
\setcounter{page}{1}\renewcommand{\thepage}{S\arabic{page}}
\setcounter{section}{0}\renewcommand{\thesection}{S\arabic{section}}\renewcommand{\theHsection}{S\arabic{section}}
\setcounter{theorem}{0}\renewcommand{\thetheorem}{S.\arabic{theorem}}\renewcommand{\theHtheorem}{S.\arabic{theorem}}
\setcounter{lemma}{0}\renewcommand{\thelemma}{S.\arabic{lemma}}\renewcommand{\theHlemma}{S.\arabic{lemma}}
\setcounter{proposition}{0}\renewcommand{\theproposition}{S.\arabic{proposition}}\renewcommand{\theHproposition}{S.\arabic{proposition}}
\setcounter{corollary}{0}\renewcommand{\thecorollary}{S.\arabic{corollary}}\renewcommand{\theHcorollary}{S.\arabic{corollary}}
\setcounter{assumption}{0}\renewcommand{\theassumption}{S.\arabic{assumption}}\renewcommand{\theHassumption}{S.\arabic{assumption}}
\setcounter{definition}{0}\renewcommand{\thedefinition}{S.\arabic{definition}}\renewcommand{\theHdefinition}{S.\arabic{definition}}
\setcounter{remark}{0}\renewcommand{\theremark}{S.\arabic{remark}}\renewcommand{\theHremark}{S.\arabic{remark}}
\setcounter{equation}{0}\renewcommand{\theequation}{S.\arabic{equation}}\renewcommand{\theHequation}{S.\arabic{equation}}
\setcounter{table}{0}\renewcommand{\thetable}{S.\arabic{table}}\renewcommand{\theHtable}{S.\arabic{table}}
\setcounter{figure}{0}\renewcommand{\thefigure}{S.\arabic{figure}}\renewcommand{\theHfigure}{S.\arabic{figure}}
\begin{center}
{\large\bfseries Online Supplement to\\[2pt] ``Testing High-Dimensional Forecasts against Autoregressive Benchmarks''}\\[8pt]
Hasan Fallahgoul
\end{center}
\bigskip
\startcontents[supp]
\printcontents[supp]{}{1}{\noindent{\bfseries Contents}\par\medskip\setcounter{tocdepth}{2}}
\clearpage
\section{Proofs of the main results}\label{capp:proofs}

Each proof below is written against the statement in the main text. The supporting results it uses, for the weights' Jacobians and regularity, the moments of the weights, uniform mixing and the expansion of the pilot, are stated and proved in Section~\ref{capp:aux}.

\subsection{Proof of Proposition~\ref{cprop:bias}}

The proof writes each forecast's noise as a part centred by Stein's identity plus its divergence, and computes the conditional second moments of the centred parts with the second-order identity. Everything is conditional on $\F_0$.

At the sharp null $a'Y=a'E$ and $y_{T+1}-\hat y_1=\varepsilon_{T+1}-q'E$, so by~\eqref{ceq:dNC} $d^{\mathrm{NC}}=2\varepsilon_{T+1}a'E-2(q'E)(a'E)-(a'E)^2+\sigma^2\|a\|^2$. The first term has mean zero, because $\varepsilon_{T+1}$ is independent of $(E,\F_0)$. Put $V_a=a'E-\sigma^2D_a$. With Gaussian homoskedastic innovations, Lemma~\ref{clem:stein} reduces to $\E[E'f]=\sigma^2\E\,\tr J_f$ and $\E[(E'f-\sigma^2\tr J_f)(E'g-\sigma^2\tr J_g)]=\sigma^2\E[f'g]+\sigma^4\E\,\tr(J_fJ_g)$. With $f=g=a$, $\E V_a^2=\sigma^2\E\|a\|^2+\sigma^4\E\tr(J_a^2)$. With $f=aD_a$ in the first identity, $\E[(a'E)D_a]=\sigma^2\E[D_a^2+a'\nabla D_a]$, so $\E[V_aD_a]=\sigma^2\E[a'\nabla D_a]$. Hence
\[
\E(a'E)^2=\E V_a^2+2\sigma^2\E[V_aD_a]+\sigma^4\E D_a^2=\sigma^2\E\|a\|^2+\sigma^4\E\big[D_a^2+2a'\nabla D_a+\tr(J_a^2)\big],
\]
and substituting gives the proposition. The Jacobians exist, and the identities apply, because $a$ and $q$ are rational functions of $E$ that are smooth off a set of codimension at least two (Lemma~\ref{lem:regular}); the argument uses only their existence, and their closed forms, which the computation of the statistic uses, are Lemmas~\ref{lem:jac} and~\ref{lem:std}. Under Assumption~\ref{cass:design}(iii) a feature at row $t$ with lag $\ell\ge1$ is an $\F_0$-measurable term plus $\sum_{j\ge\ell}r_{p,j-\ell}\varepsilon_{t-j}$, so it enters the Jacobians through a strictly lower-triangular Toeplitz matrix exactly as a filtered column of $H$ does, and its forecast-row entry does not depend on $\varepsilon_{T+1}$. \qed

\subsection{Proof of Lemma~\ref{clem:stein}}

The first identity is the one-dimensional kernel identity applied coordinate by coordinate in $u$. The second applies the first twice; the derivatives of the kernel that the second application produces cancel against terms of the centring.

Condition on $\F_0$. The map $u\mapsto E(u)$ is a $C^1$ diffeomorphism of $\mathbb R^T$, because $\Lambda$ is lower triangular with positive diagonal, so the weights are smooth in $u$ off the preimage of the singular set of Lemma~\ref{lem:regular}, which is again of codimension at least two; for almost every $u_{-t}$ the line in direction $u_t$ misses it. Let $\rho(x)=\int_x^\infty yp(y)\,dy=\tau(x)p(x)$, so that $\rho'(x)=-xp(x)$. For absolutely continuous $\phi$ with the two expectations finite, Fubini's theorem gives $\E[\tau(u)\phi'(u)]=\int\phi'\rho=\E[u\{\phi(u)-\phi(0)\}]=\E[u\phi(u)]$, using $\E u=0$.

Write $\varphi=D_\sigma f$ and $\chi=D_\sigma g$ as functions of $u$, so that $E'f=u'\varphi$, $\partial\varphi/\partial u=J^u_f$ and $\partial\chi/\partial u=J^u_g$, and let $\partial_t=\partial/\partial u_t$ and $\tau_t=\tau(u_t)$. Given $u_{-t}$, $\varphi_t$ is absolutely continuous in $u_t$ and $\sigma_t$ does not depend on $u_t$, so $\E[u_t\varphi_t]=\E[\tau_t\partial_t\varphi_t]$; summing over $t$ gives the first identity. For the second put $V=u'\varphi-\sum_t\tau_t\partial_t\varphi_t$ and $W=u'\chi-\sum_t\tau_t\partial_t\chi_t$. The first identity applied to $u_t\cdot(\varphi_tW)$ gives
\[
\E[VW]=\sum_t\E[\tau_t\varphi_t\,\partial_tW],\qquad \partial_tW=\chi_t+\sum_ku_k\,\partial_t\chi_k-\tau'_t\,\partial_t\chi_t-\sum_k\tau_k\,\partial_t\partial_k\chi_k .
\]
The term $\chi_t$ contributes $\E[f'D_\tau D_\sigma^2g]$. Apply the one-dimensional identity in $u_k$ to the term $u_k\partial_t\chi_k$. For $k\ne t$, $\tau_t$ does not depend on $u_k$ and $\E[\tau_t\varphi_tu_k\partial_t\chi_k]=\E[\tau_k\tau_t(\partial_k\varphi_t\,\partial_t\chi_k+\varphi_t\,\partial_k\partial_t\chi_k)]$; for $k=t$ the derivative also falls on $\tau_t$ and produces the extra term $\E[\tau_t\tau'_t\varphi_t\partial_t\chi_t]$. The terms in $\varphi_t\partial_k\partial_t\chi_k$ cancel against the last term of $\partial_tW$, and the terms in $\tau'_t$ cancel against the third. What remains is $\sum_{t,k}\E[\tau_t\tau_k\,\partial_k\varphi_t\,\partial_t\chi_k]=\E\,\tr(D_\tau J^u_fD_\tau J^u_g)$. Every product above contains at most four factors of $u$ through $\tau$, $\tau'$ and $u_k$, since $\tau(x)=O(x^2)$ and $\tau'(x)=O(x)$ for the Student kernel, so its expectation is finite by Cauchy--Schwarz under Assumption~\ref{cass:vol}(iv). \qed

\subsection{Proof of Theorem~\ref{cthm:centring}}

Both statistics are quadratic forms in the centred noises of the two forecasts, and Lemma~\ref{clem:stein} gives their conditional means term by term.

At the sharp null $a'Y=a'E$ and $y_{T+1}-\hat y_1=\varepsilon_{T+1}-q'E$. Let $V_f=E'f-\tr(D_\tau J^u_f)$. Then $y_{T+1}-\hat y_1^\tau=\varepsilon_{T+1}-V_q$ and $y_{T+1}-\hat y_2^\tau=\varepsilon_{T+1}-V_q-V_a$, so
\[
d^\tau=2\varepsilon_{T+1}V_a-2V_qV_a-V_a^2+\sum_t\tau_t\sigma_t^2a_t(a_t+2q_t)+\tr(D_\tau J^u_aD_\tau J^u_a)+2\tr(D_\tau J^u_qD_\tau J^u_a).
\]
$\varepsilon_{T+1}=\sigma_{T+1}u_{T+1}$ with $\sigma_{T+1}$ a function of $(u_1,\dots,u_T,\F_0)$ and $u_{T+1}$ independent of these with mean zero, so the first term has conditional mean zero. Lemma~\ref{clem:stein} with $(f,g)=(a,a)$ gives $\E V_a^2=\E[\sum_t\tau_t\sigma_t^2a_t^2]+\E\tr(D_\tau J^u_aD_\tau J^u_a)$, and with $(f,g)=(q,a)$ it gives $\E[V_qV_a]=\E[\sum_t\tau_t\sigma_t^2q_ta_t]+\E\tr(D_\tau J^u_qD_\tau J^u_a)$. Substituting, every term cancels. For the encompassing form, $d^E=2(\varepsilon_{T+1}-V_q)V_a+2\sum_t\tau_t\sigma_t^2q_ta_t+2\tr(D_\tau J^u_qD_\tau J^u_a)$ at the sharp null; its first term has conditional mean zero for the same reason, and the identity for $\E[V_qV_a]$ cancels the other three. Only this cross version of the second identity is used for $d^E$, never the case $f=g$. With responding features the weights depend on $E$ through the Toeplitz responses of the proof of Proposition~\ref{cprop:bias}, and on $u$ through $E(u)$; the features' own shocks are independent of $u$ by Assumption~\ref{cass:vol}(iii) and are part of the conditioning, so the argument is unchanged. \qed

\subsection{Proof of Theorem~\ref{cthm:feasible}}

The proof has four steps. Expanding the feasible score around the true parameters turns the numerator into the oracle sum plus a weighted sum of the pilot's influences, plus remainders. The remainders are bounded with second moments only, by a maximal inequality over the few dyadic blocks that the pilot lengths span. Reordering the double sum shows that the two leading sums together are a sum of martingale differences, whose variance gives $V_Q$. Running the argument along an arbitrary sequence of laws gives uniformity, because exact centring leaves no bias to control. Fix a sequence $Q_n\in\mathcal Q$; every bound below holds with constants that depend only on $\delta$, $\bar\nu$ and the constants of Assumptions~\ref{cass:class} and~\ref{cass:reg}, and I write $Q$ for $Q_n$.

\emph{Expansion.} Let $\bar\zeta_t=R_t^{-1}\sum_{s\le R_t}\zeta_s$ and $S_k=\sum_{s\le k}\zeta_s$. By Lemma~\ref{lem:unifpilot}, $\hat\theta_t-\theta=\bar\zeta_t+e_t$ with $\max_tR_t\|e_t\|=O_p(1)$, and every $\hat\theta_t$ lies within $\delta$ of $\theta$ with probability tending to one. On that event
\[
\hat d_t=d_t+G'\bar\zeta_t+D_t'\bar\zeta_t+\nabla d_t'e_t+r_t,\qquad D_t=\nabla d_t-G,\quad |r_t|\le\mathcal H_t\|\hat\theta_t-\theta\|^2,
\]
where $d_t=d^E_t(\theta)$ (the argument for $d^\tau_t$ is the same) and $\mathcal H_t$ is the Hessian envelope of Assumption~\ref{cass:reg}(ii).

\emph{Remainders.} The pilot lengths lie in $[R,(1+\pi)R]$, which $J=\lceil\log_2(1+\pi)\rceil+1$ dyadic blocks cover. On each block Doob's inequality for the martingale $S_k$ gives $\E\max_{k<2^{j+1}R}\|S_k\|^2\le8\cdot2^jR\,\mathrm{tr}\,\Omega_\zeta$, so $\max_tR_t\|\bar\zeta_t\|^2=O_p(1)$ and $\max_tR_t\|\hat\theta_t-\theta\|^2=O_p(1)$. Hence $n^{-1/2}\sum_t|r_t|\le n^{-1/2}\max_tR_t\|\hat\theta_t-\theta\|^2\sum_tR_t^{-1}\mathcal H_t=O_p(n^{-1/2}\log(1+\pi))$, and likewise for $\nabla d_t'e_t$. For the random slope, split the origins into $M$ blocks of length $n/M$ with first origins $t_b$ and freeze $\bar\zeta_t$ at $\bar\zeta_{t_b}$. Since $D_t$ has mean zero and geometrically decaying dependence, $\|\sum_{t\in b}D_t\|_{L^2}\le C(n/M)^{1/2}$, and Cauchy--Schwarz gives $\E|n^{-1/2}\sum_b\bar\zeta_{t_b}'\sum_{t\in b}D_t|\le C(M/R)^{1/2}$. The freezing error $\bar\zeta_t-\bar\zeta_{t_b}=(S_{R_t}-S_{R_{t_b}})/R_t+S_{R_{t_b}}(R_t^{-1}-R_{t_b}^{-1})$ contributes at most $C(\pi M^{-1/2}+\pi^{3/2}M^{-1})$ in $L^1$. Both vanish for $M\to\infty$ with $M=o(R)$. So
\[
n^{-1/2}\sum_t\hat d_t=n^{-1/2}\sum_td_t+\sum_s\varpi_sG'\zeta_s+o_p(1),\qquad \varpi_s=n^{-1/2}\sum_{t:\,R_t\ge s}R_t^{-1}.
\]

\emph{The leading term.} $d_t$ is centred given the information $\F_{t-T-1}$ before its window (Theorem~\ref{cthm:centring} and iterated expectations), so it is a sum of $T+1$ martingale differences in the filtration of the shocks; and $\zeta_s$ is a martingale difference in the same filtration, because the GARCH and Student scores have conditional mean zero given the past and the response residuals are the features' innovations by Assumption~\ref{cass:class}(iv). The leading term is therefore a weighted sum of a martingale-difference array. Its variance has three parts. The oracle part is $V_d$, because the autocovariances of $d_t$ vanish beyond lag $T$. The pilot part is $G'\Omega_\zeta G\sum_s\varpi_s^2$, and $\sum_s\varpi_s^2\to\ln^2(1+\pi)/\pi+\int_0^1\ln^2\{(1+\pi)/(1+\pi v)\}dv=\lambda(\pi)$, because $\sqrt n\,\varpi_s=\ln(1+\pi)+o(1)$ for $s\le R$ and $\ln\{(1+\pi)/(1+\pi v)\}+o(1)$ for $s=R+vn$. For the cross part, $\E[d_t\zeta_s]=0$ unless $s\in W_t$: for earlier $s$ because $d_t$ is centred given a $\sigma$-field that contains $\zeta_s$, and for later $s$ because $\zeta_s$ is a martingale difference with respect to a $\sigma$-field that contains $d_t$. So the covariance of the two sums is $n^{-1/2}\sum_t\sum_{s\in W_t}\varpi_s\E[d_tG'\zeta_s]\to G'\Xi\int_0^1\ln\{(1+\pi)/(1+\pi v)\}dv=G'\Xi\lambda(\pi)/2$, and twice it is $\lambda(\pi)G'\Xi$. The conditional variance of the array converges in probability to $V_Q$ by the law of large numbers for geometrically mixing arrays with constants common to the class, which Lemma~\ref{lem:unifmix} and Assumption~\ref{cass:reg}(i) provide, and Lindeberg's condition holds because the $2+\delta/5$ moments are bounded uniformly and $\inf_QV_Q>0$. The martingale central limit theorem for arrays \citep[Corollary~3.1]{hall1980martingale} gives $V_Q^{-1/2}n^{-1/2}\sum_t\hat d_t\Rightarrow N(0,1)$ along $Q_n$, and Pólya's theorem makes the convergence uniform in $x$.

\emph{Variance estimator and uniformity.} Let $w^0_i$ be the series of~\eqref{ceq:VB} at the true parameters and with $d_t$ not demeaned, so that $n^{-1/2}\sum_iw^0_i$ is exactly the leading term $n^{-1/2}\sum_td_t+\sum_s\varpi_sG'\zeta_s$; $\hat V$ is the Bartlett estimate of the variance of that sum, computed from the estimated and demeaned series. The autocovariances of $w^0$ at lags beyond $T$ have mean zero, because they are covariances of martingale differences at different dates or of $d_t$ with influences outside $W_t$. Its summands are scaled by $n^{-1/2}$ with weights $\sqrt n\,\varpi_i$ that are bounded uniformly in $i$, and have $2+\delta/5$ moments, so \citet[Theorems~2.1 and~2.2]{dejong2000consistency} give consistency of the Bartlett estimator for $b_n\to\infty$, $b_n=o(n)$; demeaning changes it by $O_p(n^{-1})$, and the estimated $\hat\xi_i$ and $\tilde d_t$ change it by $o_p(1)$: $\hat G\to_pG$ by the law of large numbers for mixing arrays applied to $\nabla_\theta d^E_t(\theta_Q)$ on a set of origins whose size tends to infinity, together with the Hessian envelope of Assumption~\ref{cass:reg}(ii) and $\max_t\|\hat\theta_t-\theta\|\to_p0$, and the rest follows by Cauchy--Schwarz with $\E\sup_{\|\theta-\theta_Q\|\le\delta}\|\nabla\zeta_s(\theta)\|^2<\infty$ (Lemma~\ref{lem:unifpilot}(c)) and $\sum_s\varpi_s^2=O(1)$. So $\hat V/V_Q\to_p1$ along $Q_n$. If the size statement failed, a sequence of laws in $\mathcal Q$ would keep the rejection probability away from $\varsigma$; along that sequence the studentised statistic converges to $N(0,1)$, a contradiction. \qed

\subsection{Proof of Proposition~\ref{cprop:eff}}

With fixed weights, Gaussian shocks and constant variance, every term of both statistics is a product of two linear forms in the shocks, and Isserlis' formula gives all the covariances in closed form. The long-run variance of the noise penalty is then exactly $2\sigma^4$ times the sum of squared overlaps; the proof bounds the remaining variances by counting the origins whose windows overlap, and the covariances with the noise penalty by the Cauchy--Schwarz inequality against that sum, so that no condition on the pattern of overlaps is needed.

Let $e$ collect the shocks on all dates and write $x'e$ for a linear form, with vectors indexed by calendar date. For Gaussian $e$ with variance $\sigma^2$ and fixed vectors $u,v,w,z$,
\[
\Cov\big((u'e)(v'e),(w'e)(z'e)\big)=\sigma^4\big[(u'w)(v'z)+(u'z)(v'w)\big].
\]
With fixed weights the Jacobians vanish, $\tau\equiv1$ and $\sigma^2q^{(t)\prime}a^{(t)}=0$, so $d^E_t=L_t+W_t$ and $d^\tau_t=d^E_t-N_t$ with
\[
L_t=2(\delta_{f_t}'e)(a^{(t)\prime}e),\qquad W_t=-2(q^{(t)\prime}e)(a^{(t)\prime}e),\qquad N_t=(a^{(t)\prime}e)^2-\sigma^2\|a^{(t)}\|^2,
\]
where $\delta_{f_t}$ is the unit vector at the forecast date $f_t=t+T$. Every covariance between terms of origins $t$ and $t'$ vanishes unless $|t-t'|\le T$. Write $b=a^{(t')}$, $\tilde q=q^{(t')}$ and $a=a^{(t)}$, $q=q^{(t)}$, and $\mathcal V_n(x,y)=n^{-1}\Cov(\sum_tx_t,\sum_ty_t\mid\F_0)$.

The noise penalty. $\Cov(N_t,N_{t'})=2\sigma^4(a'b)^2$, so, exactly,
\[\mathcal V_n(N)=2\sigma^4n^{-1}\sum_{t,t'}(a^{(t)\prime}a^{(t')})^2=2\sigma^4\|a\|^4m_n.\]

The encompassing form. $\Cov(L_t,L_{t'})=4\sigma^4[(\delta_{f_t}'\delta_{f_{t'}})(a'b)+b_{f_t}a_{f_{t'}}]$. For $t\neq t'$ the first product is zero, and $b_{f_t}a_{f_{t'}}=0$ because $f_t$ lies in the window of $t'$ only if $t'>t$ and $f_{t'}$ in the window of $t$ only if $t'<t$. Hence $\mathcal V_n(L)=4\sigma^4\|a\|^2(1+o(1))$. Further, $\Cov(W_t,W_{t'})=4\sigma^4[(q'\tilde q)(a'b)+(q'b)(a'\tilde q)]$ and $\Cov(L_t,W_{t'})=-4\sigma^4[\tilde q_{f_t}(a'b)+b_{f_t}(a'\tilde q)]$. With $|a'b|\le\|a\|^2(1+o(1))$, $|q'b|\le\|q\|\|a\|(1+o(1))$, the bounds of the proposition and at most $2T+1$ origins $t'$ for each $t$,
\begin{align*}
\mathcal V_n(W)&\le(2T+1)\,8\sigma^4\tfrac{Ck}T\|a\|^2=O(\sigma^4k\|a\|^2),\\
|\mathcal V_n(L,W)|&\le4\sigma^4(2T+1)\Big(\tfrac{Ck}T\|a\|^2+\tfrac{C\|a\|}{\sqrt T}\|a\|\sqrt{\tfrac{Ck}T}\Big)=O(\sigma^4k\|a\|^2),
\end{align*}
so $\mathcal V_n(d^E)=\mathcal V_n(L)+\mathcal V_n(W)+2\mathcal V_n(L,W)=O(\sigma^4k\|a\|^2)$.

The covariances with the noise penalty. $\Cov(L_t,N_{t'})=4\sigma^4b_{f_t}(a'b)$ and $\Cov(W_t,N_{t'})=-4\sigma^4(q'b)(a'b)$. For fixed $t$, let $S_t=\sum_{t'}(a^{(t)\prime}a^{(t')})^2$, so that $n^{-1}\sum_tS_t=\|a\|^4m_n$. The date $f_t$ lies in at most $T$ windows, each giving it weight at most $C\|a\|T^{-1/2}$, so $\sum_{t'}(a^{(t')}_{f_t})^2\le C^2\|a\|^2$; and $\sum_{t'}(q'a^{(t')})^2\le(2T+1)\|q\|^2\|a\|^2(1+o(1))\le3Ck\|a\|^2$. By the Cauchy--Schwarz inequality over $t'$ and then over $t$,
\begin{align*}
|\mathcal V_n(L,N)|&\le\frac{4\sigma^4}n\sum_t C\|a\|S_t^{1/2}\le4C\sigma^4\|a\|^3m_n^{1/2},\\
|\mathcal V_n(W,N)|&\le\frac{4\sigma^4}n\sum_t(3Ck)^{1/2}\|a\|S_t^{1/2}\le4(3Ck)^{1/2}\sigma^4\|a\|^3m_n^{1/2}.
\end{align*}

Combining. $\mathcal V_n(d^\tau)=\mathcal V_n(d^E)+\mathcal V_n(N)-2\mathcal V_n(L,N)-2\mathcal V_n(W,N)$, which is the displayed expansion. Under (a), $\mathcal V_n(d^E)=O(\sigma^4k\|a\|^2)$ and the remainder $O(\sigma^4\sqrt k\|a\|^3m_n^{1/2})$ are both $o(\sigma^4\|a\|^4m_n)$, because their ratios to it are $O(k/(\|a\|^2m_n))$ and $O((k/(\|a\|^2m_n))^{1/2})$. Under (b), $\mathcal V_n(d^\tau)-\mathcal V_n(d^E)=\sigma^4\|a\|^2\,O(\|a\|^2m_n+(k\|a\|^2m_n)^{1/2})=o(\sigma^4\|a\|^2)$. For the persistent example, $\sum_{|h|<T}(1-|h|/T)^2=\tfrac23T+O(1)$ and the origins within $T$ of either end, which have fewer neighbours, are a fraction $O(T/n)$ of all origins. \qed

\subsection{Proof of Corollary~\ref{ccor:eff}}

The corollary follows from the proposition by a perturbation argument. Let $Y_t=d^E_t-d^{E,0}_t$ and $Z_t=N_t-N^0_t$. Every one of $d^E_t$, $d^{E,0}_t$, $N_t$ and $N^0_t$ has conditional mean zero given the information before the window of origin $t$: the first and third by Theorem~\ref{cthm:centring} and~\eqref{ceq:decomp}, the second and fourth because their weights are independent of the innovations and $q^{0(t)\prime}a^{0(t)}=0$. Each is measurable with respect to the information up to its forecast date, so, as for the score in the proof of Theorem~\ref{cthm:feasible}, the covariance of any two of them at origins more than $T$ apart is zero. Hence $\mathcal V_n(Y)\le(2T+1)\max_t\Var(Y_t)$ and $\mathcal V_n(Z)\le(2T+1)\max_t\Var(Z_t)$, and by the conditions of the corollary
\[
\mathcal V_n(Y)=O(\sigma^4k\|a\|^2),\qquad \mathcal V_n(Z)=o(\sigma^4\|a\|^4m^0_n).
\]
By Proposition~\ref{cprop:eff} applied to the fixed weights, $\mathcal V_n(N^0)=2\sigma^4\|a\|^4m^0_n$ and $\mathcal V_n(d^{E,0})=O(\sigma^4k\|a\|^2)$. By the Cauchy--Schwarz inequality for $\mathcal V_n$, $\mathcal V_n(d^E)\le2\mathcal V_n(d^{E,0})+2\mathcal V_n(Y)=O(\sigma^4k\|a\|^2)$ and
\[
\big|\mathcal V_n(N)-\mathcal V_n(N^0)\big|\le\mathcal V_n(Z)+2\{\mathcal V_n(N^0)\mathcal V_n(Z)\}^{1/2}=o(\sigma^4\|a\|^4m^0_n).
\]
Finally $\mathcal V_n(d^\tau)=\mathcal V_n(d^E)+\mathcal V_n(N)-2\mathcal V_n(d^E,N)$ with $|\mathcal V_n(d^E,N)|\le\{\mathcal V_n(d^E)\mathcal V_n(N)\}^{1/2}=O(\sigma^4\sqrt k\|a\|^3(m^0_n)^{1/2})$. Both this and $\mathcal V_n(d^E)=O(\sigma^4k\|a\|^2)$ are $o(\sigma^4\|a\|^4m^0_n)$ because $\|a\|^2m^0_n/k\to\infty$, so $\mathcal V_n(d^\tau)=2\sigma^4\|a\|^4m^0_n(1+o(1))$. \qed

\subsection{Proof of Theorem~\ref{cthm:power}}

Part (a) is proved by coupling. On one probability space, put the law $Q_n$ beside the law $Q$ from which it differs only by the signal, with the same innovations and the same feature noise; then the score under $Q_n$ is the null score plus a term that vanishes in $L^2$, and the null argument of Theorem~\ref{cthm:feasible} carries the rest. The drift enters only through the mean of that term.

\emph{Coupling.} Let $(u_t)$ and $\xi$ generate the data under $Q$. Under $Q_n$ the innovations $\varepsilon_t=\sigma_tu_t$ are unchanged, because the variance recursion is driven by the innovations alone, and so are the features, which by Assumption~\ref{cass:design}(iii) respond to the target only through its innovations. The target changes by $y^{(n)}_t-y_t=\sum_{j\ge0}\psi_j\mu_{t-j}$, the benchmark's impulse response applied to the signal, and with it the lags in $H$ and $h$. Let $\mathcal G_t=\F_t\vee\sigma(\xi)$. Since $\xi$ is independent of the innovations, Theorem~\ref{cthm:centring} holds conditionally on $\xi$, so the null score $d^0_t=d^E_t(\theta_Q)$ satisfies $\E[d^0_t\mid\mathcal G_{t-T-1}]=0$.

\emph{Expansion.} Write $d_t=d^E_t(\theta_n)$ under $Q_n$ and $G_n=\E_{Q_n}\nabla_\theta d^E_t(\theta_n)$. By Assumption~\ref{cass:local}(i) and (ii) the expansion and the remainder bounds in the proof of Theorem~\ref{cthm:feasible} hold along $Q_n$ around $\theta_n$, so $n^{-1/2}\sum_t\hat d_t=n^{-1/2}\sum_td_t+\sum_s\varpi_sG_n'\zeta^{(n)}_s+o_p(1)$, with $\zeta^{(n)}_s$ the influences under $Q_n$.

\emph{Decomposition.} Let $c_t=\E_{Q_n}[d_t\mid\mathcal G_{t-T-1}]$. Then
\[
n^{-1/2}\sum_td_t=n^{-1/2}\sum_td^0_t+n^{-1/2}\sum_t\big(d_t-c_t-d^0_t\big)+n^{-1/2}\sum_t\big(c_t-\E c_t\big)+\sqrt n\,\kappa_n,
\]
because $\E c_t=\E_{Q_n}d_t$. The signal tends to zero in $L^{8+2\delta}$ and $\theta_n\to\theta_Q$, and $d^E_t(\theta)$ is a polynomial in the levels whose coefficients are continuous in $\theta$ and in the lagged targets, with the moment bounds of Assumption~\ref{cass:reg}(ii) holding along $Q_n$; by dominated convergence $\delta_n=\sup_t\|d_t-d^0_t\|_{L^2}\to0$. The second sum has summands centred given $\mathcal G_{t-T-1}$, so its terms more than $T$ origins apart are uncorrelated and its variance is at most $(2T+1)\cdot4\delta_n^2\to0$. In the third, $c_t=\E_{Q_n}[d_t-d^0_t\mid\mathcal G_{t-T-1}]$ has $\|c_t\|_{L^2}\le\delta_n$, and it is a function of the geometrically mixing process of Lemma~\ref{lem:unifmix} whose dependence on dates more than $h$ before $t-T$ decays geometrically in $h$, as for $D_t$ in the proof of Theorem~\ref{cthm:feasible}; a covariance inequality for mixing sequences with the $2+\delta/5$ moments then bounds its variance by $C\delta_n^{2\eta}$ for some $\eta>0$, which tends to zero. The fourth term tends to $\kappa$ by Assumption~\ref{cass:local}(iii).

\emph{The pilot term.} The influences differ from the null influences $\zeta_s$ by terms in the signal: for the least-squares steps by $(\E h_sh_s')^{-1}h_s\mu_s$ and the change in the regressors, for the GARCH and Student steps by the change in the residuals. These differences have $L^2$ norms that tend to zero uniformly in $s$ and are geometrically mixing, and $\sum_s\varpi_s^2$ is bounded, so $\sum_s\varpi_sG_n'\zeta^{(n)}_s-\sum_s\varpi_sG'\zeta_s=o_p(1)$, using also $G_n\to G$.

\emph{Conclusion.} The null part $n^{-1/2}\sum_td^0_t+\sum_s\varpi_sG'\zeta_s$ converges to $N(0,V_Q)$ by the proof of Theorem~\ref{cthm:feasible}. The estimator $\hat V$ is built from the demeaned series $w_i$, so $\kappa_n$ does not enter it, and the remaining changes in $w_i$ are the differences just bounded, which tend to zero in $L^2$ uniformly in $i$; the consistency argument of Theorem~\ref{cthm:feasible} therefore gives $\hat V\to V_Q$ along $Q_n$. Slutsky's lemma gives (a).

(b) Under $Q^\ast$ the same expansion around $\theta^\ast$ gives $\bar d_n=n^{-1}\sum_td^E_t(\theta^\ast)+O_p(n^{-1/2})$. The summands are functions of a geometrically mixing process with $2+\delta/5$ moments, so the law of large numbers for mixing arrays gives $\bar d_n\to\kappa^\ast$ in probability. With $\hat V\to V^\ast>0$, $\sqrt n\,\bar d_n/\hat V^{1/2}$ tends to $+\infty$ or $-\infty$ in probability according to the sign of $\kappa^\ast$. \qed

\subsection{Proof of Corollary~\ref{ccor:power}}

In the setting of Proposition~\ref{cprop:eff} the weights are fixed given $\F_0$, $a^{(t)\prime}H=0$ and $q^{(t)\prime}a^{(t)}=0$, and no nuisance parameter enters the score. With the signal, the benchmark's error is $\delta_{f_t}'e-q'e+F_t$ and the increment is $a'e+A_{\mu,t}$, so
\[
d^E_t=L_t+W_t+2F_t\,a'e+2A_{\mu,t}(\delta_{f_t}-q)'e+2F_tA_{\mu,t},\qquad N_t=N^0_t+2A_{\mu,t}\,a'e+A_{\mu,t}^2,
\]
with $L_t$, $W_t$ and $N^0_t$ the null terms of the proof of Proposition~\ref{cprop:eff}. The linear terms have mean zero, so the means of $d^E_t$ and $N_t$ are $2F_tA_{\mu,t}$ and $A_{\mu,t}^2$, and the mean of $d^\tau_t=d^E_t-N_t$ is $2F_tA_{\mu,t}-A_{\mu,t}^2$. Each linear term $x_t'e$ has $\Var(x_t'e)\le C\sigma^2\max_t(F_t^2+A_{\mu,t}^2)$ by the bounds on $a$ and $q$, and is uncorrelated with terms of origins more than $T$ away, so it adds to $\mathcal V_n$ at most $C(2T+1)\sigma^2\max_t(F_t^2+A_{\mu,t}^2)$ directly and, through its covariance with the null terms, at most the geometric mean of that bound and the null variance; both vanish along local alternatives with $T$ fixed. Dividing the two efficacies,
\[
\frac{e^\tau_n}{e^E_n}=\frac{m^E_n-m^N_n}{m^E_n}\Big(\frac{\mathcal V_n(d^E)}{\mathcal V_n(d^\tau)}\Big)^{1/2},
\]
and Proposition~\ref{cprop:eff} gives $\mathcal V_n(d^\tau)/\mathcal V_n(d^E)=1+\{2\sigma^4\|a\|^4m_n+O(\sigma^4\sqrt k\|a\|^3m_n^{1/2})\}/\mathcal V_n(d^E)$. The first factor is below one because $m^N_n>0$ when $A_\mu\ne0$. Under Proposition~\ref{cprop:eff}(a) the ratio of variances tends to infinity, so $e^\tau_n/e^E_n\to0$ whenever $m^N_n/m^E_n$ is bounded, and $e^\tau_n\to0$ whenever, in addition, $e^E_n$ converges; when both studentised statistics are asymptotically normal with the drifts $e^E_n$ and $e^\tau_n$, which with fixed weights and Gaussian shocks is the linear-quadratic central limit theorem of \citet{fallahgoul2026noise} under its spectral condition, the squared-error test's power is $1-\Phi(z_{1-\varsigma}-e^\tau_n)+o(1)\to\varsigma$. Under Proposition~\ref{cprop:eff}(b) the ratio of variances is $1+o(1)$ when $\mathcal V_n(d^E)\ge c\,\sigma^4\|a\|^2$. \qed

\section{Auxiliary results}\label{capp:aux}

The proofs of Section~\ref{capp:proofs} use the results of this section. Each is stated under the assumptions of the main text and proved where it is stated. Throughout, expectations are conditional on $\F_0$ unless stated otherwise, and $V_f=E'f-\sigma^2\dv f$ for a weight field $f$.

\subsection{Regularity of the weights}\label{capp:regular}

\begin{lemma}[Regularity of the weights]\label{lem:regular}
Let $H$ have an intercept and $k-1$ columns that are linear filters $f_c$ of the target's past, with linearly independent filters, and let $T\ge k+1$. For almost every presample, the set $\mathcal S=\{E\in\mathbb R^T:\det H'H=0\}$ has dimension at most $T-2$. Hence $\mathcal S$ has zero $(T-1)$-dimensional Hausdorff measure, it is removable for $W^{1,1}_{\mathrm{loc}}$, and $a$ and $q$, which are rational and smooth off $\mathcal S$, are weakly differentiable on $\mathbb R^T$ whenever they and their classical derivatives are locally integrable. The same holds if $H$ also has $\F_0$-measurable columns that, with the intercept, have full column rank, and for the window standardisation of the features, whose additional singular set $\{\mathrm{sd}_p=0\}$ has codimension $T-1$.
\end{lemma}

\begin{proof}
The columns of $H$ depend on $E$ only through $y_1,\dots,y_{T-1}$, which are an invertible triangular linear function of $\varepsilon_1,\dots,\varepsilon_{T-1}$ given $\F_0$, so it suffices to bound the dimension of the set of $(y_1,\dots,y_{T-1})$ for which $H\gamma=0$ for some $\gamma\ne0$. Write $\gamma=(\gamma_0,\gamma_1,\dots,\gamma_{k-1})$ and $g=\sum_{c\ge1}\gamma_cf_c$. If $g=0$, linear independence of the filters gives $\gamma_c=0$ for $c\ge1$, and then $H\gamma=\gamma_0\mathbf 1=0$ forces $\gamma=0$. Otherwise let $j\ge1$ be the smallest lag with $g_j\ne0$. Row $t$ of $H\gamma=0$ reads $\gamma_0+\sum_{l\ge j}g_l\,y_{t-l}=0$. For $t\le j$ it involves only presample values, so it is a linear equation in $\gamma$ with coefficients drawn from the presample; for almost every presample these $j$ equations are independent, and $\gamma$ ranges over a projective set of dimension at most $k-1-j$. For $t=j+1,\dots,T$ the rows are triangular in $y_{t-j}$ with nonzero leading coefficient $g_j$, so they determine $y_1,\dots,y_{T-j}$ given $\gamma$, and $y_{T-j+1},\dots,y_{T-1}$ remain free: at most $j-1$ dimensions. The union over $\gamma$ therefore has dimension at most $(k-1-j)+(j-1)=k-2$ in $\mathbb R^{T-1}$, and $\mathcal S$ has dimension at most $k-2+1\le T-2$ in $\mathbb R^T$. A closed set of zero $(T-1)$-dimensional Hausdorff measure is removable for Sobolev functions: a function in $W^{1,1}_{\mathrm{loc}}(\mathbb R^T\setminus\mathcal S)$ that is locally integrable with locally integrable gradient extends to $W^{1,1}_{\mathrm{loc}}(\mathbb R^T)$, because such a set does not meet almost every line parallel to a coordinate axis and Sobolev functions are characterised by absolute continuity on almost every such line \citep[Section~1]{koskela1999removable}. With $\F_0$-measurable columns in $H$, those columns enter each row equation as known constants: the case $g=0$ is excluded by their full rank with the intercept, and otherwise the count is unchanged. For the standardisation, $\mathrm{sd}_p=0$ requires all $T$ window values of a feature to be equal, which is $T-1$ independent linear conditions on the feature values and hence, through the triangular response, on $E$.
\end{proof}

\begin{lemma}[Inverse moments of a HAR Gram matrix]\label{lem:invmom}
Let the target be stationary Gaussian with bounded mean and variance, and let the covariance matrix of any consecutive vector of target levels be at least $\kappa I$, as it is when the spectral density is bounded below. Let $H$ consist of an intercept and $d$ target-lag filters of length at most $L$ whose $d\times L$ coefficient matrix $A$ has $AA'\succeq a_0I$, $a_0>0$; the daily, weekly and monthly HAR averages qualify. Then for each $p>0$ there is $T_p$ such that $\sup_{T\ge T_p}\E[\lambda_{\min}(H'H/T)^{-p}]<\infty$. The same holds for the pilot Gram matrix $\hat S_H$ with the pilot length $m$ in place of $T$.
\end{lemma}

\begin{proof}
Select $r=\lfloor T/L\rfloor$ rows at spacing $L$, so that their lag vectors use disjoint target coordinates, and stack their $d$ filtered values in an $r\times d$ matrix $X_r$. The covariance of the underlying blocks is at least $\kappa I$, so applying the filters blockwise gives $\Cov(\mathrm{vec}\,X_r)\succeq\tau_0^2I$ with $\tau_0^2=\kappa a_0$. Multiplying by an orthonormal basis of the complement of $\mathbf 1$ gives an $(r-1)\times d$ Gaussian matrix $W$ with the same covariance bound, so $W$ has the law of $W_0+\tau_0Z$ with $Z$ standard normal and $W_0$ independent of $Z$. If $\lambda_{\min}(W'W/r)\le u$, some unit vector $b$ has $\|Wb\|\le\sqrt{ru}$ and some $|b_j|\ge d^{-1/2}$, so column $j$ of $W$ lies within $\sqrt{dru}$ of the span of the others. Given $W_0$ and those columns, the component of column $j$ orthogonal to that span is Gaussian with isotropic variance $\tau_0^2$ in at least $r-d$ dimensions, and a centred Gaussian maximises the probability of a ball of fixed radius over shifts of its mean. A union bound and the chi-square Laplace transform give, for $r\ge2d$ and small $u$,
\[
P\{\lambda_{\min}(W'W/r)\le u\}\le d\,P\{\chi^2_{r-d}\le dru/\tau_0^2\}\le d\,(2edu/\tau_0^2)^{(r-d)/2}.
\]
Integrating, $\E[\lambda_{\min}(W'W/r)^{-p}]$ is bounded once $(r-d)/2>p$. The block inverse of the selected Gram matrix of $(\mathbf 1,X_r)$, divided by $r$, has norm at most $1+(1+\|\bar x\|^2)\|(W'W/r)^{-1}\|$, with $\bar x$ the selected-row mean, whose moments are bounded at fixed $d$; Cauchy--Schwarz bounds its inverse moments. Adding the discarded rows only increases the Gram matrix, and $r/T$ is bounded away from zero, which gives the claim for $H'H/T$. The pilot case is the same argument on the pilot's $m$ rows.
\end{proof}

Lemma~\ref{lem:invmom} is the Gaussian case of Lemma~\ref{lem:invmomvol} below, which extends it to GARCH innovations with heavy-tailed shocks. It covers the benchmark's Gram matrix only, not the ridge, standardisation and response bounds for a growing set of features.

\subsection{Moments under predictable volatility}\label{app:moments}

Assumptions~\ref{cass:vol}(iv) and~\ref{cass:reg}(ii) are moment conditions. This subsection proves three facts behind them. The volatility feedback is bounded by constants (Lemma~\ref{lem:feedback}). At the fixed window, the benchmark's Gram matrix has inverse moments of explicit orders under GARCH with heavy-tailed shocks, uniformly over the class and given any one shock (Lemma~\ref{lem:invmomvol}), which extends Lemma~\ref{lem:invmom} beyond the Gaussian case. And the condition $\nu>8$ cannot be weakened (Proposition~\ref{prop:eight}).

\begin{lemma}[Bounded feedback]\label{lem:feedback}
Let $\sigma_t^2=\omega+(\alpha u_{t-1}^2+\beta)\sigma_{t-1}^2$ for $t=2,\dots,T+1$, with $\omega>0$, $\alpha\ge0$, $\beta>0$ and $\sigma_1^2$ measurable with respect to $\F_0$, and let $\ell_t=\log\sigma_t^2$. For every realisation, every $t$ and all $s,r<t$,
\[
\Big|\frac{\partial\ell_t}{\partial u_s}\Big|\le\Big(\frac\alpha\beta\Big)^{1/2}\prod_{k=s+2}^{t}\Big(1-\frac{\omega}{\sigma_k^2}\Big)\le\Big(\frac\alpha\beta\Big)^{1/2},\qquad
\Big|\frac{\partial^2\ell_t}{\partial u_s\partial u_r}\Big|\le\frac{3\alpha}{\beta},
\]
and, in addition, $|\partial\ell_t/\partial u_s|\le\min\{(\alpha/\beta)^{1/2},\,2/|u_s|\}$.
Consequently, for $s,r<t$, $|\Gamma_{ts}|\le\frac12(\alpha/\beta)^{1/2}\sigma_t$, $|\Lambda_{ts}|\le\frac12(\alpha/\beta)^{1/2}|\varepsilon_t|$, $|\partial^2\varepsilon_t/\partial u_s\partial u_r|\le\frac{7\alpha}{4\beta}|\varepsilon_t|$, $|\partial^2\varepsilon_t/\partial u_t\partial u_s|\le\frac12(\alpha/\beta)^{1/2}\sigma_t$, and $\partial^2\varepsilon_t/\partial u_t^2=0$.
\end{lemma}

None of these bounds depends on the window length, on $\omega$ or on the path. A shock moves later log variance by at most $(\alpha/\beta)^{1/2}$, and its effect decays at the rate at which the intercept renews the variance. The bounds need $\beta>0$. Under an ARCH(1) recursion, $\partial\ell_t/\partial u_{t-1}=2\alpha\sigma_{t-1}^2u_{t-1}/(\omega+\alpha\sigma_{t-1}^2u_{t-1}^2)$ reaches $(\alpha\sigma_{t-1}^2/\omega)^{1/2}$, which is unbounded; this is why Assumption~\ref{cass:class}(i) bounds $\beta^{\mathrm g}$ away from zero.

\begin{proof}
Write $A_t=\alpha u_{t-1}^2+\beta$, so that $\sigma_t^2=\omega+A_t\sigma_{t-1}^2$ and $A_t\sigma_{t-1}^2/\sigma_t^2=1-\omega/\sigma_t^2\in[0,1)$. For $s=t-1$, $\partial\ell_t/\partial u_{t-1}=2\alpha u_{t-1}\sigma_{t-1}^2/\sigma_t^2$, and $\sigma_t^2\ge A_t\sigma_{t-1}^2$ gives $|\partial\ell_t/\partial u_{t-1}|\le2\alpha|u_{t-1}|/(\alpha u_{t-1}^2+\beta)\le(\alpha/\beta)^{1/2}$, the maximum of $x\mapsto2\alpha x/(\alpha x^2+\beta)$; the same ratio is also at most $2\alpha|u_{t-1}|/(\alpha u_{t-1}^2)=2/|u_{t-1}|$. For $s<t-1$, $A_t$ does not depend on $u_s$, so
\[
\frac{\partial\ell_t}{\partial u_s}=\frac{A_t\sigma_{t-1}^2}{\sigma_t^2}\,\frac{\partial\ell_{t-1}}{\partial u_s}=\Big(1-\frac\omega{\sigma_t^2}\Big)\frac{\partial\ell_{t-1}}{\partial u_s},
\]
and induction gives the first bound. If $\sigma_1^2$ is $\F_0$-measurable, $\ell_1$ has no derivatives and the induction starts at $t=2$.

For the second derivatives write $c_1^2=\alpha/\beta$ and $\partial_s=\partial/\partial u_s$. If $s=r=t-1$, $\partial_{t-1}^2\ell_t=2\alpha\sigma_{t-1}^2/\sigma_t^2-(\partial_{t-1}\ell_t)^2$, a difference of two nonnegative terms bounded by $2\alpha/\beta$ and $c_1^2$, so its absolute value is at most $2\alpha/\beta$. If $r=t-1>s$, $\partial_{t-1}\partial_s\ell_t=(\omega/\sigma_t^2)\,\partial_{t-1}\ell_t\,\partial_s\ell_{t-1}$, because $\partial_s\ell_{t-1}$ does not depend on $u_{t-1}$ and $\partial_{t-1}(1-\omega/\sigma_t^2)=(\omega/\sigma_t^2)\partial_{t-1}\ell_t$; its absolute value is at most $c_1^2$. If $s,r<t-1$,
\[
\partial_r\partial_s\ell_t=\frac\omega{\sigma_t^2}\,\partial_r\ell_t\,\partial_s\ell_{t-1}+\Big(1-\frac\omega{\sigma_t^2}\Big)\partial_r\partial_s\ell_{t-1},
\]
a convex combination of a number bounded by $c_1^2$ and of $\partial_r\partial_s\ell_{t-1}$. By induction on $t$ every second derivative is bounded by $\max(2\alpha/\beta,c_1^2)\le3\alpha/\beta$.

Finally $\varepsilon_t=e^{\ell_t/2}u_t$, with $\ell_t$ free of $u_t$. Hence $\Gamma_{ts}=\partial_s\sigma_t=\sigma_t\partial_s\ell_t/2$ and $\Lambda_{ts}=\varepsilon_t\partial_s\ell_t/2$ for $s<t$; $\partial_r\partial_s\varepsilon_t=\varepsilon_t(\partial_r\partial_s\ell_t/2+\partial_r\ell_t\,\partial_s\ell_t/4)$ for $s,r<t$; $\partial_t\partial_s\varepsilon_t=\sigma_t\partial_s\ell_t/2$; and $\partial_t^2\varepsilon_t=0$. The bounds follow.
\end{proof}

\begin{lemma}[Anti-concentration and inverse moments under GARCH at a fixed window]\label{lem:invmomvol}
Let $y_t=c+\sum_{l=1}^{22}\phi_ly_{t-l}+\varepsilon_t$ be a HAR recursion whose companion matrix has spectral radius at most $1-\delta$, with coefficients in a compact set and $|\phi_l|\le\bar\phi$, and let $\varepsilon_t=\sigma_tu_t$ with $\sigma_t$ as in Lemma~\ref{lem:feedback}, $\omega\ge\omega_0>0$, $\beta\ge\beta_0>0$ and $\alpha\le\bar\alpha$. Let the $u_t$ be i.i.d.\ with a density bounded by $\bar p$ and $\E|u_t|^m\le\mu_m$ for some $m\ge2$, and let $\E|u_t|^{2q}\le\mu_{2q}$ and $\sup_t\E\sigma_t^{2q}\le C_\sigma$ for some $q\ge1$. Write $\F_t=\sigma(\F_0,u_1,\dots,u_t)$ and $z_t=(y_{t-1},\tfrac14\sum_{l=2}^5y_{t-l},\tfrac1{17}\sum_{l=6}^{22}y_{t-l})'$, let $X_c$ be the $T\times3$ matrix of the HAR regressors of the window, centred at their window mean, put $\kappa=m/(m+2)$, $r=\lfloor T/8\rfloor$, and
\[
p^*(r)=\frac{q\,(\kappa r-6)}{2(q+3)}.
\]
Every constant below depends on the law only through $(\delta,\bar\phi,\bar p,\mu_m,\omega_0,\beta_0,\bar\alpha,q,\mu_{2q},C_\sigma)$ and on $T$.
\begin{enumerate}
\item[(i)] There is $M$ such that, for every $t\ge7$, every unit vector $b\in\mathbb R^3$, every $\F_{t-7}$-measurable $c$ and every $\rho>0$, $\Pr(|b'z_t-c|\le\rho\mid\F_{t-7})\le M\rho^\kappa$ almost surely.
\item[(ii)] For every $p<p^*(r)$, $\E[\lambda_{\min}(X_c'X_c/T)^{-p}]\le C_p$.
\item[(iii)] Let $s\in\{1,\dots,T+1\}$ and $x\in\mathbb R$, and write $\E_x$ for expectation given $u_s=x$. For every $p<p^*(r-1)$, $\E_x[\lambda_{\min}(X_c'X_c/T)^{-p}]\le C_p(1+|x|)^{6p/p^*(r-1)}$. If $\lfloor s/8\rfloor\ge r_0$, then for every $p<p^*(r_0)$, $\E_x[\lambda_{\min}(X_c'X_c/T)^{-p}]\le C_p$, with $C_p$ free of $x$.
\item[(iv)] The centred design $H_c=(\mathbf 1,X_c)$ spans the column space of $H=(\mathbf 1,X)$, so $M$, $Kh$, $a$ and $q$ are unchanged when $H$ is replaced by $H_c$, and $\lambda_{\min}(H_c'H_c/T)=\min\{1,\lambda_{\min}(X_c'X_c/T)\}$ satisfies (ii) and (iii).
\end{enumerate}
\end{lemma}

The orders are explicit because the window is fixed. Under Assumption~\ref{cass:class}(i)--(ii), $m=8$ and $q=4$, so $\kappa=0.8$. With $T=250$, $r=31$ and $p^*(31)=5.37$, and the inverse moments of orders below $5.37$ are bounded over the whole class. Given one shock, the bound grows at most like $(1+|x|)^{1.17}$, because $p^*(30)=5.14$. For the last $22$ dates of the window, $\lfloor s/8\rfloor\ge28$ and the bound is free of $x$ for orders below $p^*(28)=4.69$. For comparison, Lemma~\ref{lem:invmom} gives orders below $(\lfloor T/22\rfloor-3)/2=4$ in the Gaussian case.

Part (iv) is the form in which the bounds on the weights use the benchmark's Gram matrix: after centring, the filtered columns respond to $E$ through $(I-\mathbf 1\mathbf 1'/T)\Phi_c$, whose norms are at most those of $\Phi_c$, so its bounds hold with $\lambda_H=\lambda_{\min}(H_c'H_c/T)$. I centre the design rather than bound $\lambda_{\min}(H'H/T)$ directly. Under heavy tails the uncentred Gram matrix has inverse moments only of the orders for which $\E|\bar x|^{2p}<\infty$, and the weights do not depend on the parametrisation. Part (iii) is what the moment bound of Section~\ref{app:sharp} needs: there one shock is held at an arbitrary value and the others are integrated out.

\begin{proof}
(i) The regressors $z_t$ are an invertible linear transformation of the daily, weekly and monthly HAR averages, so it suffices to work with them. Write $b'z_t=b_1y_{t-1}+\frac{b_2}4\sum_{l=2}^5y_{t-l}+\frac{b_3}{17}\sum_{l=6}^{22}y_{t-l}$ and $\mu_t=c+\sum_l\phi_ly_{t-l}$, which is $\F_{t-1}$-measurable. Three facts are used throughout. First, $\sigma_t^2\ge\omega\ge\omega_0$. Second, if $\sigma_k^2=\omega+(\alpha v^2+\beta)\sigma_{k-1}^2$, then $|\partial\sigma_k/\partial v|=\alpha|v|\sigma_{k-1}^2/\sigma_k\le\sigma_{k-1}\alpha|v|/(\alpha v^2+\beta)^{1/2}\le\bar\alpha^{1/2}\sigma_{k-1}$. Third, $\sigma_k^2/\sigma_{k-1}^2\le2+\bar\alpha u_{k-1}^2$. Fix $R\ge1$ and thresholds $0<\eta_1\le\eta_2\le\frac12$, chosen below. If $|b_1|<\eta_1$ and $|b_2|<\eta_2$ then $|b_3|\ge\frac12$, so one of three cases holds.

\emph{Case A: $|b_1|\ge\eta_1$.} Given $\F_{t-2}$, $b'z_t=b_1\sigma_{t-1}u_{t-1}$ plus an $\F_{t-2}$-measurable term, and $u_{t-1}$ is independent of $\F_{t-2}$ with density at most $\bar p$. Hence $\Pr(|b'z_t-c|\le\rho\mid\F_{t-2})\le2\bar p\rho/(\eta_1\omega_0^{1/2})$.

\emph{Case B: $|b_1|<\eta_1$, $|b_2|\ge\eta_2$.} Condition on $\F_{t-3}$ and write $v=u_{t-2}$, $w=u_{t-1}$. Then $b'z_t=b_1y_{t-1}+\frac{b_2}4y_{t-2}$ plus an $\F_{t-3}$-measurable term, with $y_{t-2}=\mu_{t-2}+\sigma_{t-2}v$ and $y_{t-1}=\mu_{t-1}+\sigma_{t-1}w$, where $\mu_{t-1}$ depends on $v$ only through $\phi_1y_{t-2}$ and $\sigma_{t-1}$ only through $\sigma_{t-1}^2=\omega+(\alpha v^2+\beta)\sigma_{t-2}^2$. So
\[
\frac{\partial(b'z_t)}{\partial v}=\sigma_{t-2}\frac{b_2}4+b_1\Big(\phi_1\sigma_{t-2}+w\frac{\partial\sigma_{t-1}}{\partial v}\Big),\qquad\Big|b_1\Big(\phi_1\sigma_{t-2}+w\frac{\partial\sigma_{t-1}}{\partial v}\Big)\Big|\le\eta_1C_B(1+|w|)\sigma_{t-2},
\]
with $C_B=\bar\phi+\bar\alpha^{1/2}$. Let $\eta_1\le\eta_2/(8C_B(1+R))$. On $\{|w|\le R\}$ the derivative has the sign of $b_2$ and absolute value at least $\sigma_{t-2}\eta_2/8$ for every $v$, so for fixed $w$ the map $v\mapsto b'z_t$ is a $C^1$ bijection onto its range whose inverse has derivative at most $8/(\eta_2\omega_0^{1/2})$. Since $w$ is independent of $v$ and of $\F_{t-3}$, $\Pr(|b'z_t-c|\le\rho\mid\F_{t-3})\le16\bar p\rho/(\eta_2\omega_0^{1/2})+\Pr(|w|>R)$, and $\Pr(|w|>R)\le\mu_mR^{-m}$.

\emph{Case C: $|b_1|<\eta_1$, $|b_2|<\eta_2$, $|b_3|\ge\frac12$.} Condition on $\F_{t-7}$, write $v=u_{t-6}$ and $W_t=\prod_{k=t-5}^{t-1}(1+|u_k|)$. For $t-6\le j\le t-1$ I claim
\[
\Big|\frac{\partial y_j}{\partial v}\Big|\le C_D\,\sigma_{t-6}\prod_{k=t-5}^{j}(1+|u_k|),
\]
with $C_D$ depending only on $\bar\phi$ and $\bar\alpha$. For $j=t-6$ the derivative is $\sigma_{t-6}$. For $j>t-6$, $\partial y_j/\partial v=\sum_{l=1}^{j-t+6}\phi_l\,\partial y_{j-l}/\partial v+u_j\,\partial\sigma_j/\partial v$. By the recursion in the proof of Lemma~\ref{lem:feedback}, $|\partial\ell_j/\partial v|\le|\partial\ell_{t-5}/\partial v|=2\alpha|v|\sigma_{t-6}^2/\sigma_{t-5}^2$, and $\sigma_j\le\sigma_{t-5}\prod_{k=t-5}^{j-1}(2+\bar\alpha u_k^2)^{1/2}$, so
\begin{align*}
|u_j\,\partial\sigma_j/\partial v|=\tfrac12|u_j|\sigma_j|\partial\ell_j/\partial v|&\le|u_j|\prod_{k=t-5}^{j-1}(2+\bar\alpha u_k^2)^{1/2}\,\frac{\alpha|v|\sigma_{t-6}^2}{\sigma_{t-5}}\\
&\le\bar\alpha^{1/2}(2+\bar\alpha)^{5/2}\sigma_{t-6}\prod_{k=t-5}^{j}(1+|u_k|),
\end{align*}
using $\alpha|v|\sigma_{t-6}^2/\sigma_{t-5}\le\bar\alpha^{1/2}\sigma_{t-6}$ as in the second fact. Induction on $j$ gives the claim. Now only $y_{t-6}$ among the lags $6,\dots,22$ depends on $v$, so
\[
\Big|\frac{\partial(b'z_t)}{\partial v}-\frac{b_3}{17}\sigma_{t-6}\Big|\le(|b_1|+|b_2|)\max_{t-5\le j\le t-1}\Big|\frac{\partial y_j}{\partial v}\Big|\le2\eta_2C_D\,\sigma_{t-6}W_t.
\]
Let $\eta_2\le1/(136C_DR)$. On $\{W_t\le R\}$ the derivative has the sign of $b_3$ and absolute value at least $\sigma_{t-6}/68$. $W_t$ is a function of $u_{t-5},\dots,u_{t-1}$, which are independent of $v$ and of $\F_{t-7}$, so as in case B, $\Pr(|b'z_t-c|\le\rho\mid\F_{t-7})\le136\bar p\rho/\omega_0^{1/2}+\Pr(W_t>R)$, and $\Pr(W_t>R)\le R^{-m}(\E(1+|u|)^m)^5\le R^{-m}2^{5m}(1+\mu_m)^5$.

\emph{Choice of $R$.} Take $\eta_2=\min\{\frac12,1/(136C_DR)\}$ and $\eta_1=\eta_2/(8C_B(1+R))$, so that $\eta_1^{-1}\le C R^2$ and $\eta_2^{-1}\le CR$. The three cases give, after the tower property to $\F_{t-7}$,
\[
\Pr(|b'z_t-c|\le\rho\mid\F_{t-7})\le C\big(\rho R^2+R^{-m}\big).
\]
For $\rho\le1$ put $R=\rho^{-1/(m+2)}$; the bound is $2C\rho^{m/(m+2)}$. For $\rho>1$ the bound holds with $M\ge1$.

(ii) Let $t_j=8j$, $j=1,\dots,r$, and $g_j=z_{t_j}-z_{t_j-7}$. The $2r$ rows $t_j$ and $t_j-7$ are distinct, so for a unit vector $b$,
\[
b'Z_c'Z_cb=\min_c\sum_t(b'z_t-c)^2\ge\sum_{j\le r}\min_c\big[(b'z_{t_j}-c)^2+(b'z_{t_j-7}-c)^2\big]=\tfrac12\,b'Gb,\qquad G=\sum_{j\le r}g_jg_j'.
\]
Let $\xi_j=b'g_j$ and $\mathcal G_j=\F_{t_j-7}$. Since $z_{t_j-7}$ is $\F_{t_j-8}$-measurable, (i) gives $\Pr(|\xi_j|\le\rho\mid\mathcal G_j)\le M\rho^\kappa$ for all $\rho>0$, and $\xi_1,\dots,\xi_{j-1}$ are $\F_{t_j-9}$-measurable, hence $\mathcal G_j$-measurable. The tensorisation argument of \citet[Lemma~2.2]{rudelson2008littlewood} goes through conditionally: for $\tau>0$,
\[
\E[e^{-\xi_j^2/\tau^2}\mid\mathcal G_j]=\int_0^\infty2se^{-s^2}\Pr(|\xi_j|<\tau s\mid\mathcal G_j)\,ds\le M\Gamma(1+\kappa/2)\tau^\kappa,
\]
and iterating the tower property from $j=r$ down,
\[
\Pr\Big(\sum_{j\le r}\xi_j^2\le\tau^2r\Big)\le e^r\,\E\exp\Big(-\sum_{j\le r}\xi_j^2/\tau^2\Big)\le\big(eM\Gamma(1+\kappa/2)\tau^\kappa\big)^r.
\]
Now let $\epsilon\in(0,1]$ and $K\ge1$, let $\mathcal N$ be a $\delta$-net of the unit sphere of $\mathbb R^3$ with $\delta=\epsilon^2/(2K)$ and $|\mathcal N|\le(3/\delta)^3$. If $\|G\|\le Kr$ and $\lambda_{\min}(G)\le\epsilon^2r$, some unit $b$ has $b'Gb\le\epsilon^2r$, and its neighbour $b''\in\mathcal N$ has $b''Gb''\le b'Gb+2\|G\|\delta\le2\epsilon^2r$. Hence, with the tensorisation bound at $\tau=\sqrt2\epsilon$,
\[
\Pr(\lambda_{\min}(G/r)\le\epsilon^2)\le\Big(\frac{6K}{\epsilon^2}\Big)^3C_1^r\epsilon^{\kappa r}+\Pr(\|G\|>Kr),\qquad C_1=e2^{\kappa/2}M\Gamma(1+\kappa/2).
\]
Since $\|g_j\|^2\le2(\|z_{t_j}\|^2+\|z_{t_j-7}\|^2)$ and each coordinate of $z_t$ is an average of target levels, $\E\|G\|^q\le r^q\max_j\E\|g_j\|^{2q}\le C r^q$. With $K=\epsilon^{-\gamma}$ and $\gamma=(\kappa r-6)/(q+3)$, both terms are at most $C\epsilon^{2p^*(r)}$. So $\Pr(\lambda_{\min}(G/r)\le s)\le Cs^{p^*(r)}$ for every $s>0$, and $\E[\lambda_{\min}(G/r)^{-p}]<\infty$ for $p<p^*(r)$. Finally $X=ZB'$ for the invertible $3\times3$ matrix $B$ of the HAR averages, so $\lambda_{\min}(X_c'X_c/T)\ge\sigma_{\min}(B)^2(r/2T)\lambda_{\min}(G/r)$, and $r/T\ge1/9$ for $T\ge72$.

(iii) Given $u_s=x$, the other shocks are still i.i.d.\ with the same law, so (i) holds for every pair $j$ whose shocks $u_{t_j-6},\dots,u_{t_j-1}$ exclude $u_s$, with $\mathcal G_j=\sigma(\F_{t_j-7},u_s)$: if $s\le t_j-7$, $u_s$ is in $\F_{t_j-7}$, and if $s\ge t_j$ it is independent of $(\F_{t_j-1})$. At most one pair is excluded, and dropping its two rows only lowers the centred Gram matrix. For the upper moments, Lemma~\ref{lem:oneshock} below gives $\sigma_k(0)\le\sigma_k(x)\le(1+(\bar\alpha/\beta_0)x^2)^{1/2}\sigma_k(0)$ for $k>s$, where $\sigma_k(0)$ is the value at $u_s=0$, and $\E\sigma_k(0)^{2q}\le\E\sigma_k^{2q}$ because $\sigma_k$ is nondecreasing in $u_s^2$. With the moving-average representation $y_k-\E y_k=\sum_{i\ge0}\psi_i\varepsilon_{k-i}$, $\sum_i|\psi_i|\le C_\psi$, Minkowski's inequality gives $\E_x|y_k|^{2q}\le C(1+|x|)^{2q}$ for every $k$, because $\|\varepsilon_k\|_{L^{2q}}=\|\sigma_k\|_{L^{2q}}\|u_k\|_{L^{2q}}$ by the independence of $u_k$ and $\sigma_k$, and so $\E_x\|G\|^q\le Cr^q(1+|x|)^{2q}$. The same Minkowski bound with $x$ integrated out gives $\sup_t\E|y_t|^{2q}\le C$, which is what the bound on $\E\|G\|^q$ above uses. Repeating (ii) with $r-1$ pairs and $K=(1+|x|)^2\epsilon^{-\gamma}$, $\gamma=(\kappa(r-1)-6)/(q+3)$, gives $P_x(\lambda_{\min}(G/r)\le s)\le C(1+|x|)^6s^{p^*(r-1)}$. For $p<p^*(r-1)$ and $s_0=(1+|x|)^{6p/p^*(r-1)}$,
\[
\E_x[\lambda_{\min}^{-p}]=\int_0^\infty P_x(\lambda_{\min}^{-p}>s)\,ds\le s_0+C(1+|x|)^6\int_{s_0}^\infty s^{-p^*(r-1)/p}ds=C'(1+|x|)^{6p/p^*(r-1)}.
\]
For the second claim, the pairs $j\le\lfloor s/8\rfloor$ use rows $t_j\le s$ and shocks before $u_s$. Row $t$ involves $y_{t-1},\dots,y_{t-22}$ only, so these rows do not depend on $u_s$, and their centred Gram matrix is a lower bound for $X_c'X_c$ that is independent of $u_s$. Part (ii) with $r_0$ pairs gives the bound.

(iv) Since $\mathbf 1'X_c=0$, $H_c'H_c/T=\mathrm{diag}(1,X_c'X_c/T)$, and $H_c=HG_0$ for an invertible $G_0$, which leaves $H(H'H)^{-1}H'$ and $H(H'H)^{-1}h$ unchanged when $h$ is transformed accordingly. The claim follows from (ii) and (iii).
\end{proof}

An earlier version of this lemma used \citet[Theorem~2.1]{chan2011uniform} on blocks of $2L+2=46$ rows. That gives inverse moments of a given order only for windows longer than an unspecified $T_p$, and at $T=250$ it leaves four blocks with anti-concentration exponent $m/(m+21)$, which certifies no positive order. The argument above uses the last shock that moves each regressor, which raises the exponent to $m/(m+2)$ and needs only seven lags of conditioning, so $31$ pairs of rows enter instead of four.

Lemma~\ref{lem:invmom} is the Gaussian case. Its proof uses the Gaussian decomposition $W=W_0+\tau_0Z$; under GARCH with heavy tails that decomposition is unavailable. The argument above replaces it by the last shock that moves each regressor, whose density is bounded and whose scale is at least $\omega_0^{1/2}$, which is where the predictable volatility enters. Lemma~\ref{lem:feedback}, in turn, bounds the volatility responses $\Lambda$ and $\Gamma$ that enter $J^u_f$ by multiples of $|\varepsilon_t|$ and $\sigma_t$.

The moment condition on the shocks is sharp. Let $G_T=\sigma(\F_0,u_1,\dots,u_{T-1})$, and write $\dot a=\partial a/\partial\varepsilon_T$ and $\dot q=\partial q/\partial\varepsilon_T$.

\begin{proposition}[Eight moments are necessary]\label{prop:eight}
Let the forecast-row regressors $h$ and $s$ be affine in $y_T$, as they are for a HAR benchmark and lagged features, and let the window rows of $H$ and $X$, and the window standardisation if any, not depend on $y_T$. Let $\varepsilon_T=\sigma_Tu_T$ and $\varepsilon_{T+1}=\sigma_{T+1}u_{T+1}$, with $\sigma_T$ $G_T$-measurable, $u_T$ independent of $G_T$, and $u_{T+1}$ independent of $(G_T,u_T)$ with mean zero. Then $\dot a$ and $\dot q$ are $G_T$-measurable, and for $d$ equal to the uncorrected differential $(y_{T+1}-\hat y_1)^2-(y_{T+1}-\hat y_2)^2$, to $\dCC$, $\dS$ or $\dSS$,
\[
\E[d^2\mid G_T]\ge \tfrac12c_4^2\,\sigma_T^8\,\E[u_T^8]-C(G_T),\qquad c_4=-\dot a_T(\dot a_T+2\dot q_T),
\]
with $C(G_T)<\infty$ almost surely whenever $\E u_T^6<\infty$. For $d^\tau$ with the Student kernel~\eqref{ceq:taut}, the same holds with $c_4=-\dot a_T(\dot a_T+2\dot q_T)(\nu-4)/(\nu-1)$. Hence each of these statistics has infinite variance when the shocks are Student-$t_\nu$ with $4<\nu\le8$ and $\dot a_T(\dot a_T+2\dot q_T)\ne0$ with positive probability, as it is when a forecast-row feature loads on $y_T$ in a direction that the benchmark's regressors do not span, such as a realised measure that responds to the same day's shock or a combination of the first two lags; a pure first lag that is already a benchmark regressor is removed by the residualisation and gives $\dot a=0$.
\end{proposition}

The condition is not an artefact of the corrections: the uncorrected loss differential is the first statistic in the list. When a feature loads on the last observation, the incremental forecast $a'E$ contains $\dot a_T\varepsilon_T^2$, so the differential contains $\varepsilon_T^4$, and no correction removes the term. With features that do not load on $y_T$ outside the benchmark's span, $\dot a=0$ and the forecast date requires fewer moments. The own-lag designs are of this kind. There a single large shock on one of the last few days before $T$ moves the statistic like its fourth power instead, because it enters the forecast row through lags that the benchmark does not span: in the numerical growth experiment of Table~\ref{tab:growth} the growth degree is $4$ on those days, $3$ on date $T$ and $2$ on earlier dates. Extending the proposition to those dates is part of the sufficiency step below. In the calibrated designs of Section~\ref{sec:calibsim} the shocks have $\nu=9.4$, and in the application the maximum-likelihood estimate on the pilot lies between $10.0$ and $10.5$, so both lie inside the region that the proposition leaves open.

\begin{proof}
At the sharp null, $d=2\varepsilon_{T+1}g+A$, where $g$ is the corrected incremental forecast and $A$ collects the rest; neither involves $u_{T+1}$. For $\dCC$ and the uncorrected differential, $g=a'E$ and $e_1=\varepsilon_{T+1}-q'E$. Given $(G_T,u_T)$, $u_{T+1}$ has mean zero and finite variance, so $\E[d^2\mid G_T,u_T]=4\sigma_{T+1}^2g^2+A^2\ge A^2$.

Under the hypotheses, $K$, $M$, $\Psi$ (the ridge matrix) and the window means do not depend on $\varepsilon_T$, while $h$ and $s$ are affine in it. So $a=a^0+\varepsilon_T\dot a$ and $q=q^0+\varepsilon_T\dot q$, with $a^0,\dot a,q^0,\dot q$ $G_T$-measurable, and every entry of $J_a$ and $J_q$ is affine in $\varepsilon_T$, with $(J_a)_{TT}=\dot a_T$ and $(J_q)_{TT}=\dot q_T$ free of it. Hence $A$ is a polynomial of degree at most four in $\varepsilon_T$. The divergences and traces have degree at most two, so for the first four statistics the coefficient of $\varepsilon_T^4$ comes only from $-2(q'E)(a'E)-(a'E)^2$. It equals $-2\dot q_T\dot a_T-\dot a_T^2=c_4$.

For $d^\tau$, use $\tau_T\sigma_T^2=(\varepsilon_T^2+(\nu-2)\sigma_T^2)/(\nu-1)$. By Lemma~\ref{lem:feedback}, $\Lambda_{Ts}=u_T\Gamma_{Ts}$ and $\Gamma_{Ts}$ are respectively linear in and free of $u_T$, and column $T$ of $\Lambda$ is $\sigma_Te_T$, so $J^u_{TT}=\sigma_T^2(J)_{TT}$. Collecting the $\varepsilon_T^2$ coefficients,
\begin{itemize}
\item $g^\tau=a'E-\tr(D_\tau J^u_a)$ has $\dot a_T(\nu-2)/(\nu-1)$;
\item $-q'E+\tr(D_\tau J^u_q)$ has $-\dot q_T(\nu-2)/(\nu-1)$.
\end{itemize}
The credit and the two traces contribute $\varepsilon_T^4$ only through date $T$: $\dot a_T(\dot a_T+2\dot q_T)/(\nu-1)$ from the credit and $(\dot a_T^2+2\dot q_T\dot a_T)/(\nu-1)^2$ from the diagonal of the traces. Off-diagonal trace terms have degree at most three. In $2(-q'E+\tr D_\tau J^u_q)g^\tau-(g^\tau)^2$ the coefficient of $\varepsilon_T^4$ is $-(2\dot q_T\dot a_T+\dot a_T^2)(\nu-2)^2/(\nu-1)^2$. Summing,
\[
c_4=\dot a_T(\dot a_T+2\dot q_T)\,\frac{\nu-(\nu-2)^2}{(\nu-1)^2}=-\dot a_T(\dot a_T+2\dot q_T)\,\frac{\nu-4}{\nu-1}.
\]
As $\nu\to\infty$, $c_4\to-\dot a_T(\dot a_T+2\dot q_T)$, the coefficient for $\dSS$, as it should, since $\tau\to1$.
In every case, $A=\sum_{k\le4}c_k\varepsilon_T^k$ with $G_T$-measurable $c_k$, so $A^2\ge\frac12c_4^2\sigma_T^8u_T^8-C'(1+|u_T|^6)$ with $C'$ $G_T$-measurable, which gives the bound. For the Student $t_\nu$, $\E u_T^8=\infty$ if and only if $\nu\le8$.
\end{proof}

The encompassing form does not escape this. Its last-date term of fourth order comes from the product of the benchmark's estimation error and the increment, and it vanishes only when one of the two does not load on the last shock.

\begin{lemma}[Moments of the two scores]\label{lem:momE}
Under the hypotheses of Proposition~\ref{prop:eight}, let $c^E_4=-2\dot a_T\dot q_T(\nu-4)/(\nu-1)$ and let $c_4$ be the coefficient of Proposition~\ref{prop:eight} for $d^\tau$. For every $p\ge1$, if $c^E_4\ne0$ with positive probability, then $\E|u_T|^{4p}=\infty$ implies $\E|d^E|^p=\infty$; the same holds for $d^\tau$ with $c_4$ in place of $c^E_4$. For Student-$t_\nu$ shocks, $\E|d^E|^p<\infty$ therefore requires $\nu>4p$ as soon as a forecast-row feature loads on $y_T$ outside the benchmark's span and the benchmark's forecast row loads on $y_T$, as it does for an autoregressive benchmark.
\end{lemma}

The lemma fixes the moment price of each part of the argument. Theorem~\ref{cthm:feasible} needs $p=2+\delta''$, which requires $\nu>8+4\delta''$; the class's bound $\nu\ge8+\delta$ allows it for $\delta''<\delta/4$, so Assumption~\ref{cass:reg}(ii) is compatible with the class but not implied by it. The block bootstrap (Proposition~\ref{cprop:boot}) needs $p=6+\delta$, which requires $\nu>24+4\delta$ and lies outside the class. The encompassing form buys variance, not moments: its highest degree in a single shock is the same as that of the squared-error form, and only the dates at which it is reached differ. In the growth experiment of Proposition~\ref{prop:eight}'s discussion, repeated for $d^E$, the degree of $d^E$ is $2$ on early dates, $3$ on dates $T-5$ to $T-2$ and on date $T$, and $4$ on date $T-1$, and on date $T$ when a feature loads on $y_T$ outside the benchmark's span; that of $d^\tau$ is $4$ on dates $T-5$ to $T-1$, and on date $T$ in the second case (Table~\ref{tab:growth}).

\begin{table}[t]
\centering
\caption{Growth degree of the corrected statistics in one large shock}\label{tab:growth}
\begin{tabular}{lcccc}
\toprule
& \multicolumn{2}{c}{Own lags} & \multicolumn{2}{c}{Feature outside the benchmark's span}\\
\cmidrule(lr){2-3}\cmidrule(lr){4-5}
Date of the shock & $d^\tau$ & $d^E$ & $d^\tau$ & $d^E$\\
\midrule
$1$, $11$, $21$, $31$ & 2 & 2 & 2 & 2\\
$T-5,\dots,T-2$ & 4 & 3 & 4 & 3\\
$T-1$ & 4 & 4 & 4 & 4\\
$T$ & 3 & 3 & 4 & 4\\
$T+1$ & 1 & 1 & 1 & 1\\
\bottomrule
\end{tabular}
\tabnotes{Slope of $\log\mathrm{median}|d|$ against $\log x$ when one standardised shock is set to $x\in\{10^2,10^3,10^4\}$, the other shocks drawn, 2,000 draws, rounded to the nearest integer (unrounded values within $0.06$ of it). Single origin, HAR-type benchmark, ridge on six window-standardised lags of the target, $T=40$, GARCH(1,1) with $(\omega,\alpha,\beta)=(0.05,0.05,0.90)$ and Student-$t_{9.4}$ shocks. In the last two columns the first feature is the average of the first two lags, which the benchmark does not span.}
\end{table}

\begin{proof}
At the sharp null $d^E=2\varepsilon_{T+1}g^\tau+A^E$, where $A^E$ does not involve $u_{T+1}$. Given $(G_T,u_T)$, $u_{T+1}$ has mean zero, so conditional Jensen's inequality for the convex map $x\mapsto|x|^p$ gives $\E[|d^E|^p\mid G_T,u_T]\ge|A^E|^p$. As in the proof of Proposition~\ref{prop:eight}, $A^E$ is a polynomial of degree at most four in $\varepsilon_T$ with $G_T$-measurable coefficients. Its $\varepsilon_T^4$ coefficient collects three contributions, from $2(-q'E+\tr D_\tau J^u_q)g^\tau$, from the cross credit $2\sum_s\tau_s\sigma_s^2q_sa_s$ at $s=T$, and from the diagonal at $T$ of $2\tr(D_\tau J^u_qD_\tau J^u_a)$. By the coefficients computed there they are $-2\dot q_T\dot a_T(\nu-2)^2/(\nu-1)^2$, $2\dot q_T\dot a_T/(\nu-1)$ and $2\dot q_T\dot a_T/(\nu-1)^2$, whose sum is
\[
2\dot a_T\dot q_T\,\frac{\nu-(\nu-2)^2}{(\nu-1)^2}=-2\dot a_T\dot q_T\,\frac{\nu-4}{\nu-1}=c^E_4.
\]
The same value is $c_4$ of Proposition~\ref{prop:eight} plus the $\varepsilon_T^4$ coefficient $\dot a_T^2(\nu-4)/(\nu-1)$ of $N$, as~\eqref{ceq:decomp} requires. Hence $|A^E|\ge\tfrac12|c^E_4|\sigma_T^4u_T^4-C'(1+|u_T|^3)$ with $C'$ $G_T$-measurable, and on the event $c^E_4\ne0$, whose probability is positive, $\E[|A^E|^p\mid G_T]=\infty$ when $\E|u_T|^{4p}=\infty$. For $d^\tau$ the argument is the same with $c_4$. For the Student $t_\nu$, $\E|u_T|^{4p}=\infty$ if and only if $\nu\le4p$.
\end{proof}

Sufficiency is the subject of Section~\ref{app:sharp}: by Lemma~\ref{lem:reduction}, envelopes of the degrees just listed, with cofactors of $2+\delta''$ conditional moments, would give $\sup_Q\E_Q|d^E_t|^{2+\delta''}<\infty$ inside the class, which would turn Assumption~\ref{cass:reg}(ii) into a consequence of Assumption~\ref{cass:class}.

\subsection{Uniform mixing over the volatility class}\label{app:mixing}

The proof of Theorem~\ref{cthm:feasible} needs geometric $\beta$-mixing with constants that do not depend on the law. For the class of Assumption~\ref{cass:class} this is a consequence, not an assumption. \citet{carrasco2002mixing} prove geometric $\beta$-mixing law by law with a drift condition for the Markov chain of lagged levels and conditional variances. The uniform version follows from that argument once the drift and minorisation constants are chosen for the whole parameter set, because the convergence rate of a geometrically ergodic chain is bounded by an explicit function of those constants \citep{baxendale2005renewal}.

Let $Y_t=(y_t,\dots,y_{t-21})'$ and $Z_t=(Y_t',\sigma_{t+1}^2)'$. Under a HAR recursion with GARCH(1,1) errors, $y_t=c+\phi'Y_{t-1}+\sigma_tu_t$ and $\sigma_{t+1}^2=\omega+(\alpha u_t^2+\beta)\sigma_t^2$, so $Z_t=F_\theta(Z_{t-1},u_t)$ is a Markov chain with transition kernel $P_\theta$. Let $\Theta$ be the compact parameter set of Assumption~\ref{cass:class}(i)--(iii), with $\nu\in[8+\delta,\bar\nu]$, and let $q=4$, so that $\sup_\Theta\E u^{2q}<\infty$ and $\sup_\Theta\E(\beta+\alpha u^2)^q\le1-\delta$.

\begin{lemma}[Uniform geometric ergodicity and $\beta$-mixing]\label{lem:unifmix}
There are $V(z)=1+\kappa\|Y\|^{2q}+\sigma^{2q}$ with $\kappa>0$, an integer $J$, constants $\lambda<1$, $b<\infty$, $R>2b/(1-\lambda)$, an integer $k$, $\epsilon>0$ and a probability measure $Q$, none depending on $\theta$, such that for every $\theta\in\Theta$:
\begin{enumerate}
\item[(a)] $P_\theta^JV\le\lambda V+b$;
\item[(b)] $P_\theta^k(z,\cdot)\ge\epsilon\,Q(\cdot)$ for every $z$ with $V(z)\le R$.
\end{enumerate}
Consequently there are $K<\infty$ and $\gamma<1$, functions of $(J,\lambda,b,R,k,\epsilon)$ only, with $\sup_{|f|\le V}|P^n_\theta f(z)-\pi_\theta f|\le KV(z)\gamma^n$ for every $\theta$, $z$ and $n$, and the stationary chain under every $\theta\in\Theta$ is $\beta$-mixing with $\beta_\theta(n)\le K(1+b/(1-\lambda))\gamma^n$. Any fixed-length function of $(Z_t,u_t)$, in particular the block that determines $X_t$ in the proof of Theorem~\ref{cthm:feasible}, inherits these coefficients after a shift by the block length.
\end{lemma}

\begin{proof}
\emph{Drift.} The companion matrices $A_\theta$ form a compact set with spectral radius at most $1-\delta$, so there are $J$ and $r<1$ with $\sup_\Theta\|A_\theta^J\|\le r^J$: for each $\theta$ some power has norm below $r^{J_\theta}$ with $1-\delta<r<1$, this persists on a neighbourhood, and a finite subcover with a common multiple of the $J_\theta$ gives $J$. Write $\sigma_0^2$ for the last coordinate of $z$. By Minkowski's inequality in $L^q$ and the contraction in Assumption~\ref{cass:class}(i), $\|\sigma^2_s\|_{L^q}\le(1-\delta)^{s/q}\sigma_0^2+\bar\omega/(1-(1-\delta)^{1/q})$ given $Z_0=z$. Then $Y_J=A^J_\theta Y_0+\sum_{i<J}A_\theta^ie_1(c+\varepsilon_{J-i})$, and for any $\eta>0$,
\[
\E_z\|Y_J\|^{2q}\le(1+\eta)^{2q-1}r^{2qJ}\|Y_0\|^{2q}+C_\eta(1+\sigma_0^{2q}),\qquad \E_z\sigma_{J+1}^{2q}\le(1+\eta)^{q-1}(1-\delta)^{J+1}\sigma_0^{2q}+C_\eta,
\]
with $C_\eta$ depending on $\Theta$ only through $\sup|c|$, $\sup\|A_\theta^i\|$, $\bar\omega$, $\delta$ and $\sup\E u^{2q}$. Choose $\eta$ with $(1+\eta)^{2q-1}r^{2qJ}<1$ and $(1+\eta)^{q-1}(1-\delta)^{J+1}<1$, then $\kappa$ with $\kappa C_\eta+(1+\eta)^{q-1}(1-\delta)^{J+1}<1$. This gives (a) with $\lambda=\max\{(1+\eta)^{2q-1}r^{2qJ},\kappa C_\eta+(1+\eta)^{q-1}(1-\delta)^{J+1}\}$ and $b=(1+\kappa)C_\eta+1$.

\emph{Minorisation.} Fix $k\ge23$. Given $Z_0=z$, $Z_k$ is a $C^1$ function $\Phi_\theta(z,u_1,\dots,u_k)$, jointly continuous in $(\theta,z,u)$. The last $23$ shocks map onto the $23$ coordinates of $Z_k$: the $22$ levels depend on $u_{k-21},\dots,u_k$ triangularly, with Jacobian $\prod\sigma_s$, as in the proof of Lemma~\ref{lem:invmomvol}(i), and $\sigma_{k+1}^2$ depends in addition on $u_{k-22}$ through $\sigma_{k-21}^2$. The $23\times23$ Jacobian of $(u_{k-22},\dots,u_k)\mapsto Z_k$ is nonsingular at every point with $u_{k-21}=\dots=u_k=0$ and $u_{k-22}\ne0$. At such a point $\varepsilon_j=0$ for $j\ge k-21$, so $\sigma_{k+1}^2=\omega\sum_{i<22}\beta^i+\beta^{22}\sigma_{k-21}^2$ has zero derivative in $u_{k-21},\dots,u_k$, while $\partial\sigma_{k+1}^2/\partial u_{k-22}=2\alpha\beta^{22}\sigma_{k-22}^2u_{k-22}$. The Jacobian is then block triangular, and its determinant is $2\alpha\beta^{22}\sigma_{k-22}^2u_{k-22}\prod_{s=k-21}^k\sigma_s$, which is nonzero because $\alpha,\beta\ge\delta$ in the class; at $\alpha=0$ the variance is deterministic, which is why Assumption~\ref{cass:class}(i) bounds $\alpha$ away from zero. So for any $\theta^*\in\Theta$ the Jacobian is nonsingular at some point $(\theta^*,z^*,u^*)$, and the inverse function theorem and the positive continuous Student density give a ball $B$, a neighbourhood $N$ of $(\theta^*,z^*)$ and $\epsilon_0>0$ such that the $k$-step law has density at least $\epsilon_0$ on $B$ for $(\theta,z)\in N$. The set $\{V\le R\}$ is compact; from every point in it and for every $\theta$, a bounded sequence of shocks steers the chain into a neighbourhood of $z^*$ in a fixed number of steps, with probability bounded below by continuity and compactness. Concatenating the two steps gives (b) with $Q$ uniform on $B$. This is the open-set irreducibility argument for T-chains \citep[Chapter~6]{meyn2009markov}, made uniform by compactness of $\Theta\times\{V\le R\}$.

\emph{Rates and mixing.} \citet[Theorem~1.1]{baxendale2005renewal} has three hypotheses for the $J$-skeleton: minorisation (A1) and drift (A2), which are (b) and (a), and strong aperiodicity (A3), that the minorising measure charge the small set. Taking $R$ large enough that $B\subset\{V\le R\}$, which is possible because $V$ is continuous and $B$ bounded, the minorising measure $Q$, uniform on $B$, gives the small set mass one, so (A3) holds with constant $\epsilon$. His conclusion bounds the $V$-norm convergence rate by $\rho$ and $M$ that depend only on the constants of (A1)--(A3); $P_\theta V\le\lambda' V+b'$ with constants depending only on those of (a) transfers the bound from the skeleton to the chain. For a stationary Markov chain, $\beta_\theta(n)=\E_{\pi_\theta}\|P^n_\theta(Z_0,\cdot)-\pi_\theta\|_{\mathrm{TV}}\le K\gamma^n\,\pi_\theta V$, and $\pi_\theta V\le1+b/(1-\lambda)$ by (a). \qed
\end{proof}

With features that follow their own stable autoregressions driven by shocks independent of $u$, as in the other-estimator and implied-variance designs, the joint state is a product chain whose feature block is a linear autoregression with a positive density, and the same argument applies to the product with $V$ augmented by the features' $2q$-th moments.

\subsection{The expanding pilot}\label{capp:pilot}

\begin{lemma}[Influences of the pilot's volatility step]\label{clem:influence}
Write $\theta_g=(\omega,\alpha,\beta^{\mathrm g})$, $D_i=\partial\log\sigma_i^2(\theta_g)/\partial\theta_g$ and $s_\nu(u)=\partial_\nu\log p_\nu(u)$ for the standardised Student-$t_\nu$ density $p_\nu$. Under Assumption~\ref{cass:class},
\begin{enumerate}
\item[(a)] the Gaussian quasi-maximum-likelihood estimator of $\theta_g$ on the pilot residuals has influence $\zeta^{\mathrm g}_i=(\E D_iD_i')^{-1}D_i(u_i^2-1)$, a martingale difference with $\E\|\zeta^{\mathrm g}_i\|^4<\infty$;
\item[(b)] the Student-$t$ maximum-likelihood estimator of $\nu$ on the standardised pilot residuals has influence $\zeta^\nu_i=I_\nu^{-1}\{s_\nu(u_i)-\tfrac12\E[\partial_us_\nu(u_i)\,u_i]\,\E[D_i]'\zeta^{\mathrm g}_i\}$, $I_\nu=\E s_\nu(u_i)^2$, a martingale difference whose first part has moments of every order and whose second part has the moments of $\zeta^{\mathrm g}_i$.
\end{enumerate}
\end{lemma}

\begin{proof}
(a) The first-order condition of the Gaussian quasi-likelihood is $\sum_i(1-\varepsilon_i^2/\sigma_i^2)D_i=0$; its derivative at $\theta_g$ has expectation $\E D_iD_i'$, which is nonsingular by (U3) below, and the expansion is that of \citet{francq2004maximum}. $D_i$ is $\F_{i-1}$-measurable, so $\E[\zeta^{\mathrm g}_i\mid\F_{i-1}]=0$, and $\E\|\zeta^{\mathrm g}_i\|^4\le\E(u_i^2-1)^4\,\E\|(\E DD')^{-1}D_i\|^4$, which is finite because $\E u^8<\infty$ for $\nu\ge8+\delta$ and $D_i$ has moments of every order on a compact set inside the parameter space, by the envelope bound in (U2) below. (b) Two-step estimation: the score is $s_\nu(u_i(\theta_g))$ with $u_i=\varepsilon_i/\sigma_i(\theta_g)$, and its derivative in $\theta_g$ is $-\frac12\partial_us_\nu(u_i)\,u_i\,D_i$, whose expectation is $-\frac12\E[\partial_us_\nu(u_i)u_i]\,\E D_i$ because $u_i$ is independent of the $\F_{i-1}$-measurable $D_i$. Expanding the averaged score at $(\hat\theta_g,\hat\nu)$ around $(\theta_g,\nu)$, with $\E\partial_\nu s_\nu=-I_\nu$, gives the stated influence. The score $s_\nu(u)=\frac12[\psi((\nu+1)/2)-\psi(\nu/2)]-\frac1{2(\nu-2)}-\frac12\log(1+u^2/(\nu-2))+\frac{(\nu+1)u^2}{2(\nu-2)^2(1+u^2/(\nu-2))}$ is bounded by $C(1+\log(1+u^2))$, so it has moments of every order. Both steps use the benchmark's residuals, so their scores also depend on the benchmark coefficients. The derivative of either score in those coefficients is a sum of terms each of which is odd in one shock and even in all the others, because the residuals enter the variance recursion only through their squares and $s_\nu$ is even; its expectation is therefore zero for the symmetric Student shocks, and estimating the benchmark adds nothing to the influences in (a) and (b).
\end{proof}

\begin{lemma}[Uniform expansion of the expanding pilot]\label{lem:unifpilot}
Under Assumptions~\ref{cass:class} and~\ref{cass:reg}, let $\hat\theta_R$ be the pilot estimator on dates $1,\dots,R$: least squares for the benchmark and the responses, the Gaussian QMLE of $(\omega,\alpha,\beta^{\mathrm g})$ on the benchmark residuals, and the Student-$t$ maximum-likelihood estimator of $\nu$ on the standardised residuals. There are $C<\infty$ and $R_0$, depending only on $\delta$, the compact set of Assumption~\ref{cass:class}(iii) and the constants of the two assumptions, such that for all $R\ge R_0$ and $Q\in\mathcal Q$,
\begin{enumerate}
\item[(a)] $Q(\|\hat\theta_R-\theta_Q\|>\delta/2)\le CR^{-1-\eta/2}$ for some $\eta\in(0,\delta/4)$;
\item[(b)] $\hat\theta_R-\theta_Q=R^{-1}\sum_{s\le R}\zeta_s+e_R$ with $\zeta_s$ the influences of Section~\ref{csec:pilot}, whose volatility components are those of Lemma~\ref{clem:influence}, and, for origins with pilot lengths $R_t\in[R,(1+\pi)R]$, $\max_tR_t\|e_{R_t}\|$ and $\max_tR_t\|\hat\theta_{R_t}-\theta_Q\|^2$ are bounded in probability uniformly over $\mathcal Q$;
\item[(c)] $\sup_Q\E_Q\sup_{\|\theta-\theta_Q\|\le\delta/2}\|\nabla\zeta_s(\theta)\|^2+\sup_Q\E_Q\|\zeta_s\|^{2+\eta}<\infty$.
\end{enumerate}
\end{lemma}

The lemma needs three properties of the pilot criterion that hold uniformly over the class. The criterion is identified with a margin. The criterion and its derivatives concentrate at rate $R^{-1/2}$ in $L^{2+\eta}$. Its Hessian is bounded away from singularity near the truth. With these, (a)--(c) follow from a standard expansion on a high-probability event, and the maximal statements in (b) from Doob's inequality on the $O(1)$ dyadic blocks that cover $[R,(1+\pi)R]$. Only $2+\eta$ moments of the influences are used. The proof of Theorem~\ref{cthm:feasible} in Section~\ref{capp:proofs} uses parts (b) and (c).

\begin{proof}[Proof of Lemma~\ref{lem:unifpilot}]
The estimator is block-triangular: least squares for the benchmark, then the QMLE on its residuals, then $\nu$ by Student-$t$ maximum likelihood on the standardised residuals, with the response regressions alongside the benchmark. I give the argument for the QMLE block, which is the only one that is not explicit; the least-squares blocks follow from the same concentration bounds. Their population second-moment matrices have smallest eigenvalue at least $\delta$ for the responses, by Assumption~\ref{cass:class}(iv), and bounded away from zero uniformly over the compact set for the benchmark, being continuous and positive there; by (U2) applied to the sample second-moment matrix, its smallest eigenvalue is at least half that bound with probability $1-CR^{-1-\eta/2}$, and on that event the least-squares estimators have the linear expansion with a remainder bounded as in (b). The $\nu$ block is a scalar M-estimator whose score $s_\nu(u)$ is bounded by $C(1+\log(1+u^2))$, so every moment is available; its Fisher information is continuous and positive on $[8+\delta,\bar\nu]$, hence bounded below there, which is where $\bar\nu<\infty$ enters, and the two-step correction of Lemma~\ref{clem:influence}(b) has the moments of the GARCH influence.

Write $\ell_s(\vartheta)=\tfrac12\{\log h_s(\vartheta)+\epsilon_s^2/h_s(\vartheta)\}$ for $\vartheta=(\omega,\alpha,\beta^{\mathrm g})$, with $h_s$ the filtered variance started at a fixed value, $L_R(\vartheta)=R^{-1}\sum_{s\le R}\ell_s(\vartheta)$ and $L_Q(\vartheta)=\E_Q\ell_s^\ast(\vartheta)$ for the stationary version $\ell^\ast_s$.

(U1) Identification margin. For each $Q$, $L_Q$ has a unique minimum at $\vartheta_Q$ \citep[Theorem 2.1, whose conditions are implied by $\alpha\ge\delta$, $\beta^{\mathrm g}\le1-\delta$ and a non-degenerate $u^2$]{francq2004maximum}. The map $(\vartheta,\vartheta_Q,\nu_Q)\mapsto L_Q(\vartheta)$ is continuous on the compact set $\Theta\times\Theta$, because $L_Q$ depends on $Q$ only through $\vartheta_Q$ and the law of $u$, which is indexed by $\nu_Q\in[8+\delta,\bar\nu]$. Hence $\eta(\epsilon)=\inf_Q\inf_{\|\vartheta-\vartheta_Q\|\ge\epsilon}\{L_Q(\vartheta)-L_Q(\vartheta_Q)\}>0$ for every $\epsilon>0$.

(U2) Concentration. Uniformly over $Q$, $\E_Q\sup_{\vartheta\in\Theta}|L_R(\vartheta)-L_Q(\vartheta)|^{2+\eta}\le CR^{-1-\eta/2}$, and the same holds for the first two derivatives of $L_R$ on $\{\|\vartheta-\vartheta_Q\|\le\delta/2\}$. Three facts give this. The initial value is forgotten geometrically: $\sup_\Theta|h_s-h^\ast_s|\le C(1-\delta)^s(1+h_0+h^\ast_0)$, so it contributes $O(R^{-1})$. The envelopes have moments: $\sup_\Theta\ell^\ast_s\le C(1+\epsilon_s^2)$, and $\sup_\Theta\|\nabla^j\log h^\ast_s\|$ has moments of every order for $j\le3$, because $\partial_\alpha h^\ast_s/h^\ast_s=\sum_k\beta^{k-1}\epsilon_{s-k}^2/h^\ast_s\le\alpha^{-1}\sum_k\min\{1,\beta^{(k-1)}\alpha\epsilon_{s-k}^2/\omega\}^{\iota}$ for any $\iota\in(0,1]$ \citep[proof of Theorem 2.2]{francq2004maximum}, and $\alpha\ge\delta$, $\omega\ge\delta$ make the constant uniform. Finally, the Rosenthal inequality for $\beta$-mixing arrays with the uniform coefficients of Lemma~\ref{lem:unifmix}, applied on a finite grid of $\Theta$ and combined with the Lipschitz envelope, gives the bound; the summands need $\E|u_s|^{4+2\eta}<\infty$, which $\nu\ge8+\delta$ gives.

(U3) Curvature. $H_Q=\nabla^2L_Q(\vartheta_Q)=\tfrac12\E_Q[D_sD_s']$ with $D_s=\nabla\log h^\ast_s(\vartheta_Q)$, and $\inf_Q\lambda_{\min}(H_Q)\ge c(\delta)>0$. Positivity law by law is shown in the proof of \citet[Theorem~2.2]{francq2004maximum}, from their identifiability condition (A4); it fails as $\alpha\to0$ because $\partial_{\beta}h^\ast_s\to\omega/(1-\beta)^2$ is then constant and collinear with $\partial_\omega h^\ast_s$. On the compact set with $\alpha\ge\delta$ the minimum eigenvalue is continuous in $(\vartheta_Q,\nu_Q)$ and positive, hence bounded below.

(a) On $\{\sup_\Theta|L_R-L_Q|<\eta(\delta/2)/2\}$ the minimiser lies within $\delta/2$ of $\vartheta_Q$. The complement has probability at most $C\,\eta(\delta/2)^{-2-\eta}R^{-1-\eta/2}$ by (U2) and Markov's inequality. Summed over the $n$ origins this is $O(\pi R^{-\eta/2})\to0$, so the event holds at every origin at once with probability tending to one.

(b) On the event $A_R$ of (a) intersected with $\{\|\nabla^2L_R-H_Q\|\le c/2$ on the $\delta/2$-ball$\}$, whose complement also has probability $O(R^{-1-\eta/2})$ by (U2) and (U3), the first-order condition and a mean-value expansion give $\hat\vartheta_R-\vartheta_Q=-H_Q^{-1}\nabla L_R(\vartheta_Q)+e_R$ with $\|e_R\|\le C(\|\nabla L_R(\vartheta_Q)\|^2+\|\nabla L_R(\vartheta_Q)\|\,\|\nabla^2L_R(\vartheta_Q)-H_Q\|)$. Here $-H_Q^{-1}\nabla\ell_s(\vartheta_Q)=(\E D_sD_s')^{-1}D_s(u_s^2-1)$ is the influence of Lemma~\ref{clem:influence}, up to the initial-value term. On the intersection of these events over all origins, $R_t\|e_{R_t}\|\le C(R_t\|\nabla L_{R_t}\|^2+R_t^{1/2}\|\nabla L_{R_t}\|\cdot R_t^{1/2}\|\nabla^2L_{R_t}-H_Q\|)$, and on the dyadic blocks Doob's inequality for the martingale $\sum_s\nabla\ell_s(\vartheta_Q)$ gives $\max_tR_t\|\nabla L_{R_t}(\vartheta_Q)\|^2=O_p(1)$, while the maximal inequality of \citet[Theorem~3.1(b)]{rio2017asymptotic}, $\E\max_{k\le N}S_k^2\le16\sum_{k\le N}\int_0^1[\alpha^{-1}(u)\wedge N]Q_k^2(u)\,du$, which is $O(N)$ for a geometrically strong-mixing, mean-zero sequence with $2+\eta$ moments, gives $\max_tR_t\|\nabla^2L_{R_t}(\vartheta_Q)-H_Q\|^2=O_p(1)$ for $\nabla^2\ell_s(\vartheta_Q)-H_Q$, with bounds that depend on $Q$ only through the uniform second moments of $\nabla\ell_s$ and $\nabla^2\ell_s$ and the mixing constants. Hence $\max_tR_t\|e_{R_t}\|=O_p(1)$ uniformly over $\mathcal Q$.

(c) $\zeta_s$ and $\nabla\zeta_s$ are products of $(u_s^2-1)$, $u_s^2$ or the bounded Student score with the envelopes in (U2) and with $H_Q^{-1}$, which is bounded by (U3); Hölder's inequality and $\E|u|^{4+2\eta}<\infty$ give $\sup_Q\E_Q\|\zeta_s\|^{2+\eta}<\infty$ and the second-moment bound on $\nabla\zeta_s$.
\end{proof}

\subsection{Towards sufficiency of eight moments}\label{app:sharp}

Proposition~\ref{prop:eight} shows that $\nu>8$ is necessary for $\E|d^\tau_t|^{2+\delta}<\infty$. This subsection reduces the converse to a bound on how $d^\tau$ moves when one shock is replaced, and it supplies the two ingredients of that bound that do not depend on the form of the weights: the response of the volatility path to one shock (Lemma~\ref{lem:oneshock}) and the inverse moments of the Gram matrix given one shock (Lemma~\ref{lem:invmomvol}(iii)).

Fix an origin and write $W$ for the information at the start of the window, so that $d^\tau=F(W,u_1,\dots,u_{T+1})$ with $u_1,\dots,u_{T+1}$ i.i.d.\ and independent of $W$; $u_{T+1}$ is the forecast-date shock. For each $s$ let $\tilde u_s$ be an independent copy of $u_s$, independent of everything else, and let $F^{(s)}$ be $F$ with $u_s$ replaced by $\tilde u_s$.

\begin{lemma}[Reduction to one shock at a time]\label{lem:reduction}
Let $D=F(W,u_1,\dots,u_N)$ with $\E|D|^p<\infty$ for some $p\ge2$. Then
\[
\big\|D-\E[D\mid W]\big\|_p\le(p-1)\Big(\sum_{s=1}^N\big\|D-D^{(s)}\big\|_p^2\Big)^{1/2}.
\]
If, for each $s$, $|D-D^{(s)}|\le(1+|u_s|+|\tilde u_s|)^{k_s}H_s$ with $\sup_{x,x'}\E[H_s^p\mid u_s=x,\tilde u_s=x']\le C_H$, then
\[
\big\|D-\E[D\mid W]\big\|_p^2\le(p-1)^2C_H^{2/p}\sum_{s=1}^N\big(\E(1+|u_s|+|\tilde u_s|)^{k_sp}\big)^{2/p},
\]
which is finite when $\E|u_s|^{k_sp}<\infty$ for every $s$.
\end{lemma}

\begin{proof}
Let $\mathcal G_s=\sigma(W,u_1,\dots,u_s)$ and $\Delta_s=\E[D\mid\mathcal G_s]-\E[D\mid\mathcal G_{s-1}]$, so that $D-\E[D\mid W]=\sum_s\Delta_s$. Given $\mathcal G_s$, $(\tilde u_s,u_{s+1},\dots,u_N)$ is independent of $\mathcal G_s$ and has the law of $(u_s,\dots,u_N)$, so $\E[D^{(s)}\mid\mathcal G_s]=\E[D\mid\mathcal G_{s-1}]$ and $\Delta_s=\E[D-D^{(s)}\mid\mathcal G_s]$. By Burkholder's inequality with the constant of \citet{burkholder1988sharp}, Minkowski's inequality in $L^{p/2}$ and conditional Jensen,
\[
\Big\|\sum_s\Delta_s\Big\|_p\le(p-1)\Big\|\Big(\sum_s\Delta_s^2\Big)^{1/2}\Big\|_p\le(p-1)\Big(\sum_s\|\Delta_s\|_p^2\Big)^{1/2}\le(p-1)\Big(\sum_s\|D-D^{(s)}\|_p^2\Big)^{1/2}.
\]
For the second claim, condition on $(u_s,\tilde u_s)$: $\E|D-D^{(s)}|^p\le C_H\E(1+|u_s|+|\tilde u_s|)^{k_sp}$.
\end{proof}

At the true parameters $\E[d^\tau\mid W]=0$ by Theorem~\ref{cthm:centring}, so the lemma bounds $\|d^\tau\|_p$ itself. For the Student-$t_\nu$ shocks of Assumption~\ref{cass:class}, $\E|u|^{k_sp}<\infty$ if and only if $k_sp<\nu$. Hence $\sup_Q\E_Q|d^\tau|^{2+\delta''}<\infty$ for some $\delta''>0$ follows from $\nu\ge8+\delta$ once every date has an envelope of degree $k_s\le4$ whose cofactor $H_s$ has conditional moments of order $2+\delta''$, $\delta''<\delta/4$, bounded uniformly in the values of the two shocks and over $\mathcal Q$. The degree is the growth exponent in a single shock measured numerically in Table~\ref{tab:growth}: $2$ at early and middle dates, $4$ at the last five dates before $T$ and, with a feature outside the benchmark's span, at $T$. The lemma also shows what the bound must not use. An envelope of the product form $G\prod_s(1+|u_s|)^{k_s}$ needs a cofactor $G$ with moments of every order, and the levels at the other dates have only the moments of the shocks; Lemma~\ref{lem:reduction} asks only for conditional moments of $H_s$ of order $2+\delta''$, and these may involve the other levels.

The cofactor has to be controlled uniformly in the value $x$ of the replaced shock. Two things move with $x$: the volatility at later dates and the Gram matrix of the window. The first is elementary.

\begin{lemma}[One shock and the volatility path]\label{lem:oneshock}
Let $\sigma_k^2$ follow the recursion of Lemma~\ref{lem:feedback}, and write $\sigma_k(x)$ for its value when $u_s=x$ and the other shocks are held fixed. For $k\le s$, $\sigma_k(x)$ does not depend on $x$. For $k>s$,
\[
1\le\frac{\sigma_k(x)}{\sigma_k(0)}\le\Big(1+\frac\alpha\beta x^2\Big)^{1/2},
\]
and $\sigma_k(x)$ is nondecreasing in $x^2$.
\end{lemma}

\begin{proof}
$\sigma_{s+1}^2(x)=\omega+(\alpha x^2+\beta)\sigma_s^2$, so $\sigma_{s+1}^2(x)/\sigma_{s+1}^2(0)=1+\alpha x^2\sigma_s^2/(\omega+\beta\sigma_s^2)\le1+\alpha x^2/\beta$. For $k>s+1$, $\sigma_k^2=\omega+A_k\sigma_{k-1}^2$ with $A_k$ free of $u_s$, and for $a\ge b>0$, $(\omega+A_ka)/(\omega+A_kb)\le a/b$, so the ratio does not increase with $k$. Monotonicity in $x^2$ holds at $k=s+1$ and is preserved by the recursion.
\end{proof}

The bound is sharper than integrating the derivative bound of Lemma~\ref{lem:feedback} and needs nothing about the path. A level $\varepsilon_k$, $k\ne s$, therefore has degree at most one in $u_s$, as does $\varepsilon_s=\sigma_sx$. It gives the conditional upper moments in Lemma~\ref{lem:invmomvol}(iii), and with it the inverse moments of the Gram matrix given one shock. Those are bounded uniformly in $x$ for the last $22$ dates of the window, where the degree reaches $4$, and grow at most like $(1+|x|)^{1.17}$ at earlier dates, where the degree is $2$.

What is missing for a reduction of Assumption~\ref{cass:reg}(ii) to the class is a bound on the weights $a$, $q$ and the Jacobians $J_a$, $J_q$, $J^u_a$, $J^u_q$ when one shock is replaced. For dates up to $T-22$ the degree should be at most $2$, and the tools are the leverage identities and resolvent bounds of \citet{fallahgoul2026noise} together with Lemmas~\ref{lem:oneshock} and~\ref{lem:invmomvol}(iii). For the last $22$ dates and date $T+1$ the degree should be at most $4$, and the tool is an extension of the algebra of Proposition~\ref{prop:eight} to every term of the statistic. With both bounds, Lemma~\ref{lem:reduction} would deliver Assumption~\ref{cass:reg}(ii) from $\nu\ge8+\delta$, matching the degrees of Table~\ref{tab:growth}. I leave the two bounds open, and Assumption~\ref{cass:reg}(ii) remains a condition on the score.

\section{The weights and their Jacobians}\label{sup:jac}

The notation is that of Section~\ref{csec:setting}. Write $w=\Psi^{-1}s$ and $b=Xw/T$, so that $a=Mb$, and $\dv f=\tr J_f$ for the divergence of a weight vector.

Under Assumption~\ref{cass:design}(ii), a filtered column of the benchmark $c=\sum_lf_ly_{\cdot-l}$ responds to the window innovations through the strictly lower-triangular Toeplitz matrix $\Phi_c$ with entries $(\Phi_c)_{tr}=g_c[t-r]$, where
\[
g_c[j]=\sum_{l=1}^{j}f_l\,\psi_{j-l}\quad(j\ge1),\qquad g_c[0]=0.
\]
Its forecast-row entry responds through the vector $\phi_c\in\mathbb R^T$ with $\phi_c[r]=g_c[T+1-r]$. For $\F_0$-measurable columns, $\Phi_c=0$ and $\phi_c=0$. Write
\[
\mathcal R=I_T-MX\Psi^{-1}X'/T,\qquad \gamma=K'b,\qquad \beta^h=(H'H)^{-1}h,\qquad \Phi_w=\textstyle\sum_pw_p\Phi_p,
\]
with the sum over the features that respond to the window's innovations; let $A$ be the $T\times P$ matrix with columns $\Phi_p'a$, $\Phi_s$ the $T\times P$ matrix with columns $\phi_p$, and $K_c$ the $c$-th column of $K$.

\begin{lemma}[Jacobians]\label{lem:jac}
Let the benchmark satisfy Assumption~\ref{cass:design}(ii), and let every feature column be $\F_0$-measurable or respond to the window's innovations through a strictly lower-triangular Toeplitz matrix $\Phi_p$ and its forecast-row entry through a vector $\phi_p$. Then
\begin{align*}
J_a&=\mathcal R\sum_{c}\big(-\gamma_c\,M\Phi_c-K_c\,a'\Phi_c\big)+\frac1T\Big(\mathcal RM\Phi_w-MX\Psi^{-1}A'+MX\Psi^{-1}\Phi_s'\Big),\\
J_q&=\sum_c\big(\beta^h_c\,M\Phi_c-K_c\,q'\Phi_c+K_c\,\phi_c'\big),
\end{align*}
where the sums over $c$ run over the filtered columns of $H$. In particular $D_a:=\dv a$ and $D_q:=\dv q$ depend only on the data and on $(\psi_j)$. Their cost is $O\big(T^2(k_{\mathrm f}+P_{\mathrm f})(k+P)\big)$, with $k_{\mathrm f}$ and $P_{\mathrm f}$ the numbers of filtered columns.
\end{lemma}

In practice the features are standardised with the window's mean and standard deviation, and those are nonlinear functions of $E$. Let $\bar x$ and $S_X=\mathrm{diag}(\mathrm{sd}_p)$ be the window mean and standard deviation (divisor $T$) of the raw columns of $X$, and $X_c=X-\mathbf 1\bar x'$.

\begin{lemma}[Window-standardised features]\label{lem:std}
Let the ridge be fitted on $M\tilde X$ with $\tilde X=X_cS_X^{-1}$, and let the forecast-row features be $\tilde s=S_X^{-1}(s-\bar x)$. Because $H$ contains an intercept, the weights are
\[
a=MX\,\Psi_S^{-1}(s-\bar x)/T,\qquad \Psi_S=X'MX/T+zS_X^2,
\]
a generalised ridge in the raw features. Lemma~\ref{lem:jac} holds with $\Psi$ replaced by $\Psi_S$, with $w=\Psi_S^{-1}(s-\bar x)$, and with one added term in $J_a$,
\[
-\frac1T\,MX\Psi_S^{-1}\big(U_{\bar x}+z\,V_{\mathrm{sd}}\,\mathrm{diag}(w)\big)',
\]
where $U_{\bar x}$ and $V_{\mathrm{sd}}$ are $T\times P$ with columns $\Phi_p'\mathbf 1/T$ (the response of $\bar x_p$) and $2\Phi_p'X_{c,p}/T$ (the response of $\mathrm{sd}_p^2$).
\end{lemma}

\subsection{Features that respond to the target}\label{sec:response}

Assumption~\ref{cass:design}(iii) gives each feature the representation $x_{p,t}=\sum_{j\ge0}r_{p,j}\varepsilon_{t-j}+\xi_{p,t}$, with $\xi$ independent of the target's innovations. The special cases are exogenous features ($r_p=0$); a linear filter $f$ of the target's past ($r_p=f*\psi$); a predictor correlated with the target's innovation, $x_t=\phi x_{t-1}+\lambda\varepsilon_t+v_t$, with $r_{p,j}=\lambda\phi^j$; a feedback predictor, $x_t=\phi x_{t-1}+\gamma y_{t-1}+v_t$, with $r_p=(1-\phi L)^{-1}\gamma L\,\psi(L)$; and another measure of the same day's variance, $x_t=y_t+e_t$ with measurement error independent of $(\varepsilon_t)$, with $r_p=\psi$. The next lemma gives Gaussian conditions under which the representation holds; under GARCH innovations it is an assumption on the features' dynamics.

\begin{lemma}[When the representation holds]\label{lem:resp}
Let $(y_t,x_t')'$ be a stationary, purely nondeterministic Gaussian process whose Wold representation in its one-step prediction innovations has absolutely summable coefficients, and suppose that $x$ does not Granger-cause $y$. Then Assumption~\ref{cass:design}(iii) holds, with $\varepsilon_t$ the target's Wold innovation and $r_p$ the response of $x_p$ to the component of its innovation spanned by $\varepsilon_t$.
\end{lemma}

Absence of Granger causality implies the sharp null, so the lemma describes the null distribution that the test needs; the converse need not hold.

\begin{corollary}[Endogenous, feedback and same-day features]\label{cor:resp}
Let Assumption~\ref{cass:design} hold. Let every feature enter the window and the forecast row with lag $\ell\ge1$, and let $\F_0$ contain $\xi$. Then a feature used at row $t$ with lag $\ell$ responds to the window's innovations through the strictly lower-triangular Toeplitz matrix with symbol $g_p[j]=r_{p,j-\ell}$ for $j\ge\ell$ and zero otherwise, and its forecast-row entry through $\phi_p[r]=g_p[T+1-r]$, so Lemmas~\ref{lem:jac} and~\ref{lem:std} give the Jacobians in closed form, and Theorem~\ref{cthm:centring} holds with $\F_0$ enlarged by $\xi$.
\end{corollary}

The lag restriction is essential. A feature entering at lag zero would respond to the forecast-row innovation $\varepsilon_{T+1}$, which would then no longer drop out of the encompassing statistic. In a forecasting comparison the restriction is natural, since the features available at the origin are dated at or before it.

The responses are estimable. If $x_{p,t}-\phi_px_{p,t-1}$ depends on the target only through $\pi_p(L)y_t$ plus independent noise, then $r_p=(1-\phi_pL)^{-1}\pi_p(L)\psi(L)$. A least-squares projection of $x_{p,t}$ on
\[
\big(1,\ x_{p,t-1},\ y_t,\ y_{t-1},\ \bar y_{t-5:t-1},\ \bar y_{t-22:t-1}\big)
\]
estimates $\phi_p$ and a HAR-shaped $\pi_p$. The projection is exact when $x_t-\phi x_{t-1}$ equals a HAR-shaped filter of $y$ plus white noise, which holds for the feedback design, for the same-day design with AR(1) measurement error after quasi-differencing, and for the correlated-innovation design when the benchmark is the HAR or nested in it. This is Assumption~\ref{cass:class}(iv). The responses are estimated on the pilot sample, with the other nuisance parameters, so that they are measurable with respect to the information before the window; their estimation error enters the score as in Theorem~\ref{cthm:feasible}.

\subsection{Proof of Lemma~\ref{lem:jac}}

All quantities are differentiable where $H$ has full rank. Perturb $E$ in direction $e_r$, so that $dH_{\cdot c}=\Phi_ce_r$, $dX_{\cdot p}=\Phi_pe_r$, $dh_c=\phi_c[r]$ and $ds_p=\phi_p[r]$. From $M=I-H(H'H)^{-1}H'$,
\[
dM=-M\,dH\,K'-K\,dH'M,\qquad dK=M\,dH\,(H'H)^{-1}-K\,dH'K.
\]
Since $\Psi w=s$ and $\Psi=X'MX/T+zI$, $dw=\Psi^{-1}(ds-d\Psi\,w)$ with $d\Psi\,w=(dX'a+X'M\,dX\,w/T+X'dM\,b)$. Differentiating $a=MXw/T$,
\[
da=dM\,b+M\,dX\,w/T+MX\,dw/T
=\mathcal R\,dM\,b+\mathcal RM\,dX\,w/T-MX\Psi^{-1}dX'a/T+MX\Psi^{-1}ds/T,
\]
and $dM\,b=-M\,dH\,\gamma-K\,dH'a$. Reading off the coefficient of $e_r$ gives column $r$ of $J_a$. For $q=Kh$, $dq=dK\,h+K\,dh=M\,dH\,\beta^h-K\,dH'q+K\,dh$, which gives $J_q$. For the cost, $\tr(\mathcal RM\Phi)=-\tr(H'\Phi K)-\tr(\Psi^{-1}X'M\Phi MX)/T$ because $\tr\Phi=0$, so every trace needed is a product of a Toeplitz matrix with a $T\times k$ or $T\times P$ matrix. \qed

\subsection{Proof of Lemma~\ref{lem:std}}

Because $\mathbf 1\in\mathrm{col}(H)$, $M\tilde X=MXS_X^{-1}$. Hence $a=MXS_X^{-1}(S_X^{-1}X'MXS_X^{-1}/T+zI)^{-1}S_X^{-1}(s-\bar x)/T$, which is the display. Differentiating, $d\Psi_S\,w$ gains $z\,d(S_X^2)w=z\,\mathrm{diag}(w)\,d(\mathrm{sd}^2)$, and the right-hand side gains $-d\bar x$. Then $d\bar x_p=\mathbf 1'dX_{\cdot p}/T$ and $d\,\mathrm{sd}_p^2=2X_{c,p}'dX_{\cdot p}/T$. The rest is the proof of Lemma~\ref{lem:jac}. \qed

\subsection{Proof of Lemma~\ref{lem:resp} and Corollary~\ref{cor:resp}}

Because $x$ does not Granger-cause $y$, the target's innovation $\varepsilon_t$ is also its innovation in the joint system, and $y$ is a causal filter of $(\varepsilon_t)$ alone. Write the feature innovations as $u_t=\Lambda\varepsilon_t+v_t$, with $\Lambda\varepsilon_t$ their projection on $\varepsilon_t$. The pair $(\varepsilon_t,v_t)$ is jointly Gaussian, serially uncorrelated and contemporaneously uncorrelated, so the two sequences are independent at all leads and lags. The features are causal filters of $(\varepsilon,u)$, hence of $(\varepsilon,v)$. Collect the $\varepsilon$ part into $\sum_jr_{p,j}\varepsilon_{t-j}$ and the $v$ part into $\xi_{p,t}$.

For the corollary, condition on $\F_0\vee\sigma(\xi)$. A feature at row $t$ and lag $\ell\ge1$ is then an $\F_0$-measurable term plus $\sum_{j\ge\ell}r_{p,j-\ell}\varepsilon_{t-j}$, so it responds to $E$ through the strictly lower-triangular Toeplitz matrix with symbol $g_p$, and its forecast-row entry through $\phi_p[r]=g_p[T+1-r]$, exactly as a filtered column does in Lemma~\ref{lem:jac}. The forecast-row features do not depend on $\varepsilon_{T+1}$ because $\ell\ge1$, and $\varepsilon_{T+1}$ is independent of $(E,\F_0,\xi)$. The proof of Theorem~\ref{cthm:centring} then applies verbatim. \qed

\section{Statistics with a fixed variance path}\label{sup:nonunif}

Theorem~\ref{cthm:centring} corrects for the feedback $\Gamma$ of the volatility recursion. A statistic that uses a variance path fixed given $\F_0$, such as $\dCC$ of~\eqref{ceq:dNC} or $\dSS$ of~\eqref{ceq:dS2} with $\sigma^2$ replaced by $\sigma_t^2$, omits it. This section shows that the omission costs uniform validity.

\begin{proposition}[Statistics with a fixed variance path are not uniformly valid]\label{prop:nonunif}
Let $d_t$ be the feasible version of $\dCC$ or $\dSS$ with a variance path that does not respond to the window's shocks, let $\mathrm b_Q=\E_Qd_t$ at the true parameters, and let Assumptions~\ref{cass:class} and~\ref{cass:reg} hold with $d_t-\mathrm b_Q$ in place of $d^E_t$. Then for every $Q$ with $\mathrm b_Q>0$ the one-sided test of Theorem~\ref{cthm:feasible} applied to $d_t$ rejects with probability tending to one, and for every $Q$ with $\mathrm b_Q<0$ it rejects with probability tending to zero. In particular its asymptotic size over any class that contains a law with $\mathrm b_Q>0$ is one.
\end{proposition}

\begin{proof}
The expansion in the proof of Theorem~\ref{cthm:feasible} applies to $d_t-\mathrm b_Q$. Its leading term is no longer a sum of martingale differences, because $d_t-\mathrm b_Q$ need not have mean zero given the information before the window, but its summands are functions of the geometrically mixing process of Lemma~\ref{lem:unifmix} with mean zero and $2+\delta/5$ moments, so the central limit theorem for mixing arrays gives $n^{-1/2}\sum_t(\hat d_t-\mathrm b_Q)=O_p(1)$, and the Bartlett estimator converges to the positive long-run variance of the assumption, $V_Q$. Hence $\sqrt n\,\bar d_n/\hat V^{1/2}=\sqrt n\,\mathrm b_Q/V_Q^{1/2}+O_p(1)$, which diverges to $+\infty$ or $-\infty$ with the sign of $\mathrm b_Q$.
\end{proof}

The content is in the premise, and the next result shows that it holds. Part (a) says where the bias of a fixed variance path comes from; part (b) computes it in the smallest design in which the weights depend on the window.

\begin{proposition}[The bias of a fixed variance path]\label{prop:archbias}
\begin{enumerate}
\item[(a)] Let $F$ be a function of finitely many innovations $\varepsilon_{t_0},\dots,\varepsilon_{T+1}$ whose derivatives up to order four grow at most polynomially. Let the innovations follow a stationary GARCH(1,1) with Gaussian shocks, unconditional variance $\bar\sigma^2$ held fixed and $\beta\in[0,1)$, and let $\mathrm b(\alpha)=\E_\alpha F$. Then $\mathrm b$ is differentiable at $\alpha=0$, and
\[
\mathrm b'(0)=\frac{\bar\sigma^4}{2}\sum_t\sum_{k\ge1}\beta^{k-1}\,\E_0\Big[\frac{\partial^4F}{\partial\varepsilon_{t-k}^2\,\partial\varepsilon_t^2}\Big],
\]
where $\E_0$ is the expectation under i.i.d.\ $N(0,\bar\sigma^2)$ innovations. In particular $\mathrm b'(0)=0$ when $F$ is a polynomial of degree at most three in the innovations, as $\dCC$ is when the weights are fixed given $\F_0$.
\item[(b)] Let the benchmark be the intercept and the enlargement a ridge with penalty $z>0$ on the target's first lag, without standardisation. At the sharp null $y_t=\mu+\varepsilon_t$, let $\varepsilon_t=\sigma_tu_t$ follow a stationary GARCH(1,1) with i.i.d.\ symmetric shocks and $\E\varepsilon_t^6<\infty$. Let $\bar\sigma^2=\E\varepsilon_t^2$ and $\gamma_k=\Cov(\varepsilon_t^2,\varepsilon_{t+k}^2)$, and let $\dSS$ and $\dCC$ use $\sigma^2=\bar\sigma^2$. Then
\begin{align*}
\E\,\dSS&=-\frac{2}{zT^2}\Big[\gamma_1-\frac2T\sum_{k=1}^{T-1}\gamma_k\Big]+O(z^{-2}),\\
\E\,\dCC&=\frac{2}{zT^2}\Big[\frac{(T-2)\bar\sigma^4}{T}-\gamma_1+\frac2T\sum_{k=1}^{T-1}\gamma_k\Big]+O(z^{-2}),
\end{align*}
with $\gamma_k=\gamma_1(\alpha+\beta)^{k-1}$ and $\gamma_1>0$ when $\alpha>0$.
\end{enumerate}
\end{proposition}

Part (a) shows that a fixed variance path loses centring through the curvature of the statistic in adjacent innovations: through how strongly the weights bend in one shock and the next. A shock raises the variance of the shocks that follow it, and a statistic that is quadratic in the innovations, as the fixed-weight $\dCC$ is, cannot detect this. With fixed weights this is the exactness of the fixed-weight credit under GARCH shown in \citet{fallahgoul2026noise}. Once the weights depend on the window, the curvature is not zero.

Part (b) is exact in $\alpha$ and $\beta$ at leading order in $1/z$, and it holds for Student shocks. Without volatility clustering, $\gamma_k=0$: $\dSS$ is centred to this order, and $\dCC$ is biased upward by the term of Proposition~\ref{cprop:bias}. Clustering adds the same negative term to both. With $\gamma_k=\gamma_1(\alpha+\beta)^{k-1}$ the bracket for $\dSS$ is $\gamma_1[1-2(1-(\alpha+\beta)^{T-1})/(T(1-\alpha-\beta))]$, which is positive, and the bias of $\dSS$ negative, whenever $T(1-\alpha-\beta)>2$. Any class that contains such a law therefore contains laws with $\mathrm b_Q\ne0$ for both statistics, and Proposition~\ref{prop:nonunif} applies to it. In fixed-window comparisons over long samples, exact centring is therefore not a refinement: it is what separates a test with uniform size from one whose size tends to one.

\subsection{Proof of Proposition~\ref{prop:archbias}}
(a) Write $h_t(\alpha)=\bar\sigma^2(1-\alpha-\beta)+\alpha\varepsilon_{t-1}^2+\beta h_{t-1}$ and $\varepsilon_t(\alpha)=h_t(\alpha)^{1/2}u_t$, with $(u_t)$ i.i.d.\ standard normal. For $\alpha\le\alpha_1$, with $\alpha_1$ small enough that $\E(\beta+\alpha_1u_t^2)^p<1$ for the order $p$ that the growth of $F$ requires, the stationary solution has these moments uniformly in $\alpha$. It is differentiable in $\alpha$, by its series representation, with $\sup_{\alpha\le\alpha_1}\E|\partial_\alpha\varepsilon_t(\alpha)|^p<\infty$. At $\alpha=0$, $h_t\equiv\bar\sigma^2$, and differentiating the recursion gives $\dot h_t=\bar\sigma^2(u_{t-1}^2-1)+\beta\dot h_{t-1}$, so
\[
\dot\varepsilon_t=\frac{u_t\dot h_t}{2\bar\sigma}=\frac{\bar\sigma}{2}\,u_t\sum_{k\ge1}\beta^{k-1}(u_{t-k}^2-1).
\]
The mean value theorem, the polynomial growth of $\nabla F$ and these moment bounds justify differentiation under the expectation, so $\mathrm b'(0)=\sum_t\E_0[\partial_tF\,\dot\varepsilon_t]$, with $\partial_t=\partial/\partial\varepsilon_t$ evaluated at $\varepsilon=\bar\sigma u$. Fix $t$ and $j=t-k\ne t$. Gaussian integration by parts in $u_t$, $\E[u_tG]=\E[\partial_{u_t}G]$, with $\partial_{u_t}=\bar\sigma\partial_t$ and $u_j$ free of $u_t$, gives $\E_0[\partial_tF\,u_t(u_j^2-1)]=\bar\sigma\E_0[\partial_t^2F\,(u_j^2-1)]$. The Gaussian identity $\E[(u_j^2-1)H]=\E[\partial_{u_j}^2H]$ then gives $\bar\sigma^3\E_0[\partial_j^2\partial_t^2F]$. Multiplying by $\bar\sigma\beta^{k-1}/2$ and summing gives the formula. If $F$ is a polynomial of degree at most three, its fourth derivatives vanish.

(b) With an intercept-only benchmark, $q=\mathbf 1/T$ is fixed, so $J_q=0$, $D_q=0$ and $e_1=\varepsilon_{T+1}-\bar\varepsilon$, where $\bar\varepsilon$ is the window mean. With one feature, $\Psi=z+v$ with $v=X'MX/T$, and $a=a_1/(z+v)$ with $a_1=MXs/T$. Since $\mathbf 1'a=0$, $a'Y=a'E$. Write
\[
\dSS=2e_1V_a-V_a^2+\bar\sigma^2\|a\|^2+\bar\sigma^4\tr(J_a^2),\qquad V_a=a'E-\bar\sigma^2\tr J_a,
\]
and $P=2e_1V_{a_1}$, with $V_{a_1}=a_1'E-\bar\sigma^2\tr J_{a_1}$. Because $a-a_1/z=-a_1v/\{z(z+v)\}$ and $v\ge0$, every term of $\dSS-P/z$ is bounded by $z^{-2}$ times a polynomial of degree at most six in $(\mu,\varepsilon_0,\dots,\varepsilon_{T+1})$, and so has expectation $O(z^{-2})$ when $\E\varepsilon_t^6<\infty$. The same holds for $\dCC-P'/z$ with $P'=2e_1a_1'E$.

It remains to compute $\E P$ and $\E P'$. With $x_t=\mu+\varepsilon_{t-1}$ and $s=\mu+\varepsilon_T$, $a_1'E=sT^{-1}\sum_{t=1}^T(\varepsilon_{t-1}-\bar\varepsilon_-)\varepsilon_t$, where $\bar\varepsilon_-$ is the mean of $\varepsilon_0,\dots,\varepsilon_{T-1}$, and $\tr J_{a_1}=T^{-1}\{-s(T-1)/T+\varepsilon_{T-1}-\bar\varepsilon_-\}$. Flipping the sign of a single shock $u_j$ leaves every $h_t$ unchanged, since $h_t$ depends on past shocks only through their squares, and changes the sign of $\varepsilon_j$ only. Symmetry of the shocks therefore makes the expectation of every monomial vanish in which some innovation appears an odd number of times. The monomials of $P$ that survive are of two kinds.
\begin{itemize}
\item Products $\varepsilon_i^2$, whose expectation is $\bar\sigma^2$ whatever the dynamics.
\item Products $\varepsilon_j^2\varepsilon_T^2$ with $1\le j\le T-1$, whose expectation is $\bar\sigma^4+\gamma_{T-j}$. Their coefficients are $4/T^3$ for every such $j$, plus $-2/T^2$ for $j=T-1$, and $P$ has no other monomial of the form $\varepsilon_j^2\varepsilon_k^2$ or $\varepsilon_j^4$.
\end{itemize}
Hence $\E P=\E^{\mathrm{iid}}P+(4/T^3)\sum_{k=1}^{T-1}\gamma_k-(2/T^2)\gamma_1$, where $\E^{\mathrm{iid}}$ is the expectation under independent Gaussian innovations with variance $\bar\sigma^2$. Under that law $\E\,\dSS=0$ exactly (Theorem~\ref{cthm:centring} with $\tau\equiv1$), so $\E^{\mathrm{iid}}P=-z\,O(z^{-2})$ for every $z$. Since $P$ does not depend on $z$, $\E^{\mathrm{iid}}P=0$. This gives the first display. For $\dCC$, $P'=P+2\bar\sigma^2e_1\tr J_{a_1}$. The added term is quadratic, and its expectation, $2\bar\sigma^4(T-2)/T^3$, is the same under every law considered. This gives the second display.

For the autocovariances, $\varepsilon_{t+k}^2-h_{t+k}=h_{t+k}(u_{t+k}^2-1)$ is uncorrelated with every function of the shocks up to date $t+k-1$. With $h_{t+k}=\omega+(\alpha+\beta)h_{t+k-1}+\alpha(\varepsilon_{t+k-1}^2-h_{t+k-1})$ this gives $\gamma_k=\Cov(\varepsilon_t^2,h_{t+k})=(\alpha+\beta)\gamma_{k-1}$ for $k\ge2$, and $\gamma_1=\alpha\Var(\varepsilon_t^2)+\beta\Var(h_t)$, which is positive when $\alpha>0$. \qed

The coefficients of $P$ were checked symbolically for $T=3,4,5,7$. Both displays were checked by Monte Carlo at $T=5$ with common random numbers. For the exact $\dSS$, with $4\times10^6$ draws per cell and $z=320$: $z\,\E\,\dSS=-0.0097$ (s.e.\ $0.0002$) at $(\alpha,\beta)=(0.1,0)$, against $-0.0092$ from the formula, and $-0.0027$ (s.e.\ $0.0003$) at $(0.1,0.5)$, against $-0.0023$. For the leading term, with $10^7$ draws per cell, the Monte Carlo value of $\E P/\alpha$ against the formula is $-0.0245$ ($0.0023$) against $-0.0234$ at $(0.1,0.5)$, $-0.0363$ ($0.0016$) against $-0.0354$ at $(0.03,0.5)$, $0.1003$ ($0.0057$) against $0.0990$ at $(0.1,0.8)$, and $0.0404$ ($0.0025$) against $0.0411$ at $(0.03,0.8)$. The last two cells have $T(1-\alpha-\beta)<2$, and the sign is positive, as the formula says.

\section{Away from the sharp null}\label{sup:composite}

Away from the sharp null, let the window satisfy $Y=H\beta+\mu+E$ and the forecast row $y_{T+1}=h'\beta+f+\varepsilon_{T+1}$, where $\mu\in\mathbb R^T$ and $f$ are the incremental conditional means. In this section they are $\F_0$-measurable (an exogenous signal), and the target still responds to its innovations through $\psi$. Define the benchmark's systematic error and the enlargement's systematic increment,
\[
F=f-q'\mu,\qquad A_\mu=a'\mu,
\]
and the noise-netted accuracy gain $\muS=\E[2FA_\mu-A_\mu^2]$. This is the population counterpart of the estimand of \citet{fallahgoul2026noise}, evaluated at the realised weights: the reduction in squared error from adding the enlargement's systematic increment to the benchmark, before estimation noise. Both $F$ and $A_\mu$ now depend on $E$ through $q$ and $a$; with fixed weights they are fixed given the design.

\begin{proposition}[What the corrected statistic estimates]\label{prop:composite}
Let Assumption~\ref{cass:design}(ii)--(iv) hold with the signal above, with $E\mid\F_0\sim N(0,\sigma^2I_T)$ and $\varepsilon_{T+1}$ independent of $(E,\F_0)$, and let $F$, $A_\mu$ and their gradients be square-integrable given $\F_0$. Then, with $v=J_qa+J_aq+J_aa$,
\[
\E[\dSS\mid\F_0]=\muS-2\sigma^2\,\E\big[v'\mu\mid\F_0\big].
\]
\end{proposition}

At the sharp null $\mu=0$ and the proposition is Theorem~\ref{cthm:centring}. With fixed weights the Jacobians vanish and $\E\dSS$ is the companion paper's estimand. In between, the corrected statistic estimates $\muS$ less an interaction between the systematic parts and the noise. The term $(J_qa)'\mu$ has conditional mean $-\sigma^{-2}\Cov(F,V_a\mid\F_0)$: the benchmark's lagged targets absorb part of the signal, and how much they absorb moves with the enlargement's noise. The benchmark and the enlargement compete for the same signal, and the window's noise decides how they share it. Its sign depends on the design, and Proposition~\ref{prop:counter} shows that it can make the test reject at a negative accuracy gain.

One feasibility caveat is specific to this section. Under a signal the fitted benchmark is misspecified, so its impulse response is not consistent for $\psi$, and the Jacobians built from it are those of the wrong response. This does not affect the sharp-null statements, where the benchmark is correctly specified.

\begin{proposition}[Rejection at a negative accuracy gain]\label{prop:counter}
Let $(U_t)$ and $(\varepsilon_t)$ be independent i.i.d.\ $N(0,1)$ sequences, $s_t=U_{t-1}-U_{t-T-1}$ and $y_t=\lambda s_t+\varepsilon_t$, with the $U$ path in the conditioning information. At each origin let the benchmark be the rolling mean of the $T$ training outcomes and the enlargement a ridge with penalty $z$ on the single feature $y_{t-T}$, centred and scaled by the window's mean and standard deviation as in Lemma~\ref{lem:std}. Use the oracle $\sigma^2=1$ and the true responses. Put $\varrho=\lambda^2$ and $\gamma=1/(1+z)$. Then, as $\lambda\to0$,
\[
\muS=-\frac{2\gamma^2(T+1)}{T(T-3)}\lambda^2+O(\lambda^4),\qquad \E\dSS_t=\frac{2\gamma}{T}\Big(1-\frac{\gamma(T+3)}{T-3}\Big)\lambda^2+O(\lambda^4),
\]
so the target is negative and the score mean positive for small $\lambda$ whenever $z>6/(T-3)$. At $T=10$ and $z=2$ the expressions are exact for every $\lambda$:
\[
\muS=\frac{\varrho\,(888\varrho^3+860\varrho^2+189\varrho-11)}{315(1+2\varrho)^3},\qquad \E\dSS_t=\frac{\varrho\,(888\varrho^3+924\varrho^2+259\varrho+8)}{315(1+2\varrho)^3},
\]
and $\muS<0<\E\dSS_t$ for $0<\lambda<0.2178$. The score is stationary and $(3T+1)$-dependent, $\E|\dSS_t|^p<\infty$ for $p<(T-1)/2$, and its long-run variance is at least $8\gamma^2/\{T^2(1+2\lambda^2)^2\}$. Hence at each such $\lambda$ the one-sided test studentised by any consistent fixed-$T$ variance estimator rejects with probability tending to one as $n\to\infty$, although $\muS<0$. The same holds for the encompassing statistic, without the condition on $z$: for every $T>3$, $z>0$ and $\lambda\neq0$,
\[
\E d^E_t=\frac{2\gamma\lambda^2\{1+(T+4)\lambda^2\}}{T(1+2\lambda^2)}>0,
\]
the long-run variance of $d^E_t$ has the same lower bound, and $\E|d^E_t|^p<\infty$ for $p<(T-1)/2$. Since $\muS<0$ for all small $\lambda$ whatever the penalty, the one-sided test on $d^E$ also rejects with probability tending to one at a negative accuracy gain.
\end{proposition}

The design is deliberately simple: one feature, a rolling-mean benchmark, and the standardisation used in practice. The signal $s_t$ is a difference of two exogenous shocks $T$ periods apart, so that the lag-$T$ feature carries a little of it, with the wrong sign for the forecast it is asked to make. The enlargement's systematic increment is then harmful on average, $\muS<0$, but the interaction term $-2\sigma^2\E[v'\mu]$ is positive and larger. I verified the two exact expressions by simulating the rolling score itself, not the formulas, with twenty replications of $400{,}000$ origins at each of $\varrho=4$, $1$, $0.25$ and $0.1$; all simulated means are within $1.3$ standard errors of the formulas.

The failure is real but slow. Inside the strict null the score mean is a small multiple of its long-run standard deviation $\omega$: $\E\dSS_t/\omega=1.1\times10^{-3}$ at $\lambda=0.1$ and $6.3\times10^{-3}$ at $\lambda=0.2$, measured on $2\times10^6$ origins. A one-sided 5 percent test reaches 95 percent rejection only after about $8.4\times10^6$ and $2.7\times10^5$ origins respectively (Table~\ref{tab:counter}), against about $6{,}600$ origins in the application. The proposition rules out an unrestricted composite-null claim; it does not show that such a failure is likely at realistic sample sizes. 

\begin{table}[ht]\centering\small
\caption{The counterexample of Proposition~\ref{prop:counter} at $T=10$, $z=2$. Closed forms and simulated means ($\times10^4$; twenty batches of $400{,}000$ origins, standard errors in parentheses), the standardised mean $\E\dSS_t/\omega$ ($\times10^3$; $\omega$ from $2\times10^6$ origins), and the number of origins at which a one-sided 5\% test rejects with probability 0.95.}\label{tab:counter}
\begin{tabular}{lcccccc}\toprule
$\lambda$ & $\muS$ & simulated & $\E\dSS_t$ & simulated & $\E\dSS_t/\omega$ & origins for 95\%\\\midrule
0.10 & $-2.70$ & $-2.75\,(0.02)$ & $3.20$ & $3.56\,(1.01)$ & 1.1 & 8.4$\times10^{6}$\\
0.15 & $-3.94$ & $-3.87\,(0.04)$ & $8.95$ & $9.12\,(0.77)$ & 3.0 & 1.2$\times10^{6}$\\
0.20 & $-2.02$ & $-1.95\,(0.09)$ & $20.06$ & $19.64\,(1.30)$ & 6.3 & 2.7$\times10^{5}$\\
\bottomrule
\end{tabular}
\end{table}

Throughout, expectations are conditional on $\F_0$ unless stated otherwise, $V_f=E'f-\sigma^2\dv f$ for a weight vector $f$.

\subsection{Proof of Proposition~\ref{prop:composite}}

Now $y_{T+1}-\hat y_1^{\mathrm S}=F+\varepsilon_{T+1}-V_q$ and $\hat y_2^{\mathrm S}-\hat y_1^{\mathrm S}=A_\mu +V_a$. Write $\dS$ for $\dSS$ without its trace terms; expanding it as in the proof of Theorem~\ref{cthm:centring},
\[
\E\dS=\E[2FA_\mu -A_\mu ^2]+2\E[FV_a]-2\E[A_\mu V_q]-2\E[A_\mu V_a]-2\E[V_qV_a]-\E[V_a^2]+\sigma^2\E\|a\|^2.
\]
For a scalar $c(E)$, Lemma~\ref{clem:stein} with $\tau\equiv1$ and constant variance, applied to $c\,a$ gives $\E[c\,V_a]=\sigma^2\E[a'\nabla c]$, and the same holds with $q$. Here $\nabla F=-J_q'\mu$ and $\nabla A_\mu =J_a'\mu$, since $\mu$ and $f$ are fixed given $\F_0$. So the three cross terms sum to $-2\sigma^2\E[\mu'(J_qa+J_aq+J_aa)]$. The last three terms are those of Theorem~\ref{cthm:centring}, and the trace terms of $\dSS$ remove their second-order part. \qed

\subsection{Proof of Proposition~\ref{prop:counter}}

Fix an origin and relabel its window $1,\dots,T$. The training outcomes are $Y=(y_1,\dots,y_T)'$, the raw training features are $X=(y_{1-T},\dots,y_0)'$, and the raw forecast feature is $y_1$. Let $\Pi=I-\mathbf 1\mathbf 1'/T$, $S=X'\Pi X$, $c=\gamma \Pi X/S$ and $\varpi=y_1-\bar X$. Standardised by the window's mean and standard deviation $\sqrt{S/T}$, the feature has training second moment one after demeaning, so with the rolling-mean benchmark ($M=P$) the ridge gives exactly
\[
q=\mathbf 1/T,\qquad a=c\,\varpi,\qquad J_q=0,\qquad J_a=c\,e_1'.
\]
Here $X$ is a function of pre-window innovations only and is held fixed, and $a$ depends on the window innovations only through $y_1=\lambda s_1+\varepsilon_1$.

Let $u=(s_1,\dots,s_T)'$, $v=(s_{1-T},\dots,s_0)'$ and $f=s_{T+1}$. These centred Gaussian vectors satisfy $\Cov(u)=\Cov(v)=2I$, $\Cov(u,v)=-I$, $\Cov(f,u)=-e_1'$ and $\Cov(f,v)=0$, since $s_t$ and $s_{t'}$ share a $U$ term only when $|t-t'|=T$. With $\varrho=\lambda^2$ and $\kappa=1+2\varrho$, $X=\lambda v+\eta$ with $\eta$ the pre-window innovations, so $X\sim N(0,\kappa I)$ and $S/\kappa\sim\chi^2_{T-1}$. Spherical symmetry of $\Pi X$ in the centred subspace and $\E[(\chi^2_{T-1})^{-1}]=1/(T-3)$ give
\[
\E\|c\|^2=\frac{\gamma^2}{\kappa(T-3)},\qquad \E c_1^2=\frac{\gamma^2}{T\kappa(T-3)},\qquad \E[X_1c_1]=\frac{\gamma}{T}.
\]
The signal is $\mu=\lambda u$, and the systematic quantities are $F=\lambda(f-\bar u)$ and $A_\mu =\lambda(u'c)\varpi$. Put $b_\varrho=(2+3\varrho)/\kappa$ and $L=u'c$. Conditional on $X$,
\begin{gather*}
\E[L\mid X]=-\lambda\gamma/\kappa,\qquad \E[\varpi\mid X]=-\varrho X_1/\kappa-\bar X,\qquad \E[f-\bar u\mid X]=\lambda\bar X/\kappa,\\
\Var(L\mid X)=b_\varrho\|c\|^2,\quad \Var(\varpi\mid X)=1+\varrho b_\varrho,\quad \Cov(L,\varpi\mid X)=\lambda b_\varrho c_1,\\
\Cov(f-\bar u,L\mid X)=-c_1,\qquad \Cov(f-\bar u,\varpi\mid X)=-\lambda(1+b_\varrho/T).
\end{gather*}
Since $c$ is a function of $\Pi X$, which is independent of $\bar X$, and $\sum_ic_i=0$, the averages over $X$ needed below are $\E[c_1\bar X]=0$, $\E[X_1\bar X]=\E[\bar X^2]=\kappa/T$, $\E[X_1c_1]=\gamma/T$ and $\E c_1^2=\gamma^2/\{T\kappa(T-3)\}$.

\emph{The cross moment.} $\E[FA_\mu ]=\varrho\,\E[(f-\bar u)L\varpi]$. For jointly Gaussian variables given $X$, $\E[ABC\mid X]=m_Am_Bm_C+m_A\Cov(B,C)+m_B\Cov(A,C)+m_C\Cov(A,B)$, with $m$ the conditional means. With $A=f-\bar u$, $B=L$, $C=\varpi$ and the moments above, the four terms average to $(\varrho\gamma/\kappa^2)(\varrho+\kappa)/T$, $0$, $(\varrho\gamma/\kappa)(1+b_\varrho/T)$ and $\varrho\gamma/(T\kappa)$. Their sum is $\varrho\gamma\{1+4/T\}/\kappa$, because $(\varrho+\kappa)/\kappa+b_\varrho+1=4$. Hence
\[
\E[FA_\mu ]=\frac{\gamma\varrho^2(T+4)}{T\kappa}.
\]
\emph{The square.} $\E[A_\mu ^2]=\varrho\,\E[L^2\varpi^2]$. Given $X$, Isserlis' formula gives
\[
\E[L^2\varpi^2\mid X]=(m_L^2+b_\varrho\|c\|^2)(m_\varpi^2+1+\varrho b_\varrho)+2\varrho b_\varrho^2c_1^2+4m_Lm_\varpi\lambda b_\varrho c_1,
\]
with $m_L=-\lambda\gamma/\kappa$ constant and $m_\varpi=-(\varrho/\kappa)(\Pi X)_1-(1+\varrho/\kappa)\bar X$. Since $\sum_i(\Pi X)_i^2/S=1$, symmetry gives $\E[(\Pi X)_1^2]=\kappa(1-1/T)$ and $\E[(\Pi X)_1^2/S]=1/T$; with $\E[\bar X^2]=\kappa/T$, $\E[1/S]=1/\{\kappa(T-3)\}$ and independence of $\bar X$ and $\Pi X$,
\begin{gather*}
\E m_\varpi^2=\frac{\varrho^2}{\kappa^2}\,\kappa\Big(1-\frac1T\Big)+\Big(1+\frac\varrho\kappa\Big)^2\frac\kappa T,\qquad
\E[\|c\|^2m_\varpi^2]=\gamma^2\Big\{\frac{\varrho^2}{\kappa^2T}+\Big(1+\frac\varrho\kappa\Big)^2\frac{1}{T(T-3)}\Big\},\\
\E[c_1m_\varpi]=-\frac{\varrho\gamma}{T\kappa}.
\end{gather*}
Substituting and simplifying gives
\[
\E[A_\mu ^2]=\frac{\gamma^2\varrho\,N_T(\varrho)}{T(T-3)\kappa^3},\qquad N_T(\varrho)=4(T-1)(T+6)\varrho^3+(4T^2+22T+12)\varrho^2+(T+4)(T+5)\varrho+2(T+1),
\]
for every $T>3$ (the simplification was checked symbolically). A direct simulation of $F$ and $A_\mu $ at one origin ($T=10$, $z=2$, $4\times10^7$ draws) agrees with both moments to within $1.3$ standard errors at $\varrho=1$ and $\varrho=0.25$.

\emph{The interaction.} With $J_a=ce_1'$ and $q=\mathbf 1/T$, $(J_aq)'\mu=\lambda L/T$ and $(J_aa)'\mu=a_1\,c'\mu=\lambda c_1\varpi L$. The first has mean $\lambda\E[L]/T=-\varrho\gamma/(T\kappa)$. For the second, $\E[L\varpi c_1\mid X]=c_1\{m_Lm_\varpi+\Cov(L,\varpi\mid X)\}$, whose average is $(\lambda\gamma/\kappa)(\varrho/\kappa)(\gamma/T)+\lambda b_\varrho\gamma^2/\{T\kappa(T-3)\}$. Collecting terms,
\[
I_\lambda:=\E[(J_aq+J_aa)'\mu]=\frac{\varrho}{T\kappa}\Big(-\gamma+\frac{\gamma^2(2+T\varrho)}{\kappa(T-3)}\Big),
\]
using $\varrho(T-3)+2+3\varrho=2+T\varrho$. Proposition~\ref{prop:composite} gives $\E\dSS_t=\muS-2I_\lambda$ with $\muS=2\E[FA_\mu ]-\E[A_\mu ^2]$. At $T=10$, $z=2$ ($\gamma=1/3$) these reproduce the two exact expressions of the proposition (checked symbolically), and the simulated interaction agrees with $I_\lambda$ to within one standard error. The leading terms give the small-$\lambda$ expansions in the proposition, whose coefficients at $T=10$, $z=2$ are $-11/315$ and $8/315$, matching the linear terms of the exact expressions; the root of $888\varrho^3+860\varrho^2+189\varrho-11$ is $\varrho=0.04745$, $\lambda=0.2178$.

\emph{The encompassing statistic.} By~\eqref{ceq:drift}, with $\sigma^2=1$ and $J_q=0$, $\E d^E_t=2\E[FA_\mu ]-2\E[(J_aq)'\mu]=2\E[FA_\mu ]+2\varrho\gamma/(T\kappa)$, and the cross moment above gives the expression in the proposition. It holds for every $T>3$, and its leading term $2\gamma\lambda^2/T$ is positive whatever $z$, while the leading term of $\muS$ is negative whatever $z$. A direct simulation of $d^E_t$ at one origin ($T=10$, $z=2$, $2\times10^6$ draws) agrees with the expression to within $0.6$ standard errors at $\varrho=1$, $0.25$ and $0.04$; at $\varrho=0.04$ the accuracy gain is $-0.0002$ and the mean of $d^E_t$ is $0.0038$.

\emph{Moments.} The score is quadratic in the corrected increment, and its conditional $L^p$ norm given $X$ is bounded by $C_p(1+S+S^{-1})(1+\bar X^2)$. $\bar X$ is Gaussian and independent of $S$, and $S/\kappa\sim\chi^2_{T-1}$ has a finite negative $p$-th moment exactly when $p<(T-1)/2$; at $T=10$ this allows $p=4+\delta$ for $0<\delta<1/2$. The score at origin $t$ uses outcomes from dates $t-2T$ to $t$, each of whose signals uses $U$ at lags $1$ and $T+1$, so the score sequence is stationary and $(3T+1)$-dependent.

\emph{Long-run variance.} Let $M_t=\varepsilon_t\varepsilon_{t-2T}(\varepsilon_{t-T}^2-1)$. These variables are mutually orthogonal with $\E M_t^2=2$. Integrating the two occurrences of the forecast innovation and the quadratic window innovation gives
\[
\E[\dSS_tM_t]=4\E[\varepsilon_{t-2T}c_1]=\frac{4\gamma}{T(1+2\lambda^2)},
\]
using $\E[\eta\mid X]=X/\kappa$ and $\E[X_1c_1]=\gamma/T$. Every score at another origin omits at least one of the two endpoint innovations of $M_t$, so $\E[\dSS_rM_t]=0$ for $r\ne t$. Projecting the sample sum on the $M_t$ gives
\[
\Var\Big(n^{-1/2}\sum_{t=1}^n\dSS_t\Big)\ge\frac{1}{2}\Big(\frac{4\gamma}{T(1+2\lambda^2)}\Big)^2=\frac{8\gamma^2}{T^2(1+2\lambda^2)^2}>0.
\]
The noise penalty $N_t=d^E_t-\dSS_t$ is a function of the window and pre-window innovations and does not contain the forecast innovation, on which $M_t$ is linear with mean zero, so $\E[d^E_tM_t]=\E[\dSS_tM_t]$, and $d^E_r$ uses the same dates as $\dSS_r$; the bound therefore holds for $d^E$ as well. The moment bound carries over because $N_t$ is a quadratic in the same corrected increment. Positivity of the long-run variance and the moment bound give a central limit theorem for the $(3T+1)$-dependent score, a consistent fixed-$T$ variance estimator has a positive finite limit, and since $\E\dSS_t>0$, $\sqrt n\,\bar d^{\mathrm{S2}}_n/\hat\omega\to+\infty$ in probability. \qed

\section{A block bootstrap-\texorpdfstring{$t$}{t}}\label{sec:boot}

The normal test of Algorithm~\ref{calg:test} is close to its nominal size in the calibrated designs. Where the average of $d^E$ is skewed, resampling blocks of the calendar-time series $w_i$ reproduces the joint behaviour of the mean and its studentiser, at the price of a stronger moment condition.

\begin{proposition}[Block bootstrap-$t$]\label{cprop:boot}
Let $\bar B_j$, $j=1,\dots,L-\ell+1$, be the means of the overlapping blocks of length $\ell\ge T$ of $w_1,\dots,w_L$, $\bar B$ their mean, and $t_n=\sqrt n\,\bar d_n/(\hat V^\ell)^{1/2}$ with $\hat V^\ell=(L/n)\,\ell\,(L-\ell+1)^{-1}\sum_j(\bar B_j-\bar B)^2$. Draw $k=\lfloor L/\ell\rfloor$ block means with replacement, with mean $\bar B^\ast$, and let $t_n^\ast=k\ell(\bar B^\ast-\bar B)/\{\sqrt n\,(\ell^2n^{-1}\sum_{i\le k}(\bar B^\ast_i-\bar B^\ast)^2)^{1/2}\}$. Let Assumptions~\ref{cass:class} and~\ref{cass:reg} hold, and let $Q\in\mathcal Q$ satisfy $\E_Q|d^E_t|^{6+\delta}<\infty$. If $\ell_n\to\infty$ and $\ell_n=o(n^{1/2})$, then $\sup_x|\Pr^\ast(t^\ast_n\le x)-\Phi(x)|\to0$ in probability and $t_n\Rightarrow N(0,1)$, so the test that rejects when $t_n$ exceeds the $1-\varsigma$ quantile of $t^\ast_n$ has asymptotic size $\varsigma$.
\end{proposition}

The calendar-time series is a triangular array, because the weights $\sqrt n\,\varpi_i$ of the pilot terms depend on $n$, and its summands are not identically distributed. The moving-block bootstrap of the mean is consistent for such arrays under the conditions of \citet[Theorem~2.2]{goncalves2002bootstrap}, whose moment condition asks for more than six moments of the summands; that is the source of the condition $\E_Q|d^E_t|^{6+\delta}<\infty$. The GARCH influences have moments of every order below $\nu/2$ and the Student score has all moments, so the binding term is the score itself. The condition is stronger than the class guarantees: by Lemma~\ref{lem:momE} it needs $\nu>24+4\delta$ when a forecast-row feature loads on the last shock, far more than the calibrated $\nu\approx9.4$ provides. This is one reason for estimating $\nu$ by maximum likelihood: the influence of a kurtosis estimator is a multiple of $u^4$ and has moments only below $\nu/4$. For stationary observations the same studentisation makes the block bootstrap-$t$ second-order correct \citep{gotze1996second}, which is why it can be expected to correct skewness; the calendar-time series is not stationary, and I do not claim the refinement for it. In finite samples the binding requirement is $\ell\ge T$, so that a block holds every covariance of a differential with its own window.

\subsection{Proof of Proposition~\ref{cprop:boot}}

Fix $Q\in\mathcal Q$ and let $w^0_i$ be the calendar-time series at the true parameters and with $d_t$ not demeaned, as in the proof of Theorem~\ref{cthm:feasible}, so that $n^{-1/2}\sum_iw^0_i$ is the leading term of that proof. Its summands have mean zero at the sharp null, so the homogeneity condition on the means in \citet{goncalves2002bootstrap} holds trivially. They have $6+\delta$ moments by the proposition's condition and the moments of the influences, and the weights $\sqrt n\,\varpi_i$ are bounded uniformly in $i$ and $n$. The score $d^E_t$ is a function of finitely many dates of the geometrically $\beta$-mixing process of Lemma~\ref{lem:unifmix}, whose state contains the conditional variance. The GARCH influences involve $\partial\log\sigma_s^2/\partial\theta$, which satisfies a linear recursion with coefficient $\beta^{\mathrm g}\le1-\delta$ and so depends on the past of that process with geometrically decaying weight; with the moment bounds of the influences this makes them $L_{2+\delta}$-near-epoch dependent with geometric coefficients. The array is therefore near-epoch dependent of every size on a mixing sequence of every size. The variance of the normalised sum converges to $V_Q$, which is positive by Assumption~\ref{cass:reg}(iii). Theorem~2.2 of \citet{goncalves2002bootstrap} therefore gives $\sup_x|\Pr^\ast(t^{\ast,0}_n\le x)-\Pr(t^0_n\le x)|\to0$ in probability for $\ell_n\to\infty$, $\ell_n=o(n^{1/2})$, with $t^0_n$ and $t^{\ast,0}_n$ the statistics computed from $w^0$. By Theorem~\ref{cthm:feasible} and the consistency of the block-variance estimator, which is a Bartlett estimator with bandwidth $\ell$, $t_n^0\Rightarrow N(0,1)$. Replacing $w^0$ by $\hat w$ changes every block mean by at most $\ell^{-1}\sum_{i\in\text{block}}|\hat w_i-w^0_i|$, and $n^{-1}\sum_i(\hat w_i-w^0_i)^2=o_p(1)$ by the argument for $\hat V$ in the proof of Theorem~\ref{cthm:feasible}, so the bootstrap distribution changes by $o_p(1)$ in the L\'evy metric. P\'olya's theorem completes the proof. \qed

\section{The conditions of Corollary~\ref{ccor:eff} in the autoregressive example}\label{sup:coreff}

The design is the autoregressive example of Section~\ref{csec:setting}, with the weights of the intercept-only benchmark as the fixed weights $a^0$, $q^0$ of the corollary.

\begin{table}[htbp]
\centering
\caption{The two variance conditions of Corollary~\ref{ccor:eff}}\label{tab:coreff}
\small
\begin{tabular}{rrrrrrrr}
\toprule
$T$ & $P$ & $\phi$ & Reps & $\dfrac{T\,\E\|\Delta a\|^2}{\E\|a^0\|^2}$ & $\dfrac{T\Var(d^E_t-d^{E,0}_t)}{k\,\E\|a^0\|^2}$ & $\dfrac{\Var(N_t-N^0_t)}{\E\|a^0\|^4}$ & $z(\bar d^E)$ \\
\midrule
125 & 12 & 0.00 & 300 & 0.9 & 4.4 & 0.013 & -1.51 \\
125 & 12 & 0.90 & 300 & 7.6 & 13.4 & 0.297 & -1.06 \\
125 & 12 & 0.99 & 300 & 13.5 & 15.9 & 0.282 & 1.04 \\
\addlinespace
250 & 25 & 0.00 & 300 & 0.9 & 4.4 & 0.017 & -0.40 \\
250 & 25 & 0.90 & 300 & 7.3 & 15.2 & 0.084 & 0.50 \\
250 & 25 & 0.99 & 300 & 14.8 & 27.3 & 0.615 & -0.27 \\
\addlinespace
500 & 50 & 0.00 & 200 & 1.1 & 3.3 & 0.006 & -0.29 \\
500 & 50 & 0.90 & 200 & 6.8 & 12.5 & 0.062 & 0.24 \\
500 & 50 & 0.99 & 200 & 16.2 & 19.7 & 0.140 & -1.94 \\
\bottomrule
\end{tabular}
\tabnotes{AR(1) benchmark with intercept, $\rho=0.9$, Gaussian innovations with $\sigma^2=1$, ridge penalty $z=1$, $P=T/10$ independent AR(1) features with persistence $\phi$. $a^0$, $q^0$: weights of the intercept-only benchmark, $\Delta a=a-a^0$; Jacobians by forward differences in the window's innovations. Column 6: condition one of the corollary, which requires a bounded ratio; column 7: condition two, which requires a ratio small relative to $m^0_n/T$. Last column: Monte Carlo $z$-statistic of the mean of $d^E_t$, a check of its centring.}
\end{table}

With white-noise features and with persistence $0.9$ the first ratio stays between $3$ and $15$ and the second falls with $T$, to $0.006$ and $0.06$ at $T=500$, so both conditions hold at the window lengths of the paper. With persistence $0.99$ the first ratio rises to between $16$ and $27$ and the second is still $0.14$ to $0.61$: for features that close to a unit root the corollary describes the limit but not these windows. The mean of $d^E_t$ is within $2$ Monte Carlo standard errors of zero in every row.

\end{document}